\documentclass[twocolumn,tighten,times,trackchanges]{aastex631}

\newif\ifprintauthors
\IfFileExists{.paper-author-mode.tex}{\input{.paper-author-mode.tex}}{}

\usepackage{amsmath}

\usepackage{siunitx}
\DeclareSIUnit\parsec{pc}
\DeclareSIUnit\Mpc{\mega\parsec}

\usepackage{txfonts}
\newlength{\capheight}
\usepackage{textgreek}

\usepackage{acronym}
\usepackage{xspace}

\usepackage{amstext}

\makeatletter
\@ifpackageloaded{cleveref}{
  \AtBeginDocument{
    \def\ltx@label#1{\cref@label{#1}}
    \def\label@in@display@noarg#1{\cref@old@label@in@display{#1}}
    \def\label@in@mmeasure@noarg#1{%
      \begingroup%
        \measuring@false%
        \cref@old@label@in@display{#1}
      \endgroup}%
  }
}{}
\makeatother

\protected\def\protectedacused{\acused}

\acrodef{LIGO}[LIGO]{Laser Interferometer Gravitational-Wave Observatory}
\acrodef{LHO}[LHO]{\ac{LIGO} Hanford Observatory}
\acrodef{LLO}[LLO]{\ac{LIGO} Livingston Observatory}
\acrodef{KAGRA}[KAGRA]{KAGRA}\acused{KAGRA}
\acrodef{iKAGRA}[iKAGRA]{initial \ac{KAGRA}}
\acrodef{bKAGRA}[bKAGRA]{baseline \ac{KAGRA}}
\acrodef{GEO}[GEO\,600]{GEO\,600 \ac{GW} detector}
\acrodef{aLIGO}{Advanced \ac{LIGO}}
\acrodef{A+}{Advanced+ \ac{LIGO}}
\acrodef{Asharp}[\ensuremath{\text{A}^\sharp}]{\ac{LIGO} \acs{Asharp}}
\acrodef{AdV}{Advanced \acl{Virgo}}
\acrodef{AdV+}{Advanced \acl{Virgo}+}
\acrodef{Virgo}{Virgo}\acused{Virgo}
\acrodef{VirgoNEXT}[Virgo\_nEXT]{Virgo\_nEXT}\acused{VirgoNEXT}

\acrodef{LSC}[LSC]{\acs{LIGO} Scientific Collaboration}
\acrodef{LV}[LV]{\acs{LIGO}--\acs{Virgo} Collaboration\protect\protectedacused{LVC}}
\acrodef{LVC}[LV]{\acs{LIGO}--\acs{Virgo} Collaboration\protect\protectedacused{LV}}
\acrodef{LVK}[LVK]{\acs{LIGO}--\ac{Virgo}--\ac{KAGRA} Collaboration}
\acrodef{IGWN}[IGWN]{International \ac{GWH} Observatory Network}

\acrodef{O1}[O1]{first observing run}
\acrodef{O2}[O2]{second observing run}
\acrodef{O3}[O3]{third observing run}
\acrodef{O3a}[O3a]{first half of the third observing run}
\acrodef{O3b}[O3b]{second half of the third observing run}
\acrodef{O3GK}[O3GK]{observing run}
\acrodef{O4}[O4]{fourth observing run}
\acrodef{O4a}[O4a]{first part of the fourth observing run}
\acrodef{O4b}[O4b]{second part of the fourth observing run}
\acrodef{O4c}[O4c]{third (and final) part of the fourth observing run}
\acrodef{IR1}[IR1]{intermediate run 1}
\acrodef{O5}[O5]{fifth observing run}

\acrodef{BH}[BH]{black hole}
\acrodef{BBH}[BBH]{binary \ac{BH}}
\acrodef{BNS}[BNS]{binary \ac{NS}}
\acrodef{IMBH}[IMBH]{intermediate-mass \ac{BH}}
\acrodef{NS}[NS]{neutron star}
\acrodef{BHNS}[BHNS]{\ac{BH}--\ac{NS} binary}
\acrodefplural{BHNS}[BHNSs]{\ac{BH}--\ac{NS} binaries}
\acrodef{NSBH}[NSBH]{\ac{NS}--\ac{BH} binary}
\acrodefplural{NSBH}[NSBHs]{\ac{NS}--\ac{BH} binaries}
\acrodef{PBH}[PBH]{primordial \ac{BH}}
\acrodef{CBC}[CBC]{compact binary coalescence}

\acrodef{GW}[GW]{gravitational wave\protect\protectedacused{GWH}}
\acrodef{GWH}[GW]{gravitational-wave\protect\protectedacused{GW}}
\acrodef{IFO}[IFO]{interferometer}
\acrodef{SNR}[SNR]{signal-to-noise ratio}
\acrodef{FAR}[FAR]{false-alarm rate}
\acrodef{IFAR}[IFAR]{inverse false-alarm rate}
\acrodef{FAP}[FAP]{false alarm probability}
\acrodef{PSD}[PSD]{power spectral density}
\acrodef{GR}[GR]{general relativity}
\acrodef{NR}[NR]{numerical relativity}
\acrodef{PN}[PN]{post-Newtonian}
\acrodef{EOB}[EOB]{effective-one-body}
\acrodef{ROM}[ROM]{reduced-order model}
\acrodef{IMR}[IMR]{inspiral--merger--ringdown}
\acrodef{PDF}[pdf]{probability density function}
\acrodef{PE}[PE]{parameter estimation}
\acrodef{CI}[CI]{credible interval}
\acrodef{CL}[CL]{credible level}
\acrodef{EOS}[EoS]{equation of state}
\acrodef{KLD}[KLD]{Kullback--Leibler divergence}
\acrodef{JSD}[JSD]{Jensen--Shannon divergence}
\acrodef{GCN}[GCN]{General Coordinates Network}
\acrodef{GWTC}[GWTC]{Gravitational-Wave Transient Catalog}
\acrodef{GWOSC}[GWOSC]{Gravitational Wave Open Science Center}
\acrodef{WDM}[WDM]{Wilson--Daubechies--Meyer}
\acrodef{DQR}[DQR]{data-quality report}

\acrodef{CWB}[cWB]{coherent WaveBurst}
\acrodef{LAL}[LAL]{\ac{LIGO} algorithm library}

\acrodef{CHRoCC}{central heating radius of curvature correction}
\acrodef{NonSENS}{non-stationary estimation and noise subtraction}
\acrodef{RF}{radio frequency}
\acrodef{PNC}{phase noise cancellation}
\acrodef{ASC}{alignment sensing and control}
\acrodef{WFS}{wave-front sensing}
\acrodef{BPC}{beam position control}
\acrodef{ADS}{alignment dither systems}
\acrodef{OMC}{output mode cleaner}
\acrodef{LVDTs}{linear variable differential transformers}
\acrodef{GAS}{geometrical anti-spring}

\acrodef{PTA}{Pulsar Timing Array}

\newcommand\gwtc[1][?]{\mbox{GWTC\if#1?\else-#1\fi}}
\newcommand\thisgwtcversionmajor{5}
\newcommand\thisgwtcversionminor{0}
\newcommand\thisgwtcversionfull{\thisgwtcversionmajor.\thisgwtcversionminor}
\newcommand\thisgwtcversion\thisgwtcversionfull

\newcommand{\Msun}{\ensuremath{\mathit{M_\odot}}}

\newcommand\perGpcyr{\ensuremath{\mathrm{Gpc}^{-3}\,\mathrm{yr}^{-1}}}

\newcommand{\chieff}{\ensuremath{\chi_\mathrm{eff}}}
\newcommand{\chip}{\ensuremath{\chi_\mathrm{p}}}

\newcommand\PEpdfp{\ensuremath{p}}

\newcommand{\PEparameter}{\ensuremath{\boldsymbol{\theta}}}%

\newcommand\PEpdf[2][?]{\ensuremath{\PEpdfp({#2}\ifx#1?\else | {#1}\fi)}} 

\newcommand\PEpriorpdfpi{\ensuremath{\pi}} 
\newcommand\PEpdfprior[1]{\ensuremath{\PEpriorpdfpi({#1})}} 
\newcommand\PEprior[1][\PEparameter]{\PEpdfprior{#1}} 
\newcommand\PEpriorpe[1][\PEparameter]{{\let\keepPEpriorpdfpi\PEpriorpdfpi\def\PEpriorpdfpi{\keepPEpriorpdfpi_{\text{PE}}}\PEprior[#1]\let\PEpriorpdfpi\keepPEpriorpdfpi}} 

\newcommand{\PE}[0]{\ac{PE}\xspace}

\newcommand{\pastro}{\ensuremath{p_{\mathrm{astro}}}\xspace}

\providecolor{UNREVIEWED}{rgb}{1,0,0}
\providecolor{REVIEWED}{rgb}{0,.5,.5}
\providecolor{NOTAPPLICABLE}{rgb}{0,0.5,0}

\newcommand{\soft}[1]{\textsc{#1}}

\newcommand{\GSTLAL}{\soft{GstLAL}\xspace}

\newcommand{\CWB}{\soft{cWB}\xspace}

\newcommand{\PYCBC}{\soft{PyCBC}\xspace}
\newcommand{\MBTA}{\soft{MBTA}\xspace}

\newcommand{\LALINFERENCE}{\soft{LALInference}\xspace}

\newcommand{\BILBY}{\soft{Bilby}\xspace}

\newcommand{\RIFT}{\soft{RIFT}\xspace}

\newcommand{\IMRPhenomXPHM}{\soft{IMRPhenomXPHM}\xspace}

\newcommand{\SEOBNRFIVEPHM}{\soft{SEOBNRv5PHM}\xspace}

\newcommand{\IMRPhenomPTWONRTidalTWO}{\soft{IMRPhenomPv2\_NRTidalv2}\xspace}

\newcommand{\SURSEVENDQFOUR}{\soft{NRSur7dq4}\xspace}

\definecolor{olivegreen}{cmyk}{0.64,0,0.95,0.40}
\definecolor{amethyst}{rgb}{0.6, 0.4, 0.8}
\definecolor{seafoam}{rgb}{0.02, 0.68, 0.68}

\newcommand{\result}[1]{\textcolor{black}{#1}}

\ExplSyntaxOn
\NewDocumentCommand{\pixelpop}{ o o o }
  {
    \IfNoValueTF{#1}
      {
        \textsc{PixelPop}\xspace
      }
      {
        \IfNoValueTF{#2}
          {
            $#1$-\textsc{PixelPop}\xspace
          }
          {
            \IfNoValueTF{#3}
              {
                ($#1$, $\,#2$)-\textsc{PixelPop}\xspace
              }
              {
                ($#1$, $\,#2$, $\,#3$)-\textsc{PixelPop}\xspace
              }
          }
      }
  }
\ExplSyntaxOff
\newcommand{\fullpop}{\textsc{Default \ac{CBC}-6}\xspace}
\newcommand{\fullpopfive}{\textsc{FullPop-5}\xspace}
\newcommand{\defbbh}{\textsc{Default \ac{BBH}-6}\xspace}
\newcommand{\defbbhfive}{\textsc{Default \ac{BBH}-5}\xspace}
\newcommand{\fullpopMD}{\textsc{Madau-Dickinson}\xspace}
\newcommand{\bpltp}{\textsc{Broken Power Law + 2 Peaks}\xspace}
\newcommand{\chieffmixture}{\textsc{\chieff{} Mixture}\xspace}
\newcommand{\chieffchipmixture}{\textsc{\chieff{}/\chip{} Mixture}\xspace}
\newcommand{\isolatedpeak}{\textsc{Three $m_1$ Subpopulations}\xspace}
\newcommand{\bivskewnorm}{\textsc{Bivariate Skewed \chieff/\chip}\xspace}
\newcommand{\gtwou}{\textsc{Gaussian + 2 Uniform \chieff}\xspace}
\newcommand{\copcorr}{\textsc{Copula Correlation}\xspace}
\newcommand{\mtwogap}{$m_2$ \textsc{Gap}\xspace}
\newcommand{\spinsubpop}{\textsc{Two $\chi_1$ Subpopulations}\xspace}
\newcommand{\linskew}{\textsc{Linear Skew \chieff}\xspace}

\acrodef{AGN}[AGN]{active galactic nuclei}
\acrodef{ER16}[ER16]{16th engineering run}
\acrodef{IR1}[IR1]{first intermediate observing run}
\acrodef{FAR}[FAR]{false alarm rate}
\acrodef{PPISN}[PPISN]{pulsational pair-instability supernova}
\acrodefplural{PPISN}[PPISNe]{pulsational pair-instability supernovae}
\acrodef{PISN}[PISN]{pair-instability supernova}
\acrodefplural{PISN}[PISNe]{pair-instability supernovae}
\acrodef{PPD}[PPD]{posterior predictive distribution}
\acrodef{SFR}[SFR]{star-formation rate}
\acrodef{SFH}[SFH]{star-formation history}

\newcommand{\gwtcone}[0]{GWTC-1\xspace}
\newcommand{\gwtctwo}[0]{GWTC-2\xspace}
\renewcommand{\gwtctwo}{\mbox{GWTC-2.0}\xspace}
\newcommand{\gwtcthree}[0]{GWTC-3\xspace}
\renewcommand{\gwtcthree}{\mbox{GWTC-3.0}\xspace}
\newcommand{\gwtcfour}[0]{GWTC-4.0\xspace}
\newcommand{\gwtcfive}[0]{GWTC-5.0\xspace}
\newcommand{\gwtcsix}[0]{GWTC-6.0\xspace}

\newcommand{\gwtcfivendetThresholdOnePerYear}[0]{267\xspace}
\newcommand{\gwtcfivendetThresholdOnePerFourYear}[0]{242\xspace} 
\newcommand{\gwtcsixndet}[0]{303\xspace}
\newcommand{\gwtcsixndetThresholdOnePerFourYear}[0]{303\xspace}
\newcommand{\gwtcsixnbns}[0]{2\xspace}
\newcommand{\gwtcsixnnsbh}[0]{3\xspace}
\newcommand{\gwtcsixnbbh}[0]{298\xspace}

\newcommand{\OfourCndetThresholdOnePerFourYear}[0]{61\xspace}

\acrodef{ICAR}[ICAR]{intrinsic conditional autoregressive prior}
\newcommand{\CIPlusMinus}[1]{{#1[median]^{+#1[error plus]}_{-#1[error minus]}}}

\newcommand{\Nnoise}{\ensuremath{N_{\mathrm{noise}}}}
\newcommand{\FARthreshold}{\ensuremath{\mathrm{FAR}_\mathrm{threshold}}}
\newcommand{\var}{\textsc{VAR}}

\newcommand{\regA}{region \textsc{A}\xspace}
\newcommand{\RegA}{Region \textsc{A}\xspace}
\newcommand{\regB}{region \textsc{B}\xspace}
\newcommand{\RegB}{Region \textsc{B}\xspace}
\newcommand{\regC}{region \textsc{C}\xspace}
\newcommand{\RegC}{Region \textsc{C}\xspace}
\newcommand{\regD}{region \textsc{D}\xspace}
\newcommand{\RegD}{Region \textsc{D}\xspace}

\newcommand{\TenMsun}{\ensuremath{{\sim}10\,\Msun\xspace}}
\newcommand{\TenMRange}{\ensuremath{[7.5,12.5] \,\Msun\xspace}}
\newcommand{\ThirtyFiveMsun}{\ensuremath{{\sim}33\,\Msun}\xspace}

\newcommand{\mnn}{\ensuremath{m^{\mathrm{99\%}}}\xspace}
\newcommand{\zp}{\ensuremath{z_{\mathrm{peak}}}\xspace}
\renewcommand{\Msun}{\ensuremath{\mathrm{M}_\odot}\xspace}
\renewcommand{\chieff}{\ensuremath{\chi_\mathrm{eff}}\xspace}
\renewcommand{\chip}{\ensuremath{\chi_\mathrm{p}}\xspace}

\newcommand{\LVKcollaboration}{The LIGO Scientific Collaboration, the Virgo Collaboration, and the KAGRA Collaboration}
\acrodef{O4c}[O4c]{third and final part of the fourth observing run}
\acrodef{BBH}[BBH]{binary black hole}

\input{macros_from_json}
\graphicspath{{source/figures/}}

\begin{document}

\title{GWTC-6.0: Population Properties of Merging Compact Binaries}

\ifprintauthors
\else
\collaboration{0}{\LVKcollaboration}
\fi

\correspondingauthor{LSC P\&P Committee, via LVK Publications as proxy}
\email{lvc.publications@ligo.org}

\begin{abstract}
We present the population properties of merging compact binaries inferred using \gwtcsixndet signals with false alarm rate less than $0.25\,\mathrm{yr}^{-1}$ from the cumulative Gravitational-Wave Transient Catalog 6.0.
The increased catalog size provides tighter statistical constraints on the global population properties of \acp{CBC}, finding robust one-dimensional features and correlations between parameters.
The primary mass distribution continues to exhibit features at $m_1{\sim} 1.5\,\Msun$, $m_1\TenMsun$, and $m_1\ThirtyFiveMsun$, and we identify a peak and subsequent drop in the secondary mass distribution at $m_2\gtrsim33\,\Msun$.
We constrain the local \ac{CBC} merger rate ($z=0$) to be $\RateEstimates[joint_cbc_limits][5th percentile] \text{--}  \RateEstimates[joint_cbc_limits][95th percentile]\,\perGpcyr$,
where the binary black hole merger rate is $\RateEstimates[joint_bbh_limits][5th percentile] \text{--}  \RateEstimates[joint_bbh_limits][95th percentile]\,\perGpcyr$,
the neutron star--black hole merger rate is $\RateEstimates[joint_nsbh_limits][5th percentile] \text{--}  \RateEstimates[joint_nsbh_limits][95th percentile]\,\perGpcyr$,
and the binary neutron star merger rate is $\RateEstimates[joint_bns_limits][5th percentile] \text{--}  \RateEstimates[joint_bns_limits][95th percentile]\,\perGpcyr$ (90\% credible intervals).
We find that \ac{CBC} rate increases with redshift, with a shape consistent with that of the star formation rate.
For the first time, we rule out completely isotropically-distributed spins using their tilt angles alone ($\IFARsDefaultComponentSpin[ifar4e0][prefersAlignedTiltsAt] \text{--} \SpinAlignment[PixelPop][prefersAlignedTiltsAt]$\% credibility), and find a preference for some degree of alignment with the orbital angular momentum.
The joint distribution of effective inspiral and precessing spin parameters, \chieff and \chip, is likely correlated and indicates a dearth of anti-aligned spins.
The characteristics of the \chieff and mass ratio distributions modulate with primary mass, with $m_1\TenMsun$ and $m_1\ThirtyFiveMsun$ objects exhibiting narrow \chieff distributions and mass ratios near unity while those with $m_1{\sim}20\,\Msun$ and $m_1\gtrsim 45\,\Msun$ exhibit broader \chieff and mass ratio distributions.
These modulations can be described by a single correlated population or a combination of two or more distinct subpopulations, one of which appears to have rapidly-spinning components.
The growing support for complex morphology in the binary black hole population suggests that either multiple formation pathways contribute significantly to the observed population, that binaries form and evolve in different ways at different mass scales within formation channels, or both.

\end{abstract}

\section{Introduction}
\label{sec:intro}

Over the last decade, the sensitivity of LIGO \citep{2015CQGra..32g4001L}, Virgo \citep{2015CQGra..32b4001A}, and KAGRA \citep{2021PTEP.2021eA101A} has improved, leading to a rapid increase in the number of \ac{GW} detections and our ability to study the population of merging compact objects.
Features in this population offer insights into astrophysical processes spanning stellar formation and evolution, galaxy evolution, and cosmology~\citep{2021Sci...372.7397V,2021hgwa.bookE..16M,2022PhR...955....1M,2026arXiv260527227T,2026arXiv260527226T,2024AnP...53600170C,2024arXiv241019145C,2026Galax..14...77B,2026NatAs..10.1608B}.
From the previous \ac{LVK} observing runs, we established that stellar-mass \acp{BH} in merging binaries have a broad distribution of masses, with a peak at $\TenMsun$ and a dropoff above ${\sim}40\,\Msun$~\citep{2023PhRvX..13a1048A,2026ApJ..1005L..51A,2026arXiv260527226T}. 
We found the majority of \ac{BH} spins to be small in magnitude, with a subset of binaries having at least one rapidly-spinning \ac{BH}.
A non-zero fraction of \acp{BH} were found to have spins anti-aligned with their binary orbit.
The distribution of \ac{BH} spins was found to correlate with other properties, and the total \ac{BBH} merger rate was found to increase with redshift.

This paper updates our inference on the \ac{CBC} population with the latest iteration of the \ac{LVK} transient catalog, the Gravitational-Wave Transient Catalog version 6.0 \citep[\gwtcsix{}][]{GWTC:Introduction, GWTC:Methods, GWTC:Results}, and outlines its implications for the evolution of massive stars and environments of compact binary mergers.
We analyze the population properties of signals in \gwtcsix{} with \ac{FAR} $< 0.25\,\mathrm{yr}^{-1}$ using hierarchical Bayesian inference (Section~\ref{sec:methods}).
This method self-consistently accounts for the measurement uncertainties and selection effects of our detector network.
In the \ac{O4c}, \OfourCndetThresholdOnePerFourYear new \ac{BBH} systems were detected with sufficient significance~\citep{GWTC:Results} to be included in our population inferences.
As \gwtcsix includes data through the entire \ac{O4}, the additional \ac{O4c} detections bring the total number of detected compact binary mergers considered in this paper to \gwtcsixndet{}, compared with \gwtcfivendetThresholdOnePerYear{} analyzed in our \gwtcfive population analysis \citep{2026arXiv260527226T}.
Only \gwtcfivendetThresholdOnePerFourYear of those in \gwtcfive{} pass the more stringent \ac{FAR} threshold adopted here.

The increased catalog size enables more robust population inference, more statistically significant constraints on population-level correlations, identification of additional features in one-dimensional distributions, and more confident astrophysical interpretation of our findings.
While the inferred distribution of \acp{CBC} is broadly consistent with previous results based on \gwtcfive \citep{2026arXiv260527226T}, the larger \gwtcsix dataset yields more precise merger rates and illuminates the key findings below. 

\begin{enumerate}
    \item \textbf{There is evidence that a subset of \ac{BBH} mergers have at least one rapidly-spinning \ac{BH} (Section~\ref{sec:subpops}).} 
	This rapidly-spinning subpopulation is distributed throughout the mass spectrum of \acp{BBH}, but is concentrated around primary masses (the heavier object in the binary, $m_1$) of \result{$m_1 {\sim} 18\,\Msun$ and $m_1\gtrsim60\,\Msun$}.
    Compared to the rest of the \ac{BBH} population, this subpopulation has a flatter mass ratio ($q\equiv m_2/m_1$) distribution and steeper redshift ($z$) evolution. 
    We infer a merger rate density of $\SpinSubPopIsoPeakStats[SpinSubPop][subdom_rate][5th percentile]$ -- $\SpinSubPopIsoPeakStats[IsoPeak][subdom_rate][95th percentile]\,{\rm Gpc}^{-3} {\rm yr}^{-1}$ at $z=0.2$ for this subpopulation of rapidly-spinning \acp{BBH}.\footnote{All results are quoted at a symmetric $90\%$ credible level.}

	\item Relatedly, \textbf{the effective inspiral spin and mass ratio distributions correlate with other \ac{BBH} properties (Section~\ref{sec:correlations}).}
    The characteristics of the effective inspiral spin \citep[$\chieff$;][]{2008PhRvD..78d4021R,2011PhRvL.106x1101A} and $q$ distributions vary with $m_1$.
    We identify four mass regions based on the width of the $\chieff$ and $q$ distributions: $m_1\TenMsun$ and $m_1\ThirtyFiveMsun$ systems exhibit narrow \chieff and $q$ distributions, while systems with $m_1{\sim}20\,\Msun$ and $m_1\gtrsim 45\,\Msun$ exhibit broader \chieff and $q$ distributions (Section~\ref{sec:mass modulations}).
    We also infer a narrowing of the $\chieff$ distribution with increasing $q$, and its potential broadening or shifting with increasing redshift, consistent with our previous findings on earlier catalogs. 
    For the first time, we find evidence that the mass ratio distribution evolves with redshift---potentially due to a confounding $\chieff$--$z$ correlation or a natural consequence of the faster redshift evolution of an asymmetric-mass, highly-spinning subpopulation---but the statistical significance of this result depends on modeling choices (Section~\ref{sec:chieff correlations}).
    These inferred correlations are likely driven by the same feature in the data that drives point 1 above, though the data are compatible with either distinct subpopulations or a smoothly-varying correlation.

    \item \textbf{Structure is emerging in the two-dimensional effective spin distribution (Section~\ref{sec:effective spin}).}
    The \chieff distribution is positively correlated with the effective precessing spin (\chip) distribution at the $\EffectiveSpinPearson[BivariateSkewed][PositiveCorrelationPercent]\%$ level.
    Their joint distribution also indicates a dearth of \acp{BBH} with both low \chip and negative \chieff, which corresponds to a lack of systems with perfectly anti-aligned spins.
    Both of their marginal distributions exhibit positive skew and modes at low, positive values.
    
    \item \textbf{We more robustly rule out a completely isotropic spin tilt distribution (Section~\ref{sec:component spin})}.
    We find a preference for component spins aligned to some degree with the orbital angular momentum. 
    While previous analyses ruled out isotropy based on the $\chieff$ distribution, this is the first time the spin tilt distribution itself shows a statistically significant deviation from isotropy.
    However, given the complex correlations described in points 1 through 3, one-dimensional representations of the spin distribution are becoming insufficient to describe observations.
    Additionally, systems in the \TenMsun~peak have a stronger preference for low and preferentially aligned spins the rest of the population (Section~\ref{sec:mass modulations});
    this preference may drive the deviation from isotropy observed in the full \ac{BBH} population.

    \item \textbf{The \ac{CBC} merger rate increases with redshift (Section~\ref{sec:redshift}).}
    As in previous catalogs, we find the slope of the merger rate is consistent with the global \ac{SFR}, and we do not measure a peak within our detectors' range.

    \item \textbf{The primary and secondary mass distributions differ at $\boldsymbol{\gtrsim 33\,\Msun}$ (Section~\ref{sec:mass}).} 
    The secondary mass ($m_2$) distribution exhibits a prominent peak at $\ThirtyFiveMsun$ that may not exist in the $m_1$ distribution, and some models infer an extended gap above this feature that is only present in the $m_2$ distribution.

    \item \textbf{We continue to find features in the \ac{CBC} primary mass distribution at $\boldsymbol{{\sim}1.5\,\Msun}$, $\boldsymbol{\TenMsun}$, and $\boldsymbol{\ThirtyFiveMsun}$ (Section~\ref{sec:mass}).}
    The rate of \acp{CBC} gradually declines above $m_1{\sim}1.5\,\Msun$ and then rises sharply at $m_1\TenMsun$ where an exceptionally narrow feature contains the majority of \acp{BBH}.
	We observe a turnover at $m_1$\ThirtyFiveMsun, but whether there is also a corresponding peak remains difficult to characterize.
\end{enumerate}

\begin{figure*}[ht]
	\centering
	    \includegraphics[width=1.0\textwidth]{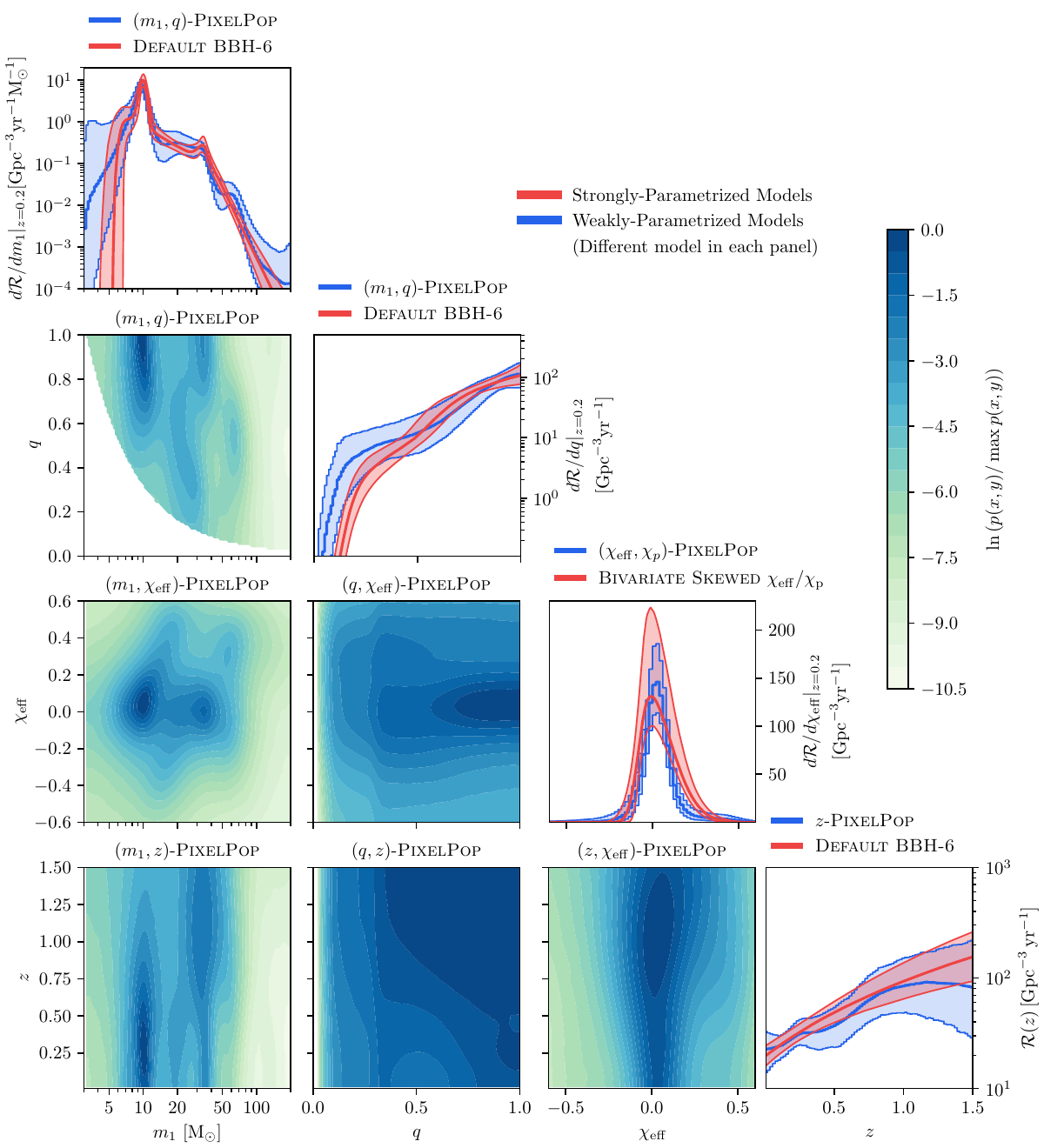}
	    \caption{\label{fig:population corner} 
        Marginal and two-dimensional distributions of \ac{BBH} primary mass ($m_1$), mass ratio ($q$), effective inspiral spin ($\chieff$), and redshift ($z$) found with strongly (\emph{red}; \defbbh, \bivskewnorm) and weakly (\emph{blue}; \pixelpop) parametrized population models.
        See Table~\ref{tab:models} for a description of each of the models.
        Diagonal panels show the inferred one-dimensional distributions, marginalized over all other dimensions.
        These exhibit interpretable features, which we discuss in Sections~\ref{sec:mass}, \ref{sec:spins}, and \ref{sec:redshift}, respectively.
        Off-diagonal panels show filled contours of the median population inferred by \pixelpop, and are discussed in Section~\ref{sec:correlations}.
        Correlations can be observed between nearly all parameters shown: islands in $q$ and \chieff appear across the mass range and their distributions broaden with increasing $z$, and the \chieff distribution narrows with mass ratio.
        This format is meant to be illustrative; due to computational limits, each two-dimensional \pixelpop result corresponds to a separate analysis, labeled on each panel and described in Section~\ref{sec:methods}.
        }
\end{figure*}

Altogether, the complexity of \ac{BBH} population properties implies contributions either from multiple formation environments, or formation pathway(s) with distinct subchannels that exhibit unique properties and redshift evolution.
The growing evidence for a subpopulation consistent with repeated \ac{BH} mergers (Section~\ref{sec:correlations}) also indicates that at least some of our observed \acp{BBH} had progenitors that existed in dynamical environments such as clusters, triples, or disks of \ac{AGN}.

Figure~\ref{fig:population corner} summarizes our empirical findings by showing one- and two-dimensional marginal inferred distributions of \ac{BBH} primary mass, mass ratio, effective inspiral spin, and redshift~\citep[inspired by][]{2024arXiv241019145C}.
The one-dimensional distributions exhibit distinctive features, and correlations can be observed between almost all parameters.
Each two-dimensional panel corresponds to a separate analysis indicated in its title.
For the one-dimensional panels, we show results obtained from both strongly- and weakly-parameterized models.
The individual panels are discussed in detail throughout this paper.

The rest of this paper is organized as follows.
Section~\ref{sec:data} describes the data used in this work, which we analyze using the statistical framework and population models presented in Section~\ref{sec:methods}.
Sections~\ref{sec:mass}, \ref{sec:redshift}, and \ref{sec:spins} discuss our inferred one-dimensional (or, marginal) mass, redshift, and spin distributions, corresponding to the diagonal panels of Figure~\ref{fig:population corner}. 
Section~\ref{sec:correlations} discusses the off-diagonal panels of Figure~\ref{fig:population corner}, exploring correlations between parameters and their possible interpretation as distinct subpopulations.
Sections~\ref{sec:mass} and \ref{sec:redshift} discuss the full \ac{CBC} population while Sections~\ref{sec:spins} and \ref{sec:correlations} focus on \acp{BBH}.
Section~\ref{sec:astroimplications} provides potential astrophysical interpretations of our results and we close with final conclusions and future prospects in Section~\ref{sec:conclusion}.
In Appendix~\ref{app:models}, we describe the models used in this work,
in Appendix~\ref{app:systematics}, we present a number of robustness tests and present additional null results,
and in Appendix~\ref{app:gwtc5 comparison}, we compare our results to those obtained in~\citet{2026arXiv260527226T} using \gwtcfive{}.

\section{Datasets}
\label{sec:data}
This section describes the selection criteria used to include candidates in the population analyses of this paper,
and how samples from their posterior distributions were produced.
Details of the detector instrumentation, network sensitivity, and data quality for \ac{O4c} are described in ~\citet{GWTC:Introduction}.
Throughout, we assume any object with a mass greater than (less than) $2.5\,\Msun$ is a \ac{BH} (\ac{NS}), consistent with both astrophysical observations and nuclear theory modeling~\citep{2020PhRvD.101l3007L, 2020Sci...370.1450D, 2021PhRvD.104f3003L, 2022Natur.606..276H, 2024ApJ...971L..19R, 2017ApJ...850L..19M,2018ApJ...852L..25R,2018PhRvD..97b1501R,2020CQGra..37d5006A,2021ApJ...908L..28N, 2026ApJ...998..272C, 2026PhRvD.113h3013M}.

\subsection{Event Selection}
We analyze \ac{CBC} candidates from the cumulative \gwtcsix~\citep{GWTC:Results}, which includes previously reported \ac{GW} transients~\citep{2019PhRvX...9c1040A, 2021PhRvX..11b1053A, 2023PhRvX..13d1039A, 2026ApJ..1004L..22A, 2026arXiv260527225T} and new compact binary candidates from \ac{O4c}~\citep{GWTC:Results}.
The candidates are statistically significant triggers identified by the template-based matched-filter analyses
\GSTLAL~\citep{2017PhRvD..95d2001M, 2019arXiv190108580S, 2020PhRvD.101b2003H, 2021SoftX..1400680C, 2024PhRvD.109d2008E, 2023PhRvD.108d3004T, 2024PhRvD.109d4066S, 2023arXiv230607190R, 2025arXiv250606497J, 2025arXiv250523959J},
\MBTA~\citep{2016CQGra..33q5012A, 2021CQGra..38i5004A, 2022CQGra..39e5002A, 2025CQGra..42j5009A},
and \PYCBC~\citep{2016CQGra..33u5004U, 2017ApJ...849..118N, 2018PhRvD..98b4050N, 2021ApJ...923..254D},
as well as the weakly modeled excess-power search performed by the \CWB pipeline~\citep{2005PhRvD..72l2002K,2008CQGra..25k4029K,2016PhRvD..93d2004K,2025PhRvD.111b3054M, GWTC:Methods}.
More details of the search algorithms and their configuration are described in~\citet{GWTC:Methods}.
The new candidates and corresponding search sensitivities are presented in~\citet{GWTC:Results}.

As our cumulative observing time has now exceeded three years, we apply a more stringent significance threshold than previous \ac{LVK} population studies to limit contamination from noise triggers, here requiring a \ac{FAR} $< 0.25\,\mathrm{yr}^{-1}$ in at least one search pipeline for all analyses.
Our significance threshold yields \gwtcsixndetThresholdOnePerFourYear \ac{CBC} candidates, of which \OfourCndetThresholdOnePerFourYear were observed during \ac{O4c},
including \gwtcsixnbbh \acp{BBH}, \gwtcsixnbns binaries that are most likely \acp{BNS}, and \gwtcsixnnsbh that are most likely \acp{NSBH}.
Our analyses that include the full population do not explicitly assign events to these categories, and any models that treat \acp{NS} and \acp{BH} differently act on a per-sample basis.
We exclude the event GW190814\_211039 from our \ac{BBH}-only analyses, consistent with our previous work~\citep{2026arXiv260527226T}.
Assuming each search pipeline produces independent noise triggers,
for a threshold of $0.25\,\mathrm{yr}^{-1}$,
we expect that our sample contains $\Nnoise\approx \SamplePurity[expectedNumFalseTrialsFactor][rounded]$ spurious triggers~\citep{2026arXiv260527226T}.
While changing the \ac{FAR} threshold from $1\,\mathrm{yr}^{-1}$ to $0.25\,\mathrm{yr}^{-1}$ decreases our systematic uncertainty due to excluding possible noise triggers and reducing Monte Carlo uncertainty~\citep{2023MNRAS.526.3495T, 2025arXiv250907221H, 2026PhRvD.113j3025W},
it slightly increases the statistical uncertainty due to the smaller sample size.
Effects of further increasing the significance threshold are explored in more detail in Appendix~\ref{app:ifars}.
No new candidates involving \acp{NS} satisfy our selection criteria in \gwtcsix.
However, there are NSBH candidates in GWTC-6.0 that do not meet this threshold, such as GW250206\_212530, which is identified with $\pastro > 0.5$, that may be of interest to future population analyses, provided that the selection function is appropriately defined.
Consistent with previous \ac{LVK} population analyses, we exclude candidates that are identified by independent analyses but are not included in \gwtcsix~\citep{2019PhRvD.100b3011V, 2020PhRvD.101h3030V, 2022PhRvD.106d3009O, 2025PhRvD.111b4049M, 2023arXiv231206631W, 2019PhRvD.100b3007Z, 2019ApJ...872..195N, 2020ApJ...891..123N, 2021ApJ...922...76N, 2023ApJ...946...59N, 2024PhRvD.110d3036K, 2025PhRvD.111b3054M, 2025MLS&T...6a5054K, 2025arXiv250909741N}, as their inclusion would induce inconsistency into the selection function.

\subsection{Source Inference}\label{sec.SourceInference}
\label{sec:PE}
Our selection of input data largely follows~\citet{2026arXiv260527226T}, with the following differences.
We do not use \ac{PE} samples that are mixed between waveform models; instead we attempt to balance waveform accuracy with the number of available samples for each model.
Specifically, for \ac{BBH} candidates observed during \ac{O4}, we use posterior samples obtained using the \SURSEVENDQFOUR model~\citep{2019PhRvR...1c3015V} when available, otherwise we use samples obtained using \SEOBNRFIVEPHM~\citep{2023PhRvD.108l4037R}.
For \acp{BBH} observed prior to \ac{O4}, we use samples obtained using \IMRPhenomXPHM~\citep{2021PhRvD.103j4056P}.
We use \IMRPhenomPTWONRTidalTWO~\citep{2019PhRvD.100d4003D} for \ac{BNS} systems and \IMRPhenomXPHM~\citep{2021PhRvD.103j4056P} for the \acp{NSBH}.
These posterior samples were generated using a combination of the \BILBY~\citep{2019ApJS..241...27A, 2020MNRAS.499.3295R,2020MNRAS.498.4492S}, \RIFT~\citep{2015PhRvD..92b3002P,2017PhRvD..96j4041L,2019PhRvD..99h4026W}, and \LALINFERENCE~\citep{2015PhRvD..91d2003V} inference libraries.
For additional details, see~\citet{GWTC:Methods} and~\citet{GWTC:Results}.
We note that this differs for the default results presented in~\citet{GWTC:Results} and those used for previous LVK population analyses.
Most of our results are robust to the choice of waveform model as can be seen in App.~\ref{app:gwtc5 comparison}, however, see App.~\ref{app:gtwou robustness} for a case where the spin measurements change slightly with the waveform model used for \ac{O4} events.
The posterior samples used in this work are available through the \ac{LVK} data releases~\citep{ligo_scientific_collaboration_and_virgo_2022_6513631, ligo_scientific_collaboration_and_virgo_2023_8177023, GWTC-4.1:PE, GWTC-5.0:PE_part1, GWTC-5.0:PE_part2, GWTC-6.0:PE_part1, GWTC-6.0:PE_part2}.

\subsection{Sensitivity Injections}\label{sec:Injections}
To account for source-parameter dependent selection bias, we must characterize the sensitivity of our detector network to given astrophysical \ac{CBC} populations.
As in previous \ac{LVK} population analyses, we use a set of simulated signals injected into the detector data to estimate the selection function.
The injected signals are drawn from a population that broadly follows the measured distribution of \acp{CBC} while ensuring sufficient coverage for a range of potential population models~\citep{2025PhRvD.112j2001E}.
Injected signals are spaced an average of six seconds apart, leading to a total of ${\sim} 10^7$ injections over the \ac{O4} observing period.
These simulated signals are then recovered using the same search pipelines and configurations as for the real signals.
The \ac{O4} injections are combined~\citep{2021RNAAS...5..220E} with injections into real data from the \ac{O3} and semi-analytic estimates~\citep{2023PhRvD.108d3011E} for the \ac{O1} and the \ac{O2} to produce a set of injections spanning the full \gwtcsix observing period.
For the semi-analytic injections, we use a \ac{SNR} threshold $\rho \geq 11$ to determine whether a signal is detectable.
The injection set used in this work can be downloaded from the \ac{LVK} data release~\citep{ligo_scientific_collaboration_2026_22286569}.

\section{Methods}
\label{sec:methods}
\begin{deluxetable*}{lll}
\tablecaption{Population models used in this work{, in order of appearance}. Whenever a parameter is not explicitly mentioned, it takes the form given in the Default One-dimensional Distributions section.
Weakly-parametrized models are marked with a dagger ($^\dagger$).  \label{tab:models}}
\tablehead{
    \colhead{Name} & \colhead{Description} & \colhead{References}
}
\startdata
\multicolumn{2}{c}{Default One-dimensional Distributions} & App.~\ref{app:default models} \\
\hline
Primary mass ($m_1$) & \parbox[t]{0.55\textwidth}{A smoothed broken power law continuum between a minimum and maximum mass, plus two Gaussian peaks. \textbf{\ac{BBH}-only} analyses use two power laws, whereas \textbf{full-spectrum} analyses use three.} & \parbox[t]{0.25\textwidth}{\centering\cite{2018ApJ...856..173T,2021ApJ...913L...7A,2026ApJ..1005L..51A}} \\ \noalign{\vskip 4pt}
\hline
Mass ratio ($q$) & \parbox[t]{0.55\textwidth}{A power law between a mass-dependent minimum value and 1. \ac{BBH}-only analyses use a single power law, whereas full-spectrum analyses use separate power laws for each \ac{CBC} type.} & \parbox[t]{0.25\textwidth}{\centering\cite{2018ApJ...856..173T,2021ApJ...913L...7A,2026ApJ..1005L..51A}} \\
\hline
Redshift ($z$)   & \parbox[t]{0.55\textwidth}{A power law in $1 + z$.}& \parbox[t]{0.25\textwidth}{\centering \cite{2018ApJ...863L..41F}}\\ \noalign{\vskip 4pt} 
\hline
Spin magnitude ($\chi_1, \chi_2$)  & \parbox[t]{0.55\textwidth}{A mixture of two Gaussian distributions truncated at 0 and 1 for \acp{BH}, or 0 and 0.4 for \acp{NS}. The mixing fractions between Gaussians are allowed to differ between $\chi_1$ and $\chi_2$, but all other hyperparameters are shared.} & \parbox[t]{0.25\textwidth}{\centering\cite{2026ApJ..1005L..51A}} \\ \noalign{\vskip 4pt}
\hline
Cosine spin tilts ($\cos \theta$)  & \parbox[t]{0.55\textwidth}{A mixture of an isotropic component and a Gaussian component truncated at $\pm1$.} & \parbox[t]{0.25\textwidth}{\centering \cite{2017CQGra..34cLT01V,2026ApJ..1005L..51A}}\\ \noalign{\vskip 4pt}
\hline\hline
\defbbh &  \parbox[t]{0.55\textwidth}{Uses the default 1D \ac{BBH} distributions for all parameters.} & \parbox[t]{0.25\textwidth}{\centering App.~\ref{app:defbbh}} \\
\hline
\fullpop  & \parbox[t]{0.5\textwidth}{A model for all compact binary types (\ac{BNS}, \ac{NSBH}, and \ac{BBH}). Uses the default 1D full-spectrum distributions for all parameters.}  & \parbox[t]{0.25\textwidth}{\centering App.~\ref{app:fullpop}} \\ \noalign{\vskip 4pt}
\hline
\pixelpop $^\dagger$ & \parbox[t]{0.55\textwidth}{Measures the posterior distribution of 1, 2, or 3 parameters as a binned grid in those dimensions. For example, \pixelpop[m_1][q] flexibly models $m_1$ and $q$ jointly, and uses the default parametric 1D distributions for the rest. Bin heights are related through a Gaussian process with a Mat\'ern kernel.}
& \parbox[t]{0.25\textwidth}{\centering App.~\ref{sec:pixelpop}, \cite{2025PhRvD.111f3043H}, \cite{2025PhRvD.111f1305H}, \cite{LIGO-T2600472}}\\ \noalign{\vskip 4pt}
\hline
\mtwogap &  \parbox[t]{0.55\textwidth}{Uses the default 1D BBH distribution for all parameters other than the secondary mass ($m_2$), which is modeled as a conditional power law with zero support across a gap of variable location and width.} & \parbox[t]{0.25\textwidth}{\centering App.~\ref{app:m2gap}, \cite{2026Natur.652..874T}} \\
\hline
\bivskewnorm & \parbox[t]{0.55\textwidth}{Models the effective spins, $\chieff$ and $\chip$, as a bivariate skewed normal distribution truncated between $-1$ and 1 for $\chieff$ and $0$ and $1$ for $\chip$}.& \parbox[t]{0.25\textwidth}{\centering App.~\ref{app:bivskewnorm}, \cite{2020ApJ...895..128M,2023PhRvX..13d1039A,2025ApJ...990..147B, 2026arXiv260527226T}}  \\ 
\hline
\gtwou & \parbox[t]{0.55\textwidth}{Parameterizes $\chieff$ as a mixture of a Gaussian and two uniform components, one between zero and some positive maximum and the other between some negative minimum and zero. The $m_1$-dependent mixture fraction is modeled using cubic splines, and the Gaussian's width and mean are allowed to vary with $m_1$. Assumes the PE prior for the \chip distribution.} & \parbox[t]{0.25\textwidth}{\centering App.~\ref{app:gtwou}, \cite{2026arXiv260612205A,2026ApJ..1011L..53F}} \\
\hline
\spinsubpop & \parbox[t]{0.55\textwidth}{Assumes two subpopulations. The $\chi_1$ distribution is modeled by two truncated Gaussian distributions, one with a mean that is free to vary, and one with a mean fixed at $\chi_1=0.69$. All other parameters are fit separately between the two subpopulations.} & \parbox[t]{0.25\textwidth}{\centering App.~\ref{app:spinsubpop}, \cite{2026ApJ..1001L..40F}} \\
\hline
\isolatedpeak $^\dagger$ & \parbox[t]{0.55\textwidth}{Assumes three subpopulations. The $m_1$ distribution is modeled by two truncated Gaussian distributions for the $\TenMsun$ and $\ThirtyFiveMsun$ peaks and a cubic spline for the continuum. Mass ratios and spins are modeled as independent cubic splines for each subpopulation, but redshift is shared between the three.} &\parbox[t]{0.25\textwidth}{\centering App.~\ref{app:isolatedpeak}, \cite{2023arXiv230401288G,2026ApJ..1005L..51A} \cite{alvarezlopez2026supportstructurenear20modot}}\\ \noalign{\vskip 4pt}
\hline
\linskew & \parbox[t]{0.55\textwidth}{Models \chieff as a one-dimensional skewed normal distribution whose mean, standard deviation, and skewness depend linearly on either $q$ or $z$. Assumes the PE prior for the \chip distribution.} & \parbox[t]{0.25\textwidth}{\centering App.~\ref{app:linskew}, \cite{2021ApJ...922L...5C,2025ApJ...990..147B,2026arXiv260527226T}} \\
\hline
\copcorr & \parbox[t]{0.55\textwidth}{Couples two marginal distributions into a joint distribution using a Frank copula, with a single parameter controlling the strength and sign of their correlation.} & \parbox[t]{0.25\textwidth}{\centering App.~\ref{app:qzcopula}, \cite{2022MNRAS.517.3928A,2023ApJ...958...13A,2026ApJ..1005L..51A}}\\
\hline
\fullpopMD  & \parbox[t]{0.55\textwidth}{Matches the functional form for the observed star formation rate, a smoothly broken power law in $1+z$.}& \parbox[t]{0.25\textwidth}{\centering App.~\ref{sec:md_model}, \cite{2014ARA\string&A..52..415M,2018ApJ...863L..41F}}\\ \noalign{\vskip 4pt}
\enddata
\end{deluxetable*}

To learn about the properties of the astrophysical population of merging \acp{CBC}, we employ a hierarchical Bayesian inference framework.
Three main ingredients are needed for this method: likelihoods for each of the sources in the catalog (represented using posterior samples and their associated prior values, Section~\ref{sec:PE}),
a method for calculating the selection effects of the detector network (performed using simulated signals, Section~\ref{sec:Injections}),
and a model for the distribution of source parameters.
With the assumptions of a Poisson process for the source population and that the data from each event are statistically independent, the population likelihood---i.e., the likelihood of all data passing our detection threshold---is
\begin{equation}\label{eq:population likelihood}
p(\{d_i\} {\mid} \Lambda) \propto N(\Lambda)^{N_\mathrm{obs}}  e^{- \xi(\Lambda) N(\Lambda)} \prod_{i=1}^{N_\mathrm{obs}} \int{\mathrm{d}\theta \mathrm{d}\Omega\, p(d_i {\mid} \theta, \Omega)\, p(\theta {\mid} \Lambda)}\, .
\end{equation}
Details on this likelihood can be found in, e.g., \citet{2004AIPC..735..195L,2015PhRvD..91b3005F,2019MNRAS.486.1086M, 2019PASA...36...10T, 2022hgwa.bookE..45V}; here we briefly describe its main elements.

The integrand is the single-event likelihood under the population model.
For any given source, $\theta$ are the \ac{GW} source parameters, such as masses, spins, redshift, and orientation,
and $\Omega$ are additional parameters describing the state of the detectors~\citep{2016PhRvL.116x1102A, GWTC:Methods}.
The last term, $p(\theta {\mid} \Lambda)$ is our model for the astrophysical distribution of source parameters, parametrized by a set of hyperparameters $\Lambda$, in whose values we are ultimately interested.
For each source $i$, $p(d_i {\mid} \theta)$ is the likelihood of the corresponding stretch of data, usually estimated by importance sampling of precomputed posterior draws assuming a fiducial population model.
We assume a $\Lambda$CDM cosmology based on inferred cosmological parameter values from \textsc{planck15}~\citep{2016A&A...594A..13P} throughout.

The prefactor to the integral accounts for selection effects; it depends on $N(\Lambda)$, which is the Poisson rate parameter controlling the expected number of sources that merged over the data-taking period.
The quantity $N_\mathrm{obs}$ is the total number of triggers that surpassed our threshold (here $N_\mathrm{obs}=\gwtcsixndet$).
Given an astrophysical model for the population, the fraction of sources expected to be detected is $\xi(\Lambda)$, which we numerically estimate by importance sampling a large set of detectable simulated sources \citep{2025PhRvD.112j2001E}; see Appendix A.2 of \citet{2026arXiv260527226T}.
In general, a higher number of such simulated sources is desired to reduce the uncertainty in the estimation of the instruments' selection effects, and hence in the population likelihood~\citep{2018CQGra..35n5009T,2019RNAAS...3...66F,2022arXiv220400461E,2023MNRAS.526.3495T,2025arXiv250907221H}.
Unless stated otherwise, throughout this work, we require a maximum variance of 1 on the population log-likelihood estimator \citep{2023MNRAS.526.3495T}.
This variance threshold is implemented as a sharp or smoothly-tapered cutoff \citep[e.g.,][]{2024PhRvX..14b1005C, 2025ApJ...978..153F,2025PhRvD.111f3043H, 2025JOSS...10.7753T}, and we explore the effects of different thresholds in Appendix~\ref{app:variance}.

While Equation~\eqref{eq:population likelihood} defines the population model in terms of the total number of mergers and the probability density,
we will also refer to the comoving source-frame merger rate density, ${\cal R}$,
defined such that
\begin{equation}
    N(\Lambda) = \int dz \, t_s \, {\cal R}\left(z \, {\mid} \Lambda\right) \frac{1}{(1 + z)} \frac{dV_c}{dz}.
\end{equation}
Here, the factor of $(1 + z)$ accounts for conversion between the source-frame time ($t_s$) and the detector-frame time, and $V_c$ is the comoving volume.
The quantity ${\cal R}$ is marginalized over all source parameters other than redshift, therefore, for other binary parameters, we report measurements of the differential merger rate density $d{\cal R}/d\theta$.

Following our previous works~\citep{2023PhRvX..13a1048A,2026ApJ..1005L..51A,2026arXiv260527226T}, we employ two broad classes of population models.
\emph{Strongly-parametrized} models construct $p(\theta {\mid} \Lambda)$ out of analytical distributions with simple components, e.g., combinations of power laws and Gaussians.
Within this framework, we can allow for correlations between parameters by directly modeling their joint distributions rather than the marginals.
Stronger models can yield narrower posteriors and perform more targeted searches for features, but they can be prone to systematic errors when they are poor fits to the data.

We also rely on \emph{weakly-parametrized models}, for which all or some of the marginal distributions cannot be written in terms of simple functions but are rather combinations of flexible bases such as splines or Gaussian processes.
These allow more flexibility in modeling one-dimensional distributions, as well as non-trivial correlations between parameters.
Typically, the extra flexibility of weakly-parametrized models comes at the expense of larger statistical uncertainties, less interpretable hyperparameters, and less intuitive prior morphologies.
None of our models are entirely weakly-parametrized; many use weakly-parametrized forms for some dimensions and strongly-parametrized forms for others (e.g., \pixelpop), and some use flexible components within an otherwise strongly-parametrized model (e.g., \gtwou).

To provide a sense of modeling impacts and to benefit from the positive qualities of both approaches, we quote outputs from both strongly- and weakly-parametrized models for all results, whenever possible.
Throughout this work, numerical results from strongly-parametrized models appear first in a sentence, followed by results from the weakly-parameterized \pixelpop model in parentheses.

A list of the models used in the paper, each with a short qualitative description, is given in Table~\ref{tab:models}.
Many of our strongly-parametrized models are provided as an installable python package~\citep{gwtc6-population-models}, and are implemented with the \texttt{gwpopulation}~\citep{2025JOSS...10.7753T} and \texttt{gwpopulation-pipe}~\citep{2021zndo...5654673T} population inference codes.
The default strongly-parametrized \ac{CBC} model, \fullpop, has changed since its previous iteration (\fullpopfive;~\cite{2026arXiv260527226T}) and now resembles \defbbh, with an additional power-law extending to \ac{NS} masses and separate mass ratio distributions for each of \ac{BNS}, \ac{NSBH}, and \ac{BBH}, as defined in Table~\ref{tab:rates}.
The default spin magnitude model has also been updated since \gwtcfive to include a second truncated Gaussian component which is allowed to differ in height between the two components.
More details are given in the works and appendices listed in the last column of Table~\ref{tab:models}.

\begin{table*}[ht]
\centering

\begin{tabular*}{0.95\textwidth}{@{\extracolsep{\fill}} lcccc c @{}}
\hline
\hline
Type & \ac{CBC}$^{\ast}$ & \ac{BNS}$^{\ast}$ & \ac{NSBH}$^{\ast}$ & \ac{BBH}$^{\dagger}$ & {IMBH}$^{\dagger}$\\
\hline
$m_1$ range & $m_1 \in [1, 500] \, \Msun$ & $m_1 \in [1, 2.5] \, \Msun$ &  $m_1 \in [2.5, 200] \, \Msun$ & $m_1 \in [2.5, 200] \, \Msun$ & $m_1 \in [100, 500) \, \Msun$  \\
$m_2$ range & $m_1 \in [1, 500] \, \Msun$ & $m_2 \in [1, 2.5] \, \Msun$ &  $m_2 \in [1, 2.5] \, \Msun$ & $m_2 \in [2.5, 200] \, \Msun$ & $m_2 \in [100, 500) \, \Msun$   \\
\hline
\fullpop & $\CIPlusMinus{\RateEstimates[fp_cbc_limits]}$ & $\CIPlusMinus{\RateEstimates[fp_bns_limits]}$ & $\CIPlusMinus{\RateEstimates[fp_nsbh_limits]}$ & $\CIPlusMinus{\RateEstimates[fp_bbh_z02_limits]}$  &$ \leq \RateEstimates[fp_imbh_z02_limits][95th percentile] \times 10^{-3}$ \\ 
\pixelpop & $\CIPlusMinus{\RateEstimates[pp_cbc_limits]}$ & $\CIPlusMinus{\RateEstimates[pp_bns_limits]}$ & $\CIPlusMinus{\RateEstimates[pp_nsbh_limits]}$ & $\CIPlusMinus{\RateEstimates[pp_bbh_z02_limits]}$ &$\leq \RateEstimates[pp_imbh_z02_limits][95th percentile] \times 10^{-3}$  \\ 
\hline
Joint & $\RateEstimates[joint_cbc_limits][5th percentile] \text{--}  \RateEstimates[joint_cbc_limits][95th percentile]$ & $\RateEstimates[joint_bns_limits][5th percentile] \text{--}  \RateEstimates[joint_bns_limits][95th percentile]$ & $\RateEstimates[joint_nsbh_limits][5th percentile] \text{--}  \RateEstimates[joint_nsbh_limits][95th percentile]$ & $\RateEstimates[joint_bbh_z02_limits][5th percentile] \text{--}  \RateEstimates[joint_bbh_z02_limits][95th percentile]$ & $ \leq \RateEstimates[joint_imbh_z02_limits][95th percentile] \times 10^{-3}$  \\ 
\hline
\end{tabular*}

    \caption{Merger rates in units of $\perGpcyr$ of the different categories of \acp{CBC} based on the \fullpop and \pixelpop models. 
    The bottom row shows the joint merger rate, calculated as the union of two $90\%$ credible intervals.
    The columns marked with $\ast$ report the merger rates at $z=0$, while those marked by a $\dagger$ report them at $z = 0.2$ as that is approximately the redshift at which we most precisely measure the \ac{BBH} rates.
    }
    \label{tab:rates}
\end{table*}

\begin{figure*}[ht]
	\centering
	    \includegraphics[width=1.0\textwidth]{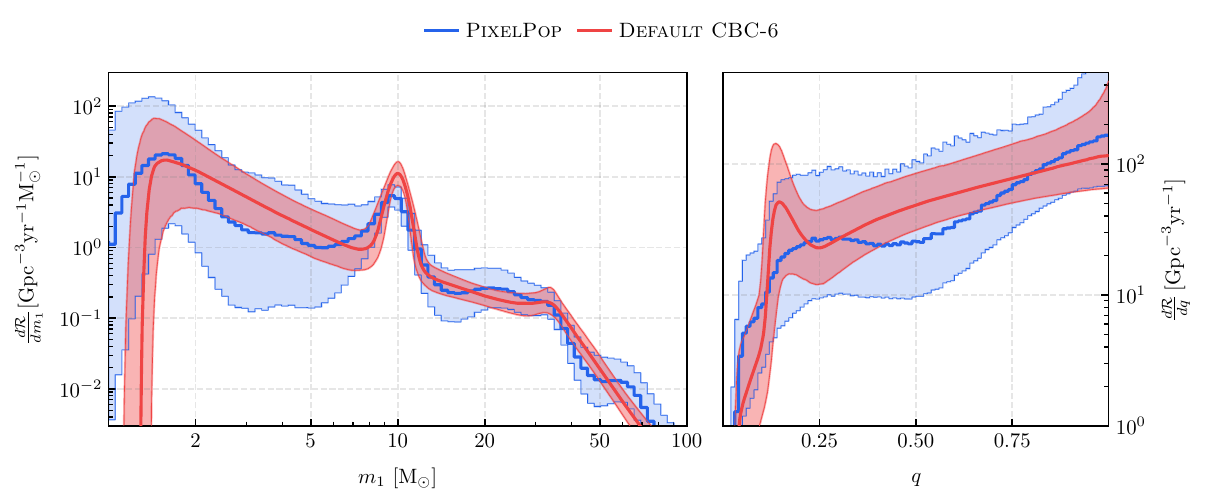}
	    \caption{The local merger rate density of all \ac{CBC} primary masses (\emph{left}), and mass ratios (\emph{right}) inferred using \fullpop (\emph{red}) and \pixelpop[m_1][q] (\emph{blue}).
        In this and all subsequent figures, the solid lines show the median merger-rate density for each model, with the shaded bands depicting the $90\%$ credible regions. 
        The peak in the mass ratio distribution at ${\sim} 0.15$ corresponds to \ac{NSBH} mergers which have unequal component masses by definition.
        }
        \label{fig:p_m1q}
\end{figure*}

\textbf{Figures:} We report our measurements of binary source parameters by drawing posterior samples from the population hyperparameters, $\Lambda$, to obtain either $p(\theta {{\mid}} \Lambda)$ or the differential merger rate density.
When showing one-dimensional distributions, we indicate the median over hyperposterior draws with solid lines and $90\%$ symmetric credible regions with shaded bands.
Some figures forego the median solid line for readability.
For two-dimensional contour plots, we show the median, with $20$ evenly-spaced contours in $\ln\left(\frac{p(\theta)}{\max{p(\theta)}}\right)$ (as explicitly shown in the color bar of Figure~\ref{fig:population corner}) unless otherwise stated.
\pixelpop tends to revert to its prior in regions with a low number of detections, resulting in widened credible intervals and higher posterior means for the per-bin merger rates, which should not be confused with a \emph{measured} increase in the merger rate~\citep{2025PhRvD.111f3043H}.
That said, regions with a dearth or absence of detections may be highly informative if the detector network is sensitive to those regions.
\section{\ac{CBC} Mass Distributions}
\label{sec:mass}

Here, we present one-dimensional component mass and mass ratio distributions of all \acp{CBC}. 
We identify several robust features in the component mass distributions and provide merger rates in different astrophysically-relevant mass bins.
Our findings are broadly consistent with our \gwtcfive analysis \citep{2026arXiv260527226T}.

We present our estimates of the rates of stellar-mass \ac{BBH}, \ac{BNS}, \ac{NSBH}, and \ac{IMBH} mergers in Table~\ref{tab:rates}.
For consistency with our previous publications, the \ac{BBH} rates in Table~\ref{tab:rates} are calculated at $z=0.2$ and all other rates are calculated locally ($z=0$).
The local merger rate of \acp{BBH} is $\CIPlusMinus{\RateEstimates[fp_bbh_limits]}$ ($\CIPlusMinus{\RateEstimates[pp_bbh_limits]}$).
Even small amounts of modeling uncertainty can heavily impact the estimated rates, especially in regions where data are sparse (i.e., at the lowest and highest masses), so we report rates based on two different models to demonstrate the effects of this uncertainty.

Since \gwtcsix includes no new \acp{CBC} with significant support below a component mass of $2.5\,\Msun$, the upper bounds of the rates for \ac{NSBH} and \ac{BNS} mergers are lower than in \gwtcfive, though much of this decrease is also driven by updated modeling choices (Appendix~\ref{app:gwtc5 comparison}).
\textbf{The inferred \ac{BNS} merger rate} ($\CIPlusMinus{\RateEstimates[fp_bns_limits]}\,\perGpcyr$ with \fullpop) \textbf{now lies below the original estimate after the observation of GW170817} ($1540^{+3200}_{-1220}\,\perGpcyr$, \citealt{2017PhRvL.119p1101A}) \textbf{to greater than $\boldsymbol{95\%}$ credibility.}

We define an \ac{IMBH} source category comprising binaries with both $m_1, m_2 \in [100, 500]\,\Msun$, a wider range than that presented in \cite{2026arXiv260527226T}.
While the \ac{LVK} detector network can detect \acp{CBC} with component masses in this mass range, the sensitivity drops significantly beyond ${\sim} 200\, \Msun$ \citep{2022A&A...659A..84A, GWTC:Methods}. The most massive \ac{BBH} in \gwtcsix, GW231123\_135430 (hereafter GW231123), has negligible support for source-frame component masses above $200\,\Msun$~\citep{2025ApJ...993L..25A} under standard \ac{PE} priors.
The dearth of observations in this mass range allows us to place an upper bound on the rate in this range, though the upper bound is likely driven by model extrapolations from lower masses, given the lack of events and relatively low detector sensitivity.

The left panel of Figure~\ref{fig:p_m1q} shows the local \ac{CBC} differential merger rate as a function of the primary mass, marginalized over mass ratio. 
We use \fullpop as our strongly-parametrized model and \pixelpop[m_1][q] as our weakly-parametrized one.
The overall agreement between these two models indicates that the shape of the primary mass distribution is largely determined by the observed events rather than modeling assumptions. 
Both models find that the \ac{CBC} rate is highest at low primary masses and declines almost monotonically towards the high-mass end, with features at $m_1{\sim}1.5\,\Msun$, \TenMsun, and \ThirtyFiveMsun.
Given the large uncertainty in the rate of \ac{BNS} mergers, it is not clear if the global maximum of the differential merger rate occurs at $m_1{\sim} 1.5\,\Msun$ or at $m_1\TenMsun$.
The following subsections investigate these features in greater detail.

\subsection{NS masses and the lower mass gap}
\label{sec:2Msun}
The feature at $m_1{\sim}1.5\,\Msun$ may either be a peak or a broader plateau with a slow roll-off.
Using \fullpop, we find a local maximum in the mass distribution at $\CIPlusMinus{\OnePointFiveMsunPeakStats[FullPopSixm1q][PeakInOneToThreeMsun]}\,\Msun$.
However, with \pixelpop, we find that the rate in the range $[1.1\,\Msun, 2\,\Msun]$ is larger than that in the range $[2\,\Msun, 2.9\,\Msun]$ at only $\OnePointFiveMsunPeakStats[PixelPopCBCm1q][FractionRatesInOnePointOneToTwoMsunGeqRatesInTwoToTwoPointNineMsun]\%$ credibility.
We therefore cannot rule out a plateau-like structure.
Additionally, models that separately consider \acp{NSBH} and \acp{BNS} do not find such a peak \citep{2023MNRAS.518.5298B}, so this may not be a generic feature of all \acp{NS}.
The morphology of the ${\sim}1.5\,\Msun$ feature heavily impacts the inferred \ac{BNS} rate, with models that produce a sharper peak resulting in higher rates than inherently flatter models.
Future \ac{BNS} or \ac{NSBH} detections are needed to obtain a clearer picture of the \ac{NS} mass distribution.
 
Regardless of the exact morphology of the $1.5\,\Msun$ feature, the merger rate declines above it: the differential merger rate is higher at $1.5\,\Msun$ than at $5\,\Msun$ at $\OnePointFiveMsunPeakStats[FullPopSixm1q][FractionRatesAtOnePointFiveGeqFiveMsun]$\% ($\OnePointFiveMsunPeakStats[PixelPopCBCm1q][FractionRatesAtOnePointFiveGeqFiveMsun]$\%) credibility.
As with previous versions of the catalog~\citep{2022ApJ...931..108F,2026ApJ..1005L..51A,2026arXiv260527226T,2026arXiv261214157C}, \textbf{we still disfavor a completely empty gap between $\boldsymbol{3 \text{--} 5\,\Msun}$}: the first percentile of the merger rate is $\OnePointFiveMsunPeakStats[FullPopSixm1q][RateInLowerMassGap][1st percentile]\,\perGpcyr$ $(\OnePointFiveMsunPeakStats[PixelPopCBCm1q][RateInLowerMassGap][1st percentile] \,\perGpcyr$) in the $3 \text{--} 5\,\Msun$ region, whereas the minimum merger rate that can be probed with current detectors is roughly $\LegredLowerMassGapBound[LowerBound]\,\perGpcyr$ \citep[see Appendix F of][]{2026PhRvD.114j3023L}.

\begin{table}
	\centering
    \begin{tabular*}{0.46\textwidth}{@{\extracolsep{\fill}} lcc @{}}
\hline
\hline
Metric & \fullpop & \pixelpop \\
\hline
Peak location & $\CIPlusMinus{\TenMsunPeakStats[FullPopSixm1q][PeakTenMsun]} \, \Msun$ & $\CIPlusMinus{\TenMsunPeakStats[PixelPopCBCm1q][PeakTenMsun]} \, \Msun$ \\
$\%$ of \acp{BBH} with $m_1\TenMsun$ & $\CIPlusMinus{\TenMsunPeakStats[FullPopSixm1q][RatesPercentage10MsunToGeq2Point5]}\%$ & $\CIPlusMinus{\TenMsunPeakStats[PixelPopCBCm1q][RatesPercentage10MsunToGeq2Point5]}\%$ \\
Peak height relative to continuum & $\CIPlusMinus{\TenMsunPeakStats[FullPopSixm1q][PeakTenMsunExcessHeight]}$ & $\CIPlusMinus{\TenMsunPeakStats[PixelPopCBCm1q][PeakTenMsunExcessHeight]}$ \\
FWHM at $m_1 \TenMsun$ & $\CIPlusMinus{\TenMsunPeakStats[FullPopSixm1q][PeakTenMsunFWHM]} \, \Msun$ & $\CIPlusMinus{\TenMsunPeakStats[PixelPopCBCm1q][PeakTenMsunFWHM]} \, \Msun$ \\
Gaussian standard deviation & $\CIPlusMinus{\TenMsunPeakStats[FullPopSixm1q][PeakTenMsunStdDev]} \, \Msun$ & \textemdash \\
\hline
\end{tabular*}
    \caption{ 
        Peak height and width according to \fullpop (\emph{left column}) and \pixelpop[m_1][q] (\emph{right column}).
        The rows correspond to
       the location of the peak,
        the percentage of all \acp{BBH} with $m_1 \in \TenMRange$,
        the ratio of the height of the peak to that of the continuum power law (inferred as a direct hyperparameter for \fullpop and with fit to the hyperposterior draws for \pixelpop) in units of $\perGpcyr\, \Msun^{-1}$,
        the full-width-half-maximum of the distribution for $m_1 \in \TenMRange$,
        and the standard deviation of the Gaussian with which \fullpop models the peak.
    }
    \label{tab:ten msun}
    \vspace{-10pt}
\end{table}

\begin{figure*}
    \centering
    \includegraphics[width=\textwidth]{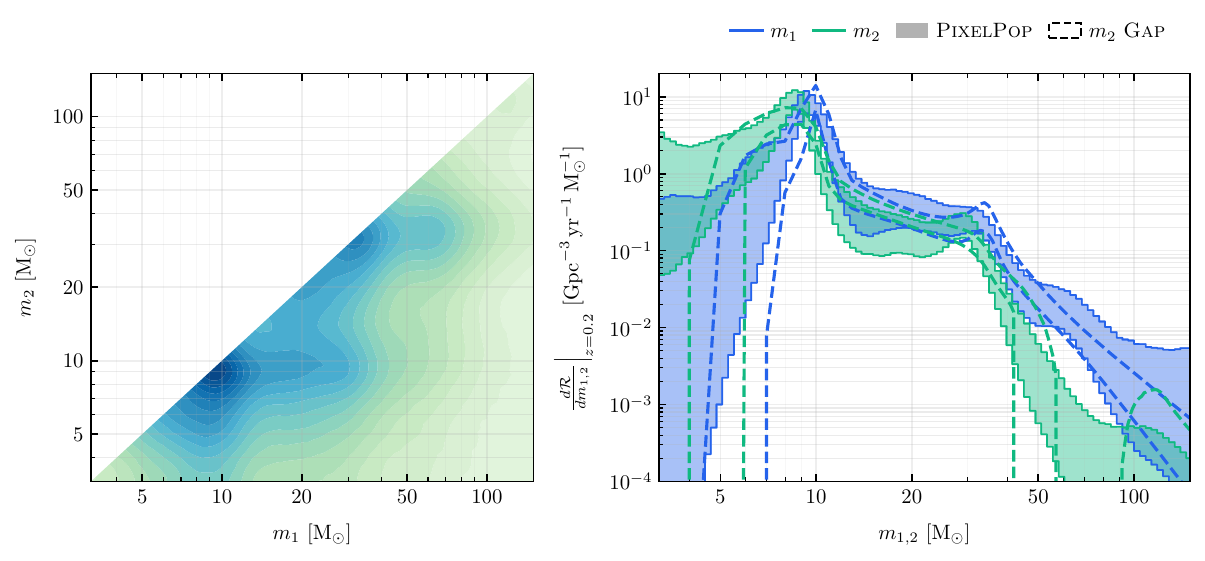}
    \caption{ \emph{Left:} Joint $m_1$--$m_2$ distribution inferred by \pixelpop[m_1][m_2].
        \emph{Right:} Marginal \ac{BBH} primary ($m_1$, \emph{blue}) and secondary ($m_2$, \emph{green}) mass distributions reconstructed using \pixelpop[m_1][m_2] (\emph{filled}) and \mtwogap (\emph{dashed unfilled}). 
    The peak and subsequent drop at $\ThirtyFiveMsun$ appear more pronounced in $m_2$ than in $m_1$, and $m_1{\sim}60\,\Msun$ \acp{BH} preferentially pair with secondary components at or below this peak.
    Unlike Figure~\ref{fig:p_m1q}, we only include \acp{BBH} here, as \mtwogap does not model the \ac{NS} spectrum.
    The $m_2{\sim}100\,\Msun$ mode observed in \mtwogap is probably driven by a single event, GW231123.
    }
    \label{fig:p_m1m2}
\end{figure*}

\subsection{Peak at $m_1\TenMsun$}
\label{sec:10Msun}
The narrow ($\lesssim 2\,\Msun$ wide) peak at $m_1\TenMsun$ corresponds to the global maximum of the \ac{BBH} primary mass distribution and contains approximately half of all \acp{BBH}. 
In \gwtcsix, we locate it at $\CIPlusMinus{\TenMsunPeakStats[FullPopSixm1q][PeakTenMsun]}\,\Msun$ ($\CIPlusMinus{\TenMsunPeakStats[PixelPopCBCm1q][PeakTenMsun]}\,\Msun$).
To facilitate comparison with theoretical studies, we characterize the height and width of the peak with four metrics, which we present in Table~\ref{tab:ten msun}.
We adopt a primary mass range of $\TenMRange$ for this feature, roughly corresponding to three standard deviations away from the peak on either side.

The global maximum of the BH mass distribution has been identified at \TenMsun~since \gwtctwo~\citep{2021ApJ...913L...7A} with many analyses finding corroborating evidence for a peak at this location, rather than a simple turnover~\citep{2021ApJ...913L..19T,2022ApJ...924..101E,2023PhRvX..13a1048A,2023ApJ...955..107F,
2023arXiv230401288G,2024PhRvX..14b1005C, 2025arXiv250909123A, 2026ApJ..1005L..51A,2026arXiv260527226T,2026arXiv260523083G}
With \gwtcsix, we increase the resolution to which we constrain the morphology of the peak.
The location, sharpness, and relative over-density of this feature are useful empirical constraints for proposed formation pathways of \ac{BBH} mergers.
We discuss astrophysical implications of this feature in more detail in Section~\ref{sec:astroimplications}.
Additionally, such a narrow feature at the mode of the \ac{BBH} mass distribution has important implications for cosmology, 
as it can serve as a reference scale for the whole \ac{CBC} spectrum to infer the expansion rate of the Universe~\citep{2022PhRvL.129f1102E, 2022PhRvD.105f4030M, GWTC:Cosmology, 2026JCAP...09..045B}.

\subsection{Features at and above $m_1, m_2 \ThirtyFiveMsun$}
\label{sec:35Msun}
As in all of our previous studies since \gwtctwo \citep{2021ApJ...913L...7A, 2023PhRvX..13a1048A, 2026ApJ..1005L..51A, 2026arXiv260527226T}, \textbf{we find a turnover in the primary mass spectrum at $\boldsymbol{m_1\ThirtyFiveMsun}$}.
With \fullpop, we model the turnover in $m_1$ with a broken power law, inferring a slope of $\alpha_2 = \CIPlusMinus{\mass[FullpopSixm1q][alpha_2]}$ below the break point of $\CIPlusMinus{\mass[FullpopSixm1q][break_mass_2]}\, \Msun$ and $\alpha_3 = \CIPlusMinus{\mass[FullpopSixm1q][alpha_3]}$ above it.
We find $\alpha_3 > \alpha_2$ for all hyperposterior samples, which indicates a steeper decline above the break point than below it, consistent with our \gwtcfive result~\citep{2026arXiv260527226T}.

The joint $m_1$--$m_2$ distribution shows that secondary masses are largely confined below $\ThirtyFiveMsun$, while the primary mass extends well beyond this mass.
In other words, \textbf{systems with $\boldsymbol{m_1\gtrsim33\,\Msun}$ preferentially pair with secondaries at or below $\boldsymbol{\ThirtyFiveMsun}$}.
This morphology can be seen in the left panel of Figure~\ref{fig:p_m1m2}, where there is a horizontal band at constant $m_2\ThirtyFiveMsun$ and a sharp drop in the rate above it. 
This is consistent with analyses of previous versions of the catalog~\citep{2024ApJ...962...69F, 2024ApJ...960...65S, 2026arXiv261009834A}.
The exception to this pairing is the small island at $m_1,m_2\sim120\,\Msun$, driven entirely by GW231123~\citep{2026Natur.652..874T}.
The horizontal band in the two-dimensional mass distribution shapes the one-dimensional distributions shown in Figure~\ref{fig:p_m1m2} (right panel), which we infer using \mtwogap \citep{2026Natur.652..874T} and \pixelpop[m_1][m_2].

\textbf{Although its existence in the primary mass distribution remains unclear, the secondary mass distribution shows strong evidence for a peak at $\boldsymbol{m_2\ThirtyFiveMsun}$}.
\pixelpop[m_1][m_2] locates the primary and secondary peaks at $m_1=\CIPlusMinus{\ThirtyFiveMsunPeakStats[PixelPopBBHm1m2][PrimaryMassPeakThirtyFiveMsun]}\,\Msun$ and $m_2=\CIPlusMinus{\ThirtyFiveMsunPeakStats[PixelPopBBHm1m2][SecondaryMassPeakThirtyFiveMsun]}\,\Msun$.
At the posterior medians of these peak locations, we find that the differential merger rate exceeds the rate of a continuum power law at the $\ThirtyFiveMsunPeakStats[PixelPopBBHm1m2][PrimaryMassPeakThirtyFiveMsunSignificance]\%$ and $\ThirtyFiveMsunPeakStats[PixelPopBBHm1m2][SecondaryMassPeakThirtyFiveMsunSignificance]\%$ levels for $m_1$ and $m_2$, respectively.
We have tested various metrics of feature significance and found that the significance of the peak in the primary mass distribution fluctuates with different analysis choices and never reaches $>98\%$ credibility, whereas we consistently find that the secondary mass distribution has a peak at high credibility.
If we restrict the mass ratio range to $q \in [0.8, 1]$ a peak in primary masses at this mass scale can be more easily identified \citep[see Figure~\ref{fig:pixelpop_icar_slices}][]{2026arXiv261218144H}.
As we show in Appendix~\ref{app:variance_default}, Monte-Carlo uncertainty also complicates the inference of the $m_1\ThirtyFiveMsun$ feature as sharper peaks introduce larger variance in the log-likelihood estimator.
While our \gwtcfive study \citep{2026arXiv260527226T} found the $m_1\ThirtyFiveMsun$ feature to be consistent with a change in slope to within observational uncertainty, this result may have been driven by the adopted variance threshold coupled with the smaller number of posterior samples available per event.
Our choice of waveforms, described in Section~\ref{sec:data}, differs from our previous studies and increases the number of \ac{PE} samples available for each event, reducing the overall Monte-Carlo variance.
Along with the improved \pixelpop kernel choice~\citep[Appendix~\ref{sec:pixelpop}][]{LIGO-T2600472}, the reduced Monte Carlo variance allow us to infer sharper structures.
Our \gwtcsix results are therefore more similar to those found in our \gwtcfour study \citep{2026ApJ..1005L..51A}, where a primary mass peak is somewhat preferred but not required by the data.
\begin{figure}[ht]
	\centering
	    \includegraphics[width=1.0\columnwidth]{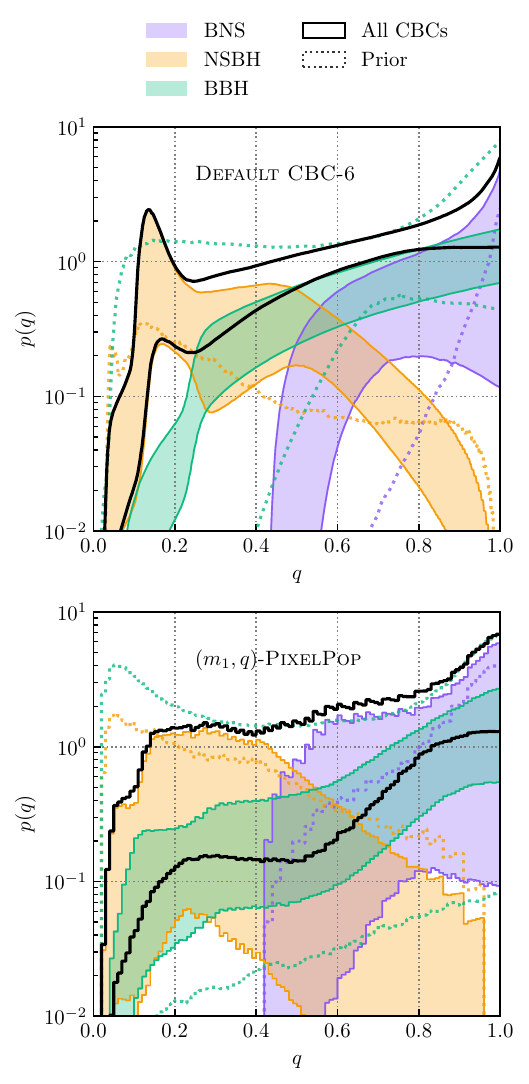}
	    \caption{The mass ratio distribution of \acp{BBH}, \acp{NSBH}, and \acp{BNS}, as inferred by \fullpop (\emph{top}) and \pixelpop[m_1][q] (\emph{bottom}).
        $90\%$ credible intervals on per-category prior distributions are shown in dotted lines, although the fifth percentile of the \ac{BNS} and \ac{NSBH} prior distributions lie below the lower axis limit.
        }
        \label{fig:three_qs}
\end{figure}

Hints of a primary-mass peak at $m_1{\sim}60\,\Msun$ have been identified in previous catalogs \citep{2021ApJ...913L..19T, 2023ApJ...946...16E, 2024MNRAS.527..298T, 2024arXiv240702460M, 2025PhRvD.111l3046G, 2026ApJ..1005L..51A, 2026arXiv260407456G, 2026arXiv260630144M, 2026JCAP...10..067P, 2026ApJ..1005L..54S, 2026arXiv260715431Z, 2026arXiv261218144H}.
We find tentative evidence for this feature using \pixelpop, but its morphology depends on the parameterization of the two-dimensional mass distribution, resembling a peak under \pixelpop[m_1][q] but a shelf under \pixelpop[m_1][m_2] (\fullpop does not explicitly model a peak near $m_1{\sim} 60\,\Msun$).
Additionally, its significance depends on mass ratio.
Within the $q\in[0.35,0.6]$ range, \pixelpop[m_1][q] finds a peak at $m_1{\sim} 60\,\Msun$ at \SixtyMsunPeakStats[PixelPopCBCm1q][PeakSixtyMsunMassRatioInPointThreeFiveToPointSix][Significance]\% credibility, up from \SixtyMsunPeakStats[PixelPopCBCm1q][PeakSixtyMsun][Significance]\% credibility when considering the full range of mass ratios (see also, Figure~\ref{fig:pixelpop_icar_slices} in Appendix~\ref{sec:pixelpop}).
The horizontal feature in the two-dimensional mass distribution at $m_2\ThirtyFiveMsun$ may account for this mass ratio dependence, as $m_1{\sim}60\,\Msun$ systems must have $q\lesssim0.6$ if the vast majority of secondary masses are confined below $\ThirtyFiveMsun$.
As we show in Section~\ref{sec:correlations}, the mass ratio distribution of \ac{BBH} with $m_1\gtrsim45\,\Msun$ broadly peaks at $q{\sim}0.5$; together with the broad inferred spin distribution of these binaries, this is consistent with hierarchically-formed ${\sim}60\,\Msun$ \acp{BH} pairing with $\ThirtyFiveMsun$ companions.

\subsection{Mass ratio distribution}
\label{sec:q}

The right panel of Figure~\ref{fig:p_m1q} shows the mass ratio distribution of the entire \ac{CBC} population.
We find that \textbf{the global \ac{CBC} mass ratio distribution is consistent with a peak at $\boldsymbol{q=1}$}, but it may peak anywhere above \mass[PixelPopCBCm1q][q_peak][5th percentile], as determined by the fifth percentile on the peak of the $q$ distribution inferred using \pixelpop.

Figure~\ref{fig:three_qs} shows the mass ratio distributions of \ac{BBH}, \ac{BNS}, and \ac{NSBH}, as defined by the mass ranges in Table~\ref{tab:rates}.
Several features in the per-category mass ratio distributions are driven by the category definitions, as can be seen by the prior distributions displayed with dotted lines.
For example, the $q$ distribution of \ac{NSBH} is asymmetric by definition (i.e. $q<1$), and the \ac{BNS} mass distribution spans a narrow range, forcing the support of its $q$ distribution between $0.4$ and unity. 
Thus, targeted hyperparameters for each source category may be more reliable indicators of the differences in mass ratio between categories than the distributions shown in Figure~\ref{fig:three_qs}.
\fullpop employs this strategy, fitting the mass ratio distribution with three separate power laws with spectral indices $\beta_{\rm BNS}, \ \beta_{\rm NSBH}$, and $\beta_{\rm BBH}$.
We find $\beta_{\rm BBH}=\CIPlusMinus{\mass[FullpopSixm1q][beta_BBH]}$ for the \ac{BBH} power law.
The mass ratio distributions of the \ac{NS}-containing events are less well-constrained, with $\beta_{\rm NSBH} = \CIPlusMinus{\mass[FullpopSixm1q][beta_NSBH]}$ and $\beta_{\rm BNS} = \CIPlusMinus{\mass[FullpopSixm1q][beta_BNS]}$.
Based on its spectral index, the \ac{NSBH} mass ratio distribution is more asymmetric than that of \acp{BBH} ($\beta_{\rm NSBH} < \beta_{\rm BBH}$ to $\mass[FullpopSixm1q][betaNSBHLessBBHPercent]\%$ credibility), as observed by~\citet{2022ApJ...931..108F} and \citet{2023MNRAS.518.5298B} in \gwtcthree.
The posteriors on $\beta_{\rm NSBH}$ and $\beta_{\rm BBH}$ are constrained away from their priors.
The posterior on $\beta_{\rm BNS}$ is not well-constrained and is consistent with those of both $\beta_{\rm NSBH}$ and $\beta_{\rm BBH}$.
The peak in the global mass ratio distribution at $q{\sim} 0.15$ is driven entirely by \acp{NSBH}, and is mostly due to the inferred preference for negative $\beta_{\rm NSBH}$ combined with the low-mass-ratio tapering employed by \fullpop.

Section~\ref{sec:correlations} discusses correlations between mass ratio and other \ac{CBC} parameters, with Section~\ref{sec:mass modulations} investigating the mass ratio distributions as a function of $m_1$.

\section{\ac{CBC} Redshift Distribution}
\label{sec:redshift}
\begin{figure*}[ht!]
	\centering
	    \includegraphics[width=1.0\textwidth]{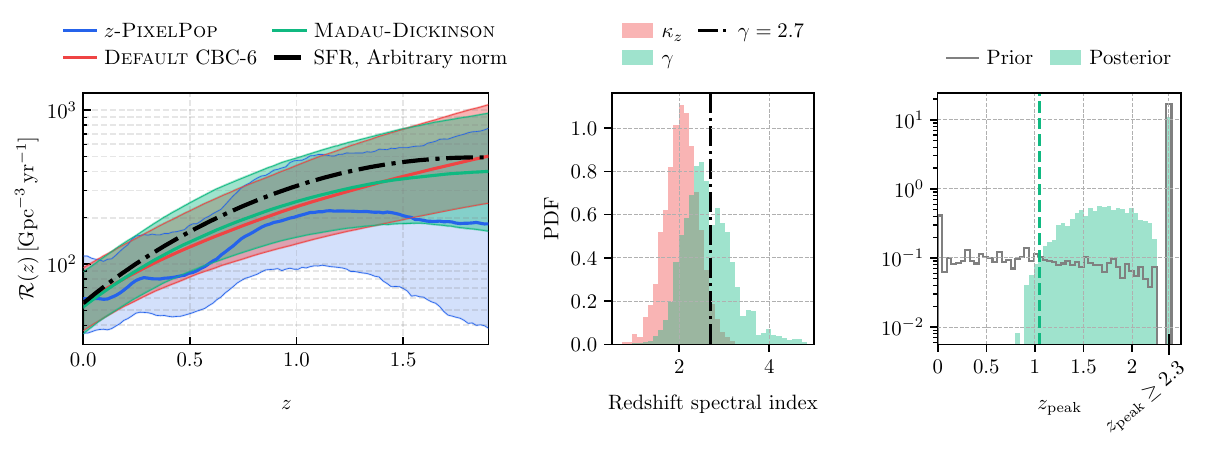}
	    \caption{\label{fig:p_z_oneD} The inferred \ac{CBC} redshift distribution (\emph{left}), value of the local redshift spectral index (\emph{center}), and the global maximum of the redshift distribution (\emph{right}). 
        The left panel shows results from \fullpop, \fullpopMD, and \pixelpop[z]. 
        The dot-dashed black line in the left panel shows the redshift evolution of the \ac{SFR} (arbitrary normalization).
        The middle panel depicts the posterior of the redshift spectral index for \fullpop ($\kappa_z$; \emph{red}) and the low-redshift spectral index from \fullpopMD ($\gamma$; \emph{green}). 
        The black vertical line ($\gamma = 2.7$) in the middle panel shows the constraint on $\gamma$ from~\citet{2014ARA&A..52..415M}.
        In the right panel, we show the posterior on \zp using the \fullpopMD model (Equation~\ref{eq:zpeak}).
        The dashed green line denotes the $99\%$ credible lower bound on \zp.
        The rightmost bin in the right panel is populated by hyperposterior samples for which the distribution peaks beyond $z=2.3$, which is far beyond the detectable range of \acp{CBC} in \ac{O4}.
        }
        \label{fig:zdist}
\end{figure*}

Here, we present the one-dimensional redshift distribution of all \acp{CBC}.
This is a departure from our previous publications, which only presented the redshift distribution of \acp{BBH}.
\acp{BBH} still drive the redshift results presented here;
very little difference in the shape of the redshift evolution is observed regardless of whether \ac{NS}-containing events are included in the analysis,
but the overall rate naturally increases when \ac{NS}-containing events are included. 
The merger rate per comoving volume is modelled as
\begin{equation}
    {\cal R}(z | \Lambda) = R_0 \psi(z | \Lambda),
\end{equation}
where $R_0$ is the local merger rate and $\psi(z | \Lambda)$ is the redshift evolution of the merger rate density, normalized such that $\psi(0 | \Lambda) = 1$.
We use \fullpop as our default strongly-parametrized redshift model and \pixelpop[z] as our weakly-parametrized one. 
The former models $\psi$ as a single power law, where $\psi(z | \Lambda) \propto (1 + z)^{\kappa_z}$.
The left panel of Figure~\ref{fig:p_z_oneD} shows the comoving source-frame redshift distribution inferred by the two analyses.
We estimate the \ac{CBC} rate at $z=0.2$ to be $\CIPlusMinus{\Redshift[FullPopPL][rates]} \, (\CIPlusMinus{\Redshift[zPixelPop][rates]}) \,  \perGpcyr$.
These rates are consistent with the corresponding \ac{CBC} rates inferred in~~\citet{2026arXiv260527226T} and represent a \Redshift[FullPopPL][percentFractionalRateReduction]$\%$ reduction in fractional statistical uncertainty over \gwtcfive when comparing the strongly-parametrized models.

With the updated \gwtcsix catalog, we find a redshift power-law index of $\kappa_z = \CIPlusMinus{\Redshift[FullPopPL][kappa]}$ under the \fullpop model; 
see the center panel of Figure~\ref{fig:p_z_oneD}.
For \acp{BBH}, we find $\kappa_z = \CIPlusMinus{\Redshift[DefaultBBH][kappa]}$ under the \defbbh model.
\textbf{Our $\boldsymbol{\kappa_z}$ measurement is consistent with the low-redshift evolution of the \ac{SFR} density}~\citep[]{2014ARA&A..52..415M}.
A \ac{CBC} rate evolution that matches the \ac{SFR} would require formation channels that have short delay times between star formation and merger~\citep{2024ApJ...976...23B, 2026arXiv260512858S}, though statistical uncertainties from \gwtcsix are still too large to place strong constraints on the delay time distribution of \acp{CBC}.

We also explore whether the redshift distribution's peak is observable in \gwtcsix.
For this, we use the strongly-parametrized \fullpopMD model, which is based on the Madau--Dickinson \ac{SFR} model \citep[][Appendix~\ref{sec:md_model}]{2014ARA&A..52..415M, 2020ApJ...896L..32C}.
The rightmost panel of Figure~\ref{fig:p_z_oneD} shows the posterior on the peak of the comoving merger rate, \zp, compared to its prior.
Posterior samples that do not exhibit a peak before our maximum considered redshift ($z=2.3$) are placed in the rightmost bin.

We do not find strong evidence for a peak in the redshift distribution:
a strongly-parametrized model that includes a peak has a log Bayes factor of $\log_{10}\mathcal{B} = \Redshift[FullPopMD][logBayesFactor]$ compared to one that does not.
Thus, the peak in the comoving merger rate is beyond our sensitive range,
and we place a lower limit: $\zp > \Redshift[FullPopMD][zpeak][1st percentile]$ to $99\%$ credibility.
This lower limit is consistent with the constraints on the redshift evolution made by combining the observed \gwtcfour events with the non-detection of a stochastic gravitational-wave background~\citep{2020ApJ...896L..32C} using LIGO--Virgo data up until April 2025~\citep{2026arXiv260823477T}.
Determining the location of the peak in the \ac{CBC} redshift distribution is key for many science applications~\citep{2020ApJ...896L..32C,2025AAS...24622603B,2026ApJ..1011..240A,2026arXiv260630144M}.
For example, the merger rate's peak directly affects the rate of strongly-lensed \ac{GW} signals and the amplitude of the stochastic \ac{GW} background of unresolved \acp{CBC}.

While we have focused on the one-dimensional redshift distribution here, Section~\ref{sec:subpops} describes the redshift distributions for different subpopulations, while Section~\ref{sec:chieff correlations} and Appendix~\ref{app:masszslices} discuss its correlations with \chieff, $q$, and $m_1$.

\section{\ac{BBH} Spin Distributions}
\label{sec:spins}

We present one-dimensional \ac{BBH} spin results under two different parametrizations.
We first consider the individual spin magnitudes $(\chi_1, \chi_2)$ and tilts $(\cos \theta_1, \cos \theta_2)$ of \ac{BBH} systems and then obtain a complementary view by considering the (often better-measured) effective inspiral and precessing spin parameters, $\chieff$~\citep{{2008PhRvD..78d4021R,2011PhRvL.106x1101A}} and $\chip$ \citep{{2011PhRvD..84b4046S, 2012PhRvD..86j4063S, 2015PhRvD..91b4043S}}. 
The latter are compressed descriptions of the spin degrees of freedom that encode mass-weighted projections of the component spins along and perpendicular to the orbital angular momentum, respectively. 
See \citet{GWTC:Introduction} for their mathematical definitions.
Unlike the previous sections, we do not include \ac{NS}-containing systems in the following analyses.

As we detail in Section~\ref{sec:correlations}, \ac{BBH} spin is highly correlated with mass and redshift on the population level.
The distributions presented in this section, which assume separability from all other parameters, are therefore incomplete descriptions of the data.
Furthermore, inference on the full \ac{BBH} distribution may be dominated by the features of the \TenMsun{} peak, as it comprises approximately half of the \ac{BBH} population~\citep{LIGO-T2600525}.
However, the precision offered by the full \ac{BBH} sample is beneficial in inferring spin properties, which are often poorly-measured in individual events \citep{2014PhRvL.112y1101V, 2016PhRvD..93h4042P, 2017PhRvD..95f4053V}.
We also note that neglecting to jointly model all component spin degrees of freedom can lead to spurious features---such as peaks in the distribution of spin tilts---in the component spin distributions \citep{2025PhRvD.112h3015V,2026arXiv260910753W}.
We therefore present a qualitative overview of the one-dimensional \ac{BBH} spin distributions below, and defer most quantitative statements to Section~\ref{sec:mass modulations}.

Relative to \gwtcfive, we find increased complexity and significance of structure in the two-dimensional \chieff--\chip distribution, higher certainty in the asymmetry of both the marginal \chieff and \chip distributions, new evidence that the spin tilt distribution deviates from isotropy, and a marginally heavier tail and narrower peak in the $\chi_1$ distribution.

\subsection{Spin magnitudes and tilts}
\label{sec:component spin}
\begin{figure*}[ht]
	\centering
	    \includegraphics[width=1.0\textwidth]{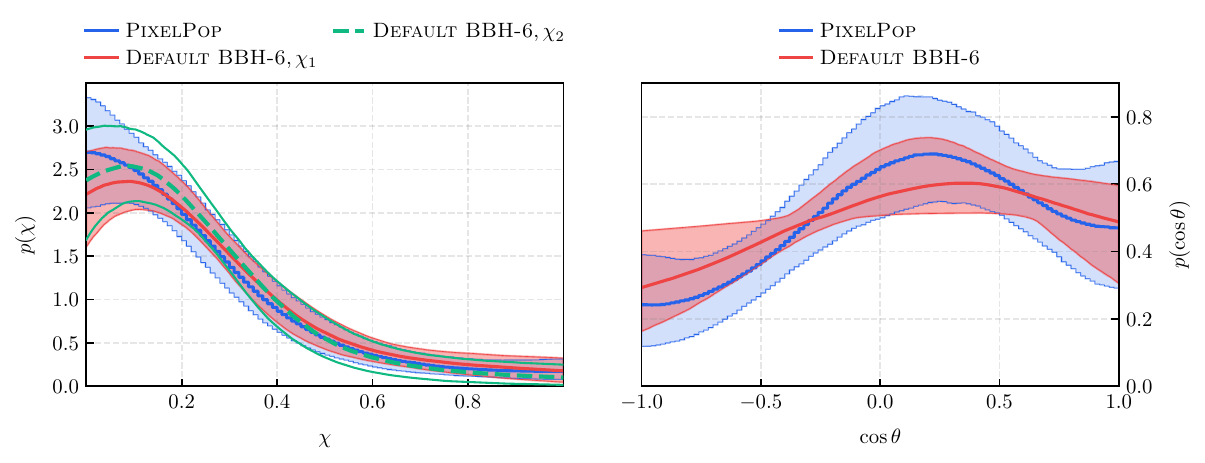}
	    \caption{\label{fig:p_bbh_component_spins} The inferred distribution of component spin magnitudes (\emph{left}) and tilts (\emph{right}).
		While spin tilts are assumed to be identical between components, the primary and secondary spin magnitude distributions are allowed to differ in the relative heights of the two Gaussian distributions within the strongly-parametrized model.
        In Appendix~\ref{app:defbbh}, we present the default spin magnitude model and model selection results in detail.
		}
\end{figure*}

\begin{figure*}[ht]
	\centering
	    \includegraphics[width=1.0\textwidth]{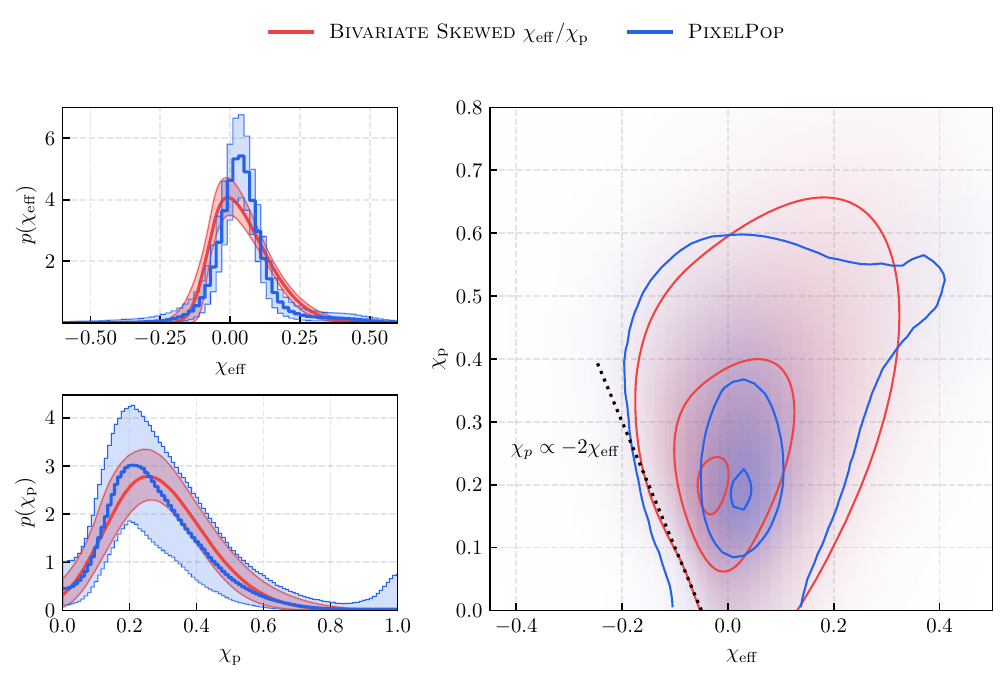}
	    \caption{
			\label{fig:bbh_effective_spins} Posterior distribution of effective spins in the \ac{BBH} population: $\chieff$ (\emph{top left}) and $\chip$ (\emph{bottom left}).
			The \bivskewnorm model is shown in red, while the \pixelpop[\chieff][\chip] model is shown in blue.
			The right panels show the joint distribution of $\chieff$ and $\chip$, with contours representing the fifth, $50$th, and $95$th percentiles, and a dotted line indicating the approximate shape of the $\chieff$--$\chip$ cliff at the $90$th percentile contour. 
		}
\end{figure*}

Motivated by the identification of a small population of highly-spinning \acp{BBH} in previous catalogs \citep{2026arXiv260527226T,2026NatAs..10.1049A,2026PhRvL.137b1403B,2026PhRvD.114h3007T,2026arXiv261032935H,2026ApJ..1001L..40F, 2026PhRvL.137b1404P,2026arXiv260525980Q,2026ApJ...999L..30V,2026arXiv260715431Z}, the \defbbh model describes the spin magnitude distributions as a mixture of two Gaussians truncated on $[0, 1]$ (see Appendix~\ref{app:default models}).
The hyperparameters governing the two component spin distributions are identical, except that the mixing fractions may differ between the $\chi_1$ and $\chi_2$ distributions.
This is an increase in complexity from our previous spin magnitude model, which assumed independently and identically distributed spin magnitudes using a single Gaussian.

The left panel of Figure~\ref{fig:p_bbh_component_spins} shows the spin magnitude distributions inferred using the \defbbh model and the \pixelpop[\chi][\cos\theta] model. 
Compared to \gwtcfive, the updated model finds a slightly narrower distribution at low primary spins (governed by the first Gaussian component), with shallow but non-zero support at high spins ($\chi_1\gtrsim0.5$, governed by the second Gaussian component), leading to an overall non-Gaussian $\chi_1$ distribution.
While the support at high $\chi_1$ is robust, we cannot determine whether it resembles a flat tail or a secondary peak because high Monte-Carlo variance in this part of parameter space prevents us from distinguishing between these morphologies.
The $\chi_2$ distribution has less preference for a high-spin tail and is fully consistent with a single truncated Gaussian at low $\chi_2$.
We infer that $\CIPlusMinus{\SpinMagnitude[DefaultBBH6][SpinMagnitudeLeqHalfPercent]}\%$
($\CIPlusMinus{\SpinMagnitude[PixelPop][SpinMagnitudeLeqHalfPercent]}\%$) of \acp{BH} have $\chi \leq 0.5$.
We present the default spin magnitude model and model selection results in more detail in Appendix~\ref{app:defbbh}, and show the effects of Monte-Carlo variance in Appendix~\ref{app:variance_default}.

The \defbbh model describes spin tilts as an identically distributed mixture consisting of an isotropic and a Gaussian component (Appendix~\ref{app:defbbh}).
The \pixelpop[\chi][\cos\theta] model treats both spin magnitudes and tilts as independent and identically distributed draws from the same underlying distribution.  
The right panel of Figure~\ref{fig:p_bbh_component_spins} shows the spin tilt distribution, where spin tilts are defined at a fixed reference frequency (typically 20 Hz, but differing for some events) following our previous studies~\citep{2026arXiv260527226T, 2026ApJ..1005L..51A}; we have checked that the choice of reference frequency does not significantly impact our conclusions.
We find that $\CIPlusMinus{\SpinAlignment[DefaultBBH6][AlignedBHPercent]}\%$
($\CIPlusMinus{\SpinAlignment[PixelPop][AlignedBHPercent]}\%$) \acp{BH} are aligned to some degree with the orbital angular momentum (i.e., $\cos \theta > 0$).
The tilt distribution also shows a prominent excess near in-plane spins ($\cos\theta\approx0.2$).
Notably, unlike our analysis of \gwtcfive, \textbf{the data no longer allow a purely isotropic tilt distribution}; a horizontal line cannot be drawn through the credible intervals in the right panel of Figure~\ref{fig:p_bbh_component_spins}.
Defining $Y \equiv P(\cos\theta>0)/P(\cos\theta<0)$ as our measure of anisotropy~\citep{2022A&A...668L...2V}, we find $Y>1$ at $\IFARsDefaultComponentSpin[ifar4e0][prefersAlignedTiltsAt]$\% ($\SpinAlignment[PixelPop][prefersAlignedTiltsAt]\%$) posterior credibility.
While our previous analyses \citep[e.g.,][]{2026arXiv260527226T} ruled out isotropy based on the $\chieff$ distribution, 
this is the first time an isotropic spin distribution is directly disallowed when analyzing spin tilts.

\subsection{Effective spin parameters}
\label{sec:effective spin}
Figure~\ref{fig:bbh_effective_spins} shows the joint and marginal inferred distributions of $\chieff$ and $\chip$ using the \bivskewnorm and the \pixelpop[\chieff][\chip] models.
We present the inferred probability distributions, rather than the merger-rate densities shown in the diagonal panels of Figure~\ref{fig:population corner}, which have narrower inferred credibility intervals as they do not convolve the shape uncertainty with the overall rate uncertainty.
Values of $\chieff=1$ ($-1$) correspond to maximal spins fully aligned (anti-aligned) with the orbital angular momentum, while $\chieff=0$ indicates no net spin along the orbital angular momentum.
Similarly, $\chip=1$ corresponds to maximal spins lying entirely in the orbital plane, while $\chip=0$ indicates no in-plane spin components.
\textbf{We find increased evidence for a correlation between $\boldsymbol{\chieff}$ and $\boldsymbol{\chip}$}: the Pearson correlation coefficient (Equation~\ref{eqn:corr}) between these two parameters is $\CIPlusMinus{\EffectiveSpinPearson[BivariateSkewed][PearsonR]}$ ($\CIPlusMinus{\EffectiveSpinPearson[PixelPop][PearsonR]}$), and is greater than zero at $\EffectiveSpinPearson[BivariateSkewed][PositiveCorrelationPercent]\%$ ($\EffectiveSpinPearson[PixelPop][PositiveCorrelationPercent]\%$) credibility.
In addition to this positive correlation, \textbf{we identify a sharp diagonal cliff in the joint $\boldsymbol{\chieff}$--$\boldsymbol{\chip}$ distribution} from $(\chieff,\chip)\approx(-0.2, 0.3)$ to $\approx(-0.05, 0)$, indicating a dearth of \acp{BBH} that have both negative \chieff and small \chip.
This implies that \acp{BBH} with spins below the orbital plane (negative \chieff) tend not to be perfectly anti-aligned with the orbital angular momentum of the binary, and instead have substantial in-plane spin components.
In contrast, \acp{BBH} with spins above the orbital plane take on a broader range of orbital alignments, as there is support for both low and high \chip at positive \chieff (see Appendix~\ref{app:variance_bivskewnorm}, Figure~\ref{fig:chip_slices_appendix}, and \citealt{2025ApJ...990..147B}).

\textbf{The marginal $\boldsymbol{\chieff}$ distribution is likely asymmetric about its peak} (top-left panel of Figure~\ref{fig:bbh_effective_spins}).
We quantify this asymmetry with the \chieff distribution's skew, as defined in Appendix~\ref{app:bivskewnorm}.
We find model-dependent evidence for positive skewness, inferring a skew of $\CIPlusMinus{\EffectiveSpinSkewness[BivariateSkewed][ChiEffDistributionSkewness]}$ ($\CIPlusMinus{\EffectiveSpinSkewness[PixelPop][ChiEffDistributionSkewness]}$), meaning that the distribution is wider above the peak than below.
As in \gwtcfive, the strongly-parametrized model finds the \chieff distribution to be skewed at higher credibility than the weakly-parametrized one (Appendix~B.3 of \citealt{2026arXiv260527226T}).
These differences are consistent with model behavior on simulated data: explicitly inferring moments with strongly-parametrized models leads to their robust inference, while the ability of weakly-parametrized models to infer moments is highly prior-dependent, especially in multiple dimensions~\citep{2026arXiv261218010M}.
\pixelpop does, however, identify a shoulder at large positive $\chieff$ and large $\chip$, a feature which \bivskewnorm does not explicitly model.
Consistent with previous catalogs~\citep{2021ApJ...913L...7A, 2023PhRvX..13a1048A, 2026ApJ..1005L..51A, 2026ApJ...996...71H, 2026arXiv260527226T, 2026arXiv260728622R}, both models find that \ac{BBH} mergers are more likely to have small positive \chieff values than negative ones, but still support the existence of negative \chieff (i.e. misaligned) systems.

The shape of the effective spin distribution may be induced by correlations between \chieff and either $m_1$, $q$, or both~\citep{2022MNRAS.517.3928A,2023ApJ...958...13A}, as evidence for the \chieff distribution's skewness significantly decreases when $q$ and \chieff are allowed to correlate on the population level (see Section~\ref{sec:correlations}, Appendix~\ref{app:linskew}, and Appendix~\ref{app:chieff asymmetry}).
Alternatively, the skew may be caused by the fact that high-\chieff systems have longer inspirals and therefore louder signals, allowing us to make stronger claims about the positive side of the \chieff distribution than the negative side \citep[e.g.,][]{2017PhRvD..95f4053V,2018PhRvD..98h3007N}.

The marginal \chip distribution exhibits asymmetry, with an inferred skewness of $\CIPlusMinus{\EffectiveSpinSkewness[BivariateSkewed][ChiPDistributionSkewness]}$ ($\CIPlusMinus{\EffectiveSpinSkewness[PixelPop][ChiPDistributionSkewness]}$), though some positive skew is expected because $\chip$ is necessarily positive. Although the inferred distribution peaks at a small, nonzero value of \chip, the peak location and the inferred support near $\chip=0$ are sensitive to the detection threshold and Monte Carlo variance (Appendices~\ref{app:variance} and~\ref{app:ifars}; Figure~\ref{fig:chip_slices_appendix}). We therefore refrain from quantifying these features or using \chip alone to draw conclusions about the fraction of systems with nonzero in-plane spins.

\section{BBH Correlations and Subpopulations}
\label{sec:correlations}

Correlations in the \ac{BBH} population have been reported since \gwtcone~\citep{2020ApJ...894..129S}.
The most confident of these are between \chieff and other parameters \citep{2021ApJ...922L...5C, 2022ApJ...932L..19B}, which have been corroborated in all subsequent catalogs~\citep{2023PhRvX..13a1048A, 2022MNRAS.517.3928A, 2023ApJ...958...13A, 2026ApJ..1005L..51A, 2026arXiv260527226T}.
With the increased catalog size of \gwtcsix, a new understanding of these correlations is beginning to emerge.

Correlations between parameters in the \ac{BBH} population may be sourced by a single process that varies smoothly across parameter space, or be induced by the existence of two or more subpopulations that exhibit distinct features \citep{10.1111/j.2517-6161.1951.tb00088.x}.
We therefore discuss subpopulations and correlations simultaneously, showing results of models designed to perform a targeted search for distinct subpopulations (\isolatedpeak, \spinsubpop, and \gtwou) together with generalized models ideal for characterizing smooth or arbitrary correlations (\copcorr, \linskew, and \pixelpop).
Typical model comparison metrics such as Bayes factors cannot reliably distinguish between models with qualitatively different prior morphologies \citep[e.g.,][]{2024arXiv240902037C}, as is the case for these two sets of models.
Thus, we consider these two pictures on equal footing and do not attempt to determine which is a better descriptor of the data.
The key findings of this section are as follows:
\begin{enumerate}
    \item \textbf{We observe modulations in the $\boldsymbol{q}$ and $\boldsymbol{\chieff}$ distributions as a function of primary mass (Section~\ref{sec:mass modulations}, Figures~\ref{fig:mass modulations}, \ref{fig:mixture fraction}, and \ref{fig:m1 slices}).} 
    The widths of both the $\chieff$ and $q$ distributions evolve non-monotonically with $m_1$, leading to four distinct primary mass regions which we label in Figure~\ref{fig:mass modulations}.
    Two sets of regions (A $\cup$ C and B $\cup$ D) appear similar, but we discuss their potential differences below. 

    \item Within the subpopulations interpretation, \textbf{we identify two subpopulations with distinct $\boldsymbol{\chi_1, m_1, q}$, and $\boldsymbol{z}$ properties (Section~\ref{sec:subpops}, Figure~\ref{fig:subpops}).}
    The main subpopulation contains the majority of \acp{BBH}, has low spin magnitudes, a narrow mass ratio distribution peaked near unity, and a shallower redshift evolution.
    The subdominant subpopulation contains $\mathcal{O}(10\%)$ of all \acp{BBH} and exhibits large spin magnitudes, a broad mass ratio distribution, a steeper redshift evolution, and a high-mass tail.
    We use a weakly-parametrized model to search for a third subpopulation but do not find evidence that it is distinct from the main one.
    
    \item Within the correlations interpretation, \textbf{we continue to observe correlations between the $\boldsymbol{\chieff, q}$, and $\boldsymbol{z}$ distributions (Section~\ref{sec:chieff correlations}, Figure~\ref{fig:qzchi})}.
    Our results are consistent with our findings from previous catalogs, but with newly-emergent, model-dependent evidence for a correlation between $q$ and $z$.
\end{enumerate}
It is likely that all of these results are driven by the same multi-dimensional features in the data.

\subsection{The mass ratio and effective inspiral spin distributions evolve with mass}
\label{sec:mass modulations}
\begin{figure}[t!]
    \centering
    \includegraphics[width=\linewidth]{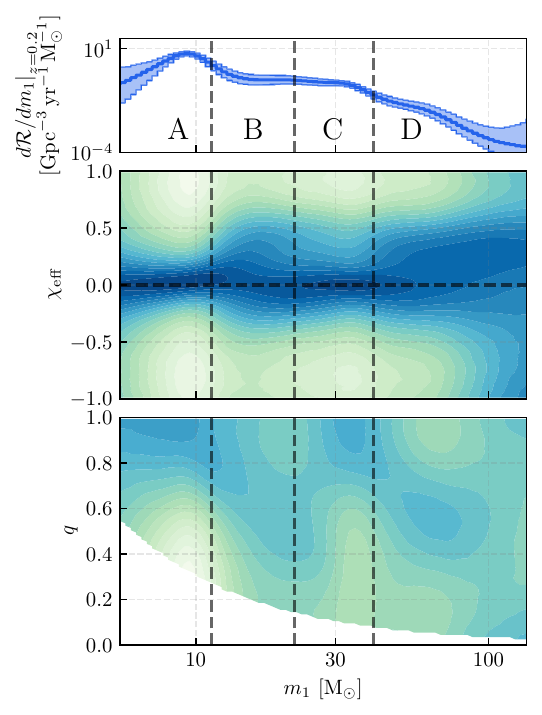}
    \caption{Evolution of the effective spin and mass ratio distributions with primary mass, as inferred by \pixelpop[m_1][q][\chieff].
    \emph{Top:} Primary mass distribution.
    \emph{Center:} The joint $m_1$--\chieff distribution, conditioned on $m_1$.
    \emph{Bottom:} The joint $m_1$--$q$ distribution, conditioned on $m_1$, with the same percentile contours as the center panel.
    The panels in this Figure correspond to the top left three panels of Figure~\ref{fig:population corner}, but include additional notation and condition on $m_1$ (as described in Section~\ref{sec:mass modulations}).
    The $q$ and \chieff distribution appear to co-evolve with $m_1$, creating distinct regions in mass space, which we label as \textsc{A, B, C,} and \textsc{D}.
    Vertical dashed lines indicate the median transitions between these regions, as described in the text and in Figure~\ref{fig:mixture fraction}.
    }
    \label{fig:mass modulations}
\end{figure} 
Consistent with previous analyses~\citep{2024ApJ...960...65S,2025PhRvD.112f3040A,2025PhRvD.112l3054S,2025ApJ...991...17R,2026arXiv260612205A,2026ApJ..1011L..53F,2026PhRvL.137b1404P,2026arXiv260728622R,2026ApJ...998L..20R,2026ApJ..1005L..54S, 2026arXiv261218144H}, we find evidence that the $q$ and \chieff distributions jointly evolve with primary mass.
In Figure~\ref{fig:mass modulations}, we show the joint \chieff--$m_1$ and $q$--$m_1$ distributions from \pixelpop[m_1][q][\chieff] alongside its marginal $m_1$ distribution.
For visualization, we plot the conditional distributions, $p(\chieff | m_1)$ and $p(q | m_1)$, so that features in the two-dimensional space can be identified without being confounded with the more stark features in the primary mass distribution.
We identify an apparent modulation of the \chieff distribution with primary mass in the middle panel.

\begin{figure}[t!]
    \centering
    \includegraphics[width=\linewidth]{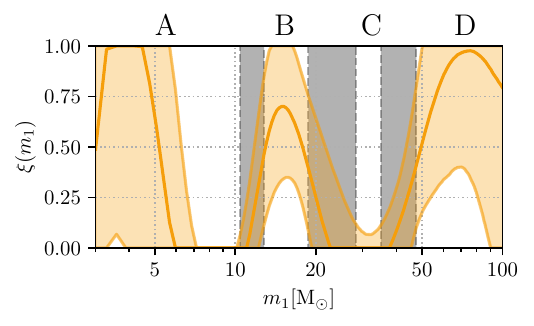}
    \caption{
    Posterior on the mass-dependent mixture fraction $\xi(m_{1})$ between a Gaussian and uniform \chieff component, inferred from the \gtwou model. 
    Here $\xi(m_{1})$ represents the fraction of systems with a uniform component. 
    The shaded bands indicate the 90\% interval for the masses at which the $\chieff$ distribution transitions between the Gaussian and uniform subpopulations.
    }
    \label{fig:mixture fraction}
\end{figure}

We confirm this using \gtwou, a strongly-parametrized model that allows the \chieff distribution to evolve with mass \citep[Appendix~\ref{app:gtwou};][]{2026arXiv260612205A, 2026ApJ..1011L..53F}.
The model employs a mass-dependent fraction of the population with a uniform effective inspiral spin, $\xi(m_1)$, versus a Gaussian distribution with mass-dependent moments.
Appendix~\ref{app:chieffchipmixture} includes a more detailed description of $\xi$ and shows that it is robust to modeling choices.
Figure~\ref{fig:mixture fraction} shows the posterior on $\xi(m_1)$ and confirms that the \chieff distribution modulates as a function of primary mass. 

\textbf{We identify four mass regions based on their $\boldsymbol{\chieff}$ distribution properties}, labeling them alphabetically in Figure~\ref{fig:mass modulations}.
The transitions between regions correspond to the primary masses at which $\xi$ exceeds or drops below $10\%$.
Between $3 \,\Msun$ and $\CIPlusMinus{\MassRegions[GtwoU][regionA][upperbound]}\,\Msun$ (\regA), the \chieff distribution peaks narrowly at small positive values and then broadens between $\CIPlusMinus{\MassRegions[GtwoU][regionB][lowerbound]}\,\Msun$ and $\CIPlusMinus{\MassRegions[GtwoU][regionB][upperbound]}\,\Msun$ (\regB).
In [$\CIPlusMinus{\MassRegions[GtwoU][regionC][lowerbound]}\,\Msun$, $\CIPlusMinus{\MassRegions[GtwoU][regionC][upperbound]}\,\Msun$] (\regC) it peaks narrowly near zero, broadening again above $\CIPlusMinus{\MassRegions[GtwoU][regionD][lowerbound]}\,\Msun$ (\regD).
In Table~\ref{tab:mass modulations}, we characterize this mass-dependent morphology with statistics of the \chieff distribution in each region under \pixelpop[m_1][q][\chieff] and \gtwou.

\begin{table*}
    \centering
\begin{tabular*}{\textwidth}{@{\extracolsep{\fill}} l c c c c c}
\hline
    Region & \multicolumn{3}{c}{\textsc{Gaussian + 2 Uniform}} & \multicolumn{2}{c}{\textsc{PixelPop}} \\
\cline{1-6}
    & Mass Range & $\chieff^{\mathrm peak}$ & $\%\,\chieff < 0$ & $\chieff^{\mathrm peak}$ & $\%\,\chieff < 0$ \\
\hline
A & $[3, \CIPlusMinus{\MassRegions[GtwoU][regionA][upperbound]}] \, \Msun$ & 
    $\CIPlusMinus{\XeffMassTable[GTwoU][RegionA][Peak]}$ &
    $\CIPlusMinus{\XeffMassTable[GTwoU][RegionA][NegChieff]}$ &
    $\CIPlusMinus{\XeffMassTable[PixelPop][RegionA][Peak]}$ &
    $\CIPlusMinus{\XeffMassTable[PixelPop][RegionA][NegChieff]}$ \\
B & $[\CIPlusMinus{\MassRegions[GtwoU][regionA][upperbound]}, \CIPlusMinus{\MassRegions[GtwoU][regionB][upperbound]}] \, \Msun$ & 
    $\CIPlusMinus{\XeffMassTable[GTwoU][RegionB][Peak]}$ &
    $\CIPlusMinus{\XeffMassTable[GTwoU][RegionB][NegChieff]}$ &
    $\CIPlusMinus{\XeffMassTable[PixelPop][RegionB][Peak]}$ &
    $\CIPlusMinus{\XeffMassTable[PixelPop][RegionB][NegChieff]}$ \\
C & $[\CIPlusMinus{\MassRegions[GtwoU][regionB][upperbound]}, \CIPlusMinus{\MassRegions[GtwoU][regionC][upperbound]}] \, \Msun$ & 
    $\CIPlusMinus{\XeffMassTable[GTwoU][RegionC][Peak]}$ &
    $\CIPlusMinus{\XeffMassTable[GTwoU][RegionC][NegChieff]}$ &
    $\CIPlusMinus{\XeffMassTable[PixelPop][RegionC][Peak]}$ &
    $\CIPlusMinus{\XeffMassTable[PixelPop][RegionC][NegChieff]}$ \\
D & $ > \CIPlusMinus{\MassRegions[GtwoU][regionC][upperbound]} \, \Msun $ & 
    $\CIPlusMinus{\XeffMassTable[GTwoU][RegionD][Peak]}$ &
    $\CIPlusMinus{\XeffMassTable[GTwoU][RegionD][NegChieff]}$ &
    $\CIPlusMinus{\XeffMassTable[PixelPop][RegionD][Peak]}$ &
    $\CIPlusMinus{\XeffMassTable[PixelPop][RegionD][NegChieff]}$ \\
    
\noalign{\vskip 2pt}
\hline
\end{tabular*}

    \caption{Summary statistics of the \chieff distribution in different mass regions, according to \gtwou  and \pixelpop.
    The rows correspond to the regions labeled in Figure~\ref{fig:mass modulations}.
    The first column is the location of the \chieff distribution's peak and the second column is the percentage of \acp{BBH} with negative \chieff.
    }
    \label{tab:mass modulations}
\end{table*}

\begin{figure*}
    \includegraphics[width=1.0\linewidth]{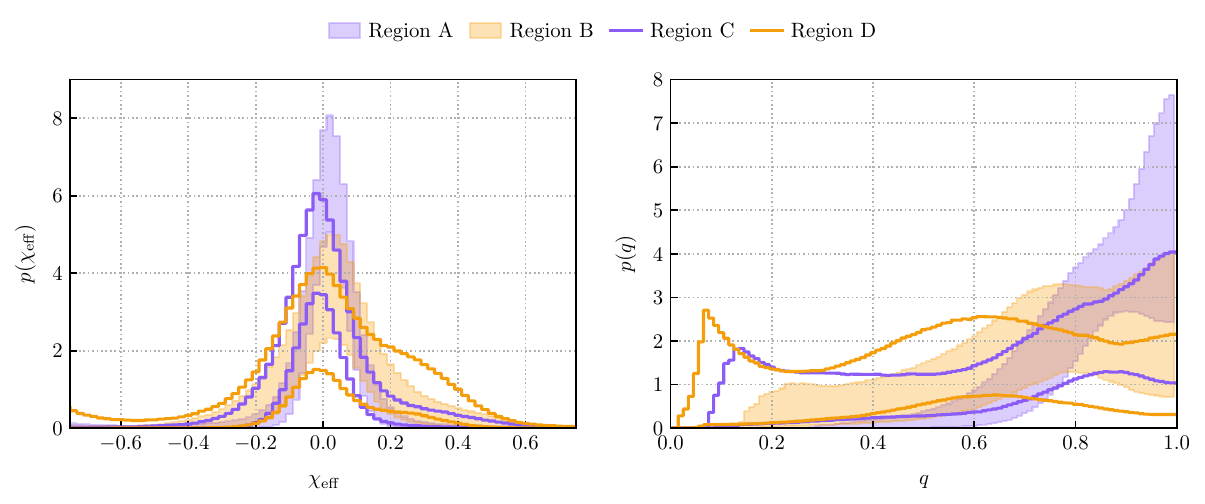} 
    \caption{\label{fig:m1 slices}
    The marginal \chieff \emph{(left)} and $q$ \emph{(right)} distributions in the four mass regions identified in Figure~\ref{fig:mass modulations}, as inferred by \pixelpop[m_1][q][\chieff]. 
    }
\end{figure*}

\textbf{The $\boldsymbol{q}$ distribution modulates on similar mass scales to $\boldsymbol{\chieff}$},
as shown in the bottom panel of Figure~\ref{fig:mass modulations}.
Despite the regions being constructed solely based on transitions in the \chieff distribution,
the $q$ distribution peaks near equal masses in regions \textsc{A} and \textsc{C} and is noticeably broader in regions \textsc{B} and \textsc{D}.
In the latter two regions, there are hints that the $q$ distribution peaks broadly near \result{$q\approx0.4$}, but it is also consistent with a relatively flat distribution across mass ratios.
Thus, it appears that regions \textsc{A} and \textsc{C} exhibit similar mass ratio and effective spin properties to one another, as do regions \textsc{B} and \textsc{D}. 
This similarity can be seen more explicitly in Figure~\ref{fig:m1 slices}, where we show the $q$ and \chieff distributions in each region as inferred by \pixelpop[m_1][q][\chieff]. 

In Figure~\ref{fig:m1 slices}, we show the $q$ and \chieff distributions in each region as inferred by \pixelpop[m_1][q][\chieff]; here the comparison between regions can be seen more explicitly. 
Regions \textsc{A} and \textsc{D} are distinct from each other in both \chieff and $q$.
Regions \textsc{B} and \textsc{C} are both consistent with all other regions within their posterior uncertainties, but \regB appears more similar to \regD while \regC appears more similar to \regA.
Previous studies similarly identified four $q$ regions in $m_1$~\citep[e.g.,][]{2026arXiv260700565F, 2026arXiv261218144H}. 
However, these regions were defined based on their $q$ distributions, resulting in slightly different mass transition values, as well as differing $q$ and $\chieff$ distributions for regions \textsc{B} and \textsc{C} than in this work.
These differences suggest that regions \textsc{B} and \textsc{C} are less robust to region definitions than the other two.

Despite their qualitative similarity, regions \textsc{A} and \textsc{C} may not be identical.
\RegA's \chieff distribution peaks at positive values at the $\GTwoUPeaksAC[GTwoU][PosChieffA]\%$ ($\PixelPopPeaksAC[PixelPop][PosChieffA]\%$) level, whereas the peak of the \chieff distribution in \regC is consistent with zero within its 90\% credible interval.
We infer that the \chieff distribution's peak in \regA is greater than that in \regC at the $\GTwoUPeaksAC[GTwoU][DiffAC]\%$ ($\PixelPopPeaksAC[PixelPop][DiffAC]\%$) level.
\RegC's mass ratio distribution may have a secondary mode at asymmetric masses while \regA's does not.
The narrow mass range in \regA suppresses asymmetric mass ratios, making us insensitive to such a secondary peak.
Further study, potentially with future, larger catalogs or targeted models \citep[e.g.,][]{2026ApJ..1007L..45W}, is needed to determine whether regions \textsc{A} and \textsc{C} differ.

\textbf{\RegA is the only region with a statistically significant peak at positive $\boldsymbol{\chieff}$.}
While it is possible that the peak in the mass-marginalized \chieff distribution presented in Section~\ref{sec:spins} is the result of an accumulation across mass scales, it may instead be driven by \regA, which dominates the population likelihood due to the high rate of \ac{BBH} mergers in the $10\,\Msun$ peak~\citep{LIGO-T2600525}.

Our findings are consistent with studies on \gwtcfour and \gwtcfive that also found spin and mass-ratio transitions in the primary mass distribution \citep{2026PhRvL.137b1403B, 2026ApJ..1011L..53F, 2026arXiv260527226T}.
Studies on \gwtcfive found hints of asymmetry in the mass-dependent \chieff distribution \citep{2026arXiv260612205A, 2026ApJ..1011L..53F}.
We find inconclusive evidence for this asymmetry here, with only a mild preference for it (see Appendices~\ref{app:chieffchipmixture} and \ref{app:chieff asymmetry}).

\subsection{Interpretation as multiple subpopulations}
\label{sec:subpops}
\begin{figure*}[ht!]
    \centering
    \includegraphics[width=1.05\linewidth]{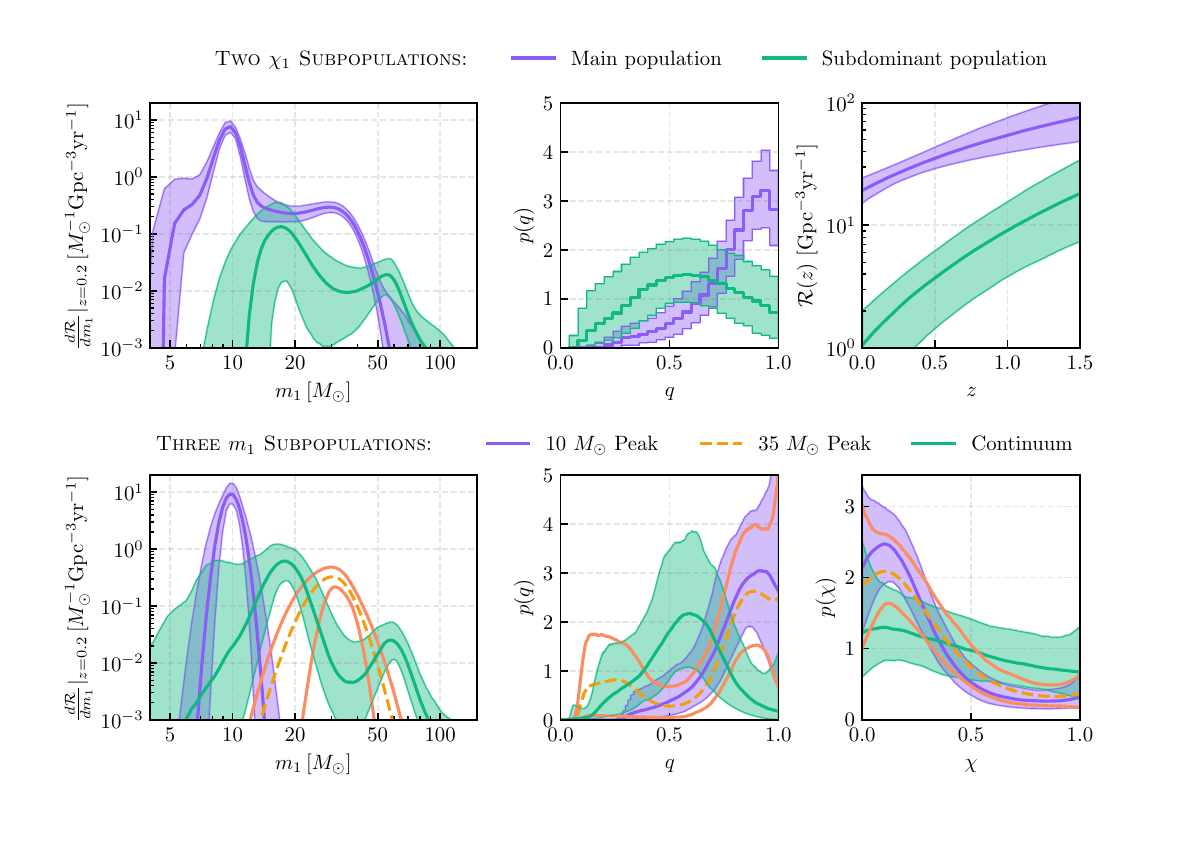}
    \caption{Population properties of different subpopulations as inferred by two independent models.
    \emph{Top row:} The marginal primary mass, mass ratio, and redshift distributions for the main population (\emph{violet}) and subdominant population with primary spin magnitudes centered on $\chi_1{\sim}0.7$ (\emph{green}), as reconstructed from the \spinsubpop model.
    Since the model is defined in terms of primary and secondary masses, the mass ratio distribution is approximated via Monte Carlo sampling and we show histograms for this parameter.
    All population properties differ between the two subpopulations, potentially explaining the modulations described in Section~\ref{sec:mass modulations} and correlations described in Section~\ref{sec:chieff correlations}.
    \emph{Bottom row:} The marginal primary mass, mass ratio, and spin magnitude distributions for the $10\,\Msun$ peak (\emph{violet solid filled}), $35\,\Msun$ peak (\emph{orange dashed unfilled}), and continuum populations (\emph{green}), as inferred by the \isolatedpeak model.
    Probability distributions (e.g., $p(q)$) are individually normalized for each subpopulation, whereas differential merger rates (e.g., $d\mathcal{R}/dm_1$) are not.
    }
    \label{fig:subpops}
\end{figure*} 

The above results point to the existence of at least two subpopulations characterized by distinct \chieff distributions, corresponding to the union of regions \textsc{A} and \textsc{C} and that of regions \textsc{B} and \textsc{D}.
If regions \textsc{A} and \textsc{C} are found to have different spin and/or mass ratio properties, this might support the existence of three or more subpopulations~\citep[as suggested by e.g.,][]{2022ApJ...933L..14L, 2023arXiv230401288G, 2024ApJ...960...65S, 2026PhRvL.137b1403B, 2026ApJ..1011L..53F, 2026arXiv260525994G, 2026ApJ..1005L..55R, 2026arXiv260600234P, 2026arXiv260525980Q}.

Thus motivated, we search for two or three subpopulations based on spin and mass properties, respectively. 
This targeted search offers a complementary view to that of Section~\ref{sec:mass modulations}.
We loosely define a subpopulation as a subset of the population with some properties that are clearly distinct from the rest.
We employ two models for this purpose: the strongly-parametrized \spinsubpop \citep{2026ApJ..1001L..40F} and weakly-parametrized \isolatedpeak \citep{2023arXiv230401288G} models, which we describe in more detail in Appendices~\ref{app:spinsubpop} and~\ref{app:isolatedpeak}, respectively.
Both models are parametrized in terms of component spin magnitudes and tilts rather than effective spins to aid in their astrophysical interpretability.
The two models differ in their treatment of both the spin and non-spin parameters, and comparing both models provides a test of modeling systematics.

The top row of Figure~\ref{fig:subpops} shows the distributions of $m_1$, $q$ and $z$ for the subdominant and main populations as inferred by \spinsubpop.
These two subpopulations exhibit differing properties in all three parameters, potentially explaining the modulations described in Section~\ref{sec:mass modulations} and correlations described in Section~\ref{sec:chieff correlations}.
\textbf{Relative to the main population, the subdominant, high-spin-magnitude population has a primary mass distribution that is shifted to higher values, a broader mass ratio distribution, and a steeper redshift evolution.} 
The 99th percentile of the subdominant (main) population's primary mass is $\mnn_{1, \mathrm{sub}}=\CIPlusMinus{\SpinSubPop[mNinetyNineSub]}\,\Msun$ ($\mnn_{1,\mathrm{main}}=\CIPlusMinus{\SpinSubPop[mNinetyNineMain]}\,\Msun$), and its mode is $\CIPlusMinus{\SpinSubPop[MassModeSub]}\,\Msun$ ($\CIPlusMinus{\SpinSubPop[MassModeMain]}\,\Msun$).
The subdominant population's redshift evolution is steeper than that of the main population to \SpinSubPop[SubFasterZMainPercent]\% credibility.
The differences we observe in these two populations have also been observed in \gwtcfour and \gwtcfive through multiple independent analyses \citep{2026arXiv260527226T, 2026PhRvL.137b1403B, 2026ApJ..1001L..40F, 2026ApJ..1011L..53F,2026arXiv260525994G, 2026PhRvL.137b1404P,2026arXiv260525980Q, 2026ApJ..1005L..55R,2026PhRvD.114h3007T,2026ApJ...999L..30V}.
However, the subpopulation's potential $m_1{\sim}60\,\Msun$ mode was not present in similar analyses on previous catalogs, emerging for the first time in \gwtcsix.
The subdominant population may therefore have two primary-mass modes, but their morphology is model-dependent and poorly constrained within each model.

The bottom row of Figure~\ref{fig:subpops} shows the $m_1$, $q$, and $\chi$ distributions inferred for the three subpopulations identified with \isolatedpeak.
These subpopulations differ most noticeably in mass ratio, where the continuum prefers broad, asymmetric masses and the two peaks prefer more symmetric masses, though $p(q)$ may not strictly peak at unity.
The spin magnitude distribution of the continuum also differs from that of the $10\,\Msun$ peak component; the two disagree at $\chi{\sim}0.75$ at the \result{$95\%$} level. 
Current data cannot definitively determine if the spin magnitude distributions differ between the two peaks in \isolatedpeak{}, and their mass ratio distributions appear similar. 
This lack of distinction between the $\TenMsun$ and $\ThirtyFiveMsun$ peaks mirrors the conclusions about \regA versus \regC in Section~\ref{sec:mass modulations}. 
\begin{figure*}[tb]
    \includegraphics[width=1.05\linewidth]{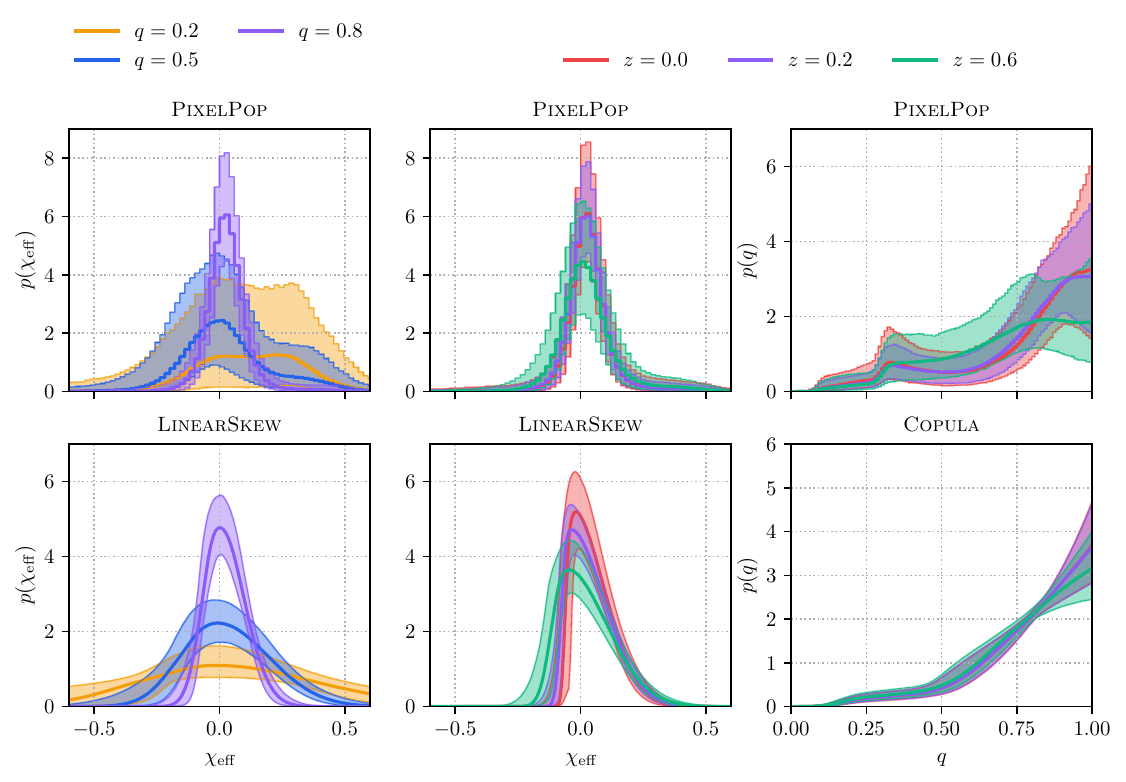} 
    \caption{\label{fig:qzchi}
    Correlations between $q$, \chieff, and $z$ distributions. 
    \emph{Top row:} Posterior distributions of \chieff and mass ratio $q$ shown at slices in $q$ (\emph{left}) and redshift $z$ (\emph{center and right}) as inferred by \pixelpop. The colors correspond to different values of either $q$ or $z$.
    \emph{Bottom row:} Same as the top row but for strongly-parameterized models \linskew (\emph{left and center}) \copcorr (\emph{right}).
    }
\end{figure*}

The continuum population inferred by \isolatedpeak, the subdominant population from \spinsubpop, and the union of regions B and D all exhibit broad mass ratio distributions, high component spins, and a large fraction of support at primary masses around $20\,\Msun$ and $55\,\Msun$.
Additionally, the main population of \spinsubpop appears to match the mass and mass ratio properties of the union of the $10\,\Msun$ and $35\,\Msun$ peaks of \isolatedpeak, as well as the union of regions A and C.
Therefore, we conclude that these models identify the same multi-dimensional structure, but its precise morphology is uncertain.
The subdominant (i.e. high-spin, broad-$q$) population makes up $\CIPlusMinus{\SpinSubPopIsoPeakStats[SpinSubPop][percentage]}\%$ ($\CIPlusMinus{\SpinSubPopIsoPeakStats[IsoPeak][percentage]}\%$) of the \ac{BBH} population, corresponding to an overall rate of $\CIPlusMinus{\SpinSubPopIsoPeakStats[SpinSubPop][subdom_rate]} \perGpcyr$ ($\CIPlusMinus{\SpinSubPopIsoPeakStats[IsoPeak][subdom_rate]} \perGpcyr$) at $z=0.2$ under the \spinsubpop (\isolatedpeak) model.
Differences in the rates found by these two models are due to their differing behavior near $m_1\sim20\,\Msun$.
\textbf{The qualitative agreement between \spinsubpop, \isolatedpeak, \pixelpop, and \gtwou implies that the data are consistent with containing at least two subpopulations, that those subpopulations are separable in $\boldsymbol{m_1}$ as well as in $\boldsymbol{\chi_1}$, and that they may explain the modulations of $\boldsymbol{\chieff}$ and $\boldsymbol{q}$ with $\boldsymbol{m_1}$} described in Section~\ref{sec:mass modulations}.

\subsection{Interpretation as correlations between distributions of \chieff, $q$, and $z$}
\label{sec:chieff correlations}
Previous studies have found correlations between \chieff and $q$, as well as between \chieff and $z$ \citep{2021ApJ...922L...5C, 2022ApJ...932L..19B, 2023PhRvX..13a1048A, 2022MNRAS.517.3928A, 2023ApJ...958...13A, 2024PhRvD.109j3006H, 2026ApJ..1005L..51A, 2026arXiv260527226T}. 
These previously-identified correlations may be driven by the same features in the data as the regions identified in Section~\ref{sec:mass modulations} and/or the subpopulations presented in Section~\ref{sec:subpops}, as suggested by \citet{2026ApJ..1001L..40F} and \citet{2026ApJ...999L..30V}. 
To determine the consistency between these three pictures, we characterize the \chieff--$q$ and \chieff--$z$ correlations inferred by the \pixelpop model and compare them to those inferred by one of the models used to identify these correlations in our \gwtcfive study \citep[\linskew ;][]{2026arXiv260527226T}.
We find broad agreement between both models, implying that the correlations described below are sourced by the same features in the data that drive the subpopulations and modulations described above.

In the left column of Figure~\ref{fig:qzchi}, we show that the known \chieff-$q$ correlation is recovered by both the \pixelpop and \linskew models.
Thus, \textbf{\gwtcsix strengthens existing evidence that the $\boldsymbol{\chieff}$ distribution's width is larger at unequal mass ratios, while its mean is consistent with no evolution} \citep{2026ApJ..1005L..51A, 2026arXiv260527226T}.
The standard deviation of the \chieff distribution at $q=0.2$ is greater than that at $q=0.9$ at the ${\qChieffMacros[LinearSkew][level]\%}$ (${\qChieffMacros[PixelPop][level]\%}$) level.
Thus, both models agree that the \chieff distribution's width evolves with mass ratio.
Interestingly, the evidence for skew in the overall \chieff distribution reported in Section~\ref{sec:spins} and corroborated with other models (Appendix~\ref{app:chieffchipmixture}), disappears when \chieff is allowed to evolve with $q$ on the population level (Appendix~\ref{app:linskew}).
This model dependence reinforces the fact that the \chieff distribution is correlated with other parameters; care should be taken when interpreting results from the marginal \chieff distribution.

As in previous catalogs, we find mild, model-dependent evidence that the width of the \chieff distribution increases at larger redshifts.
\pixelpop and \linskew both appear to show the mean of the \chieff distribution evolving with redshift, as can be seen in the middle column of Figure~\ref{fig:qzchi}, but this evolution is not statistically significant.
The standard deviation of the \chieff distribution at $z=0.05$ is less than that of $z=0.9$ at the ${\zChieffMacros[LinearSkew][level]\%}$ (${\zChieffMacros[PixelPop][level]\%}$) level. 
Discrepancies in the standard deviations obtained by \pixelpop and \linskew may be caused by the latter's increased accuracy when inferring distribution moments in multiple dimensions~\citep{2026arXiv261218010M}. 

We additionally find model-dependent evidence for a population-level correlation between $q$ and $z$, as shown in the right column of Figure~\ref{fig:qzchi}.
Using the \copcorr model, which relates the two marginal distributions using a Frank copula with correlation coefficient $\eta_{q,z}$~\citep[Appendix~\ref{app:qzcopula},][]{2022MNRAS.517.3928A}, we find $\eta_{q,z}<0$ at $\zqCopulaMacros[Copula][eta_qz_neg]\%$ credibility.
This correlation coefficient implies a $q$ distribution with mean $\CIPlusMinus{\zqCopulaMacros[Copula][q_z005_mean]}$ at $z=0.05$ compared to $\CIPlusMinus{\zqCopulaMacros[Copula][q_z09_mean]}$ at $z=0.9$, corresponding to a decrease in mean by about $1 \sigma$ over the redshift range.
However, the \copcorr model cannot account for a changing width or asymmetry of one distribution, so may not fully describe the nature of the $q$-$z$ correlation.
Additionally, \pixelpop does not find statistically significant differences between its inferred mass ratio distributions at low versus high $z$, though its hyperposterior uncertainties are large.
Model misspecification may therefore be causing the high statistical significance of the $q$--$z$ correlation found by \copcorr, and additional data may aid weakly-parametrized models in identifying this correlation if it exists.

If it is a real feature of the data, the $q$--$z$ correlation could either source or be induced by the \chieff--$z$ and \chieff--$q$ correlations reported above.
In other words, either $q$, $z$, or $\chieff$ could be a confounding variable for correlations between the other two if our two-dimensional models are insufficient at capturing all variable dependencies; a three-dimensional model of $q$-$z$-\chieff may aid in understanding the relationships between these variables.
A connection between the three correlations presented in this subsection is consistent with an interpretation that two or more distinct subpopulations exhibit different spin, mass ratio, and redshift characteristics, as presented in Section~\ref{sec:subpops}.
However, we do not find evidence for redshift evolution of the mass distribution with \pixelpop[m_1][z] (Appendix~\ref{app:masszslices}).

In sum, the expanded dataset in \gwtcsix has enabled us to infer population-level correlations between spin, mass, mass ratio, and redshift.
It is unsurprising that the first hints of these correlations were found between \chieff and other parameters (rather than between $q$ and $z$, for example) in previous catalogs, as the subpopulations we identify differ most in their \chieff properties.
These correlations could be caused by several processes whose effects vary across parameter space, they could be induced by discrete subpopulations with distinct features in these parameters, or both phenomena could be present. 

\section{Implications for Astrophysics and GW Science}
\label{sec:astroimplications}

Although the population of observed \acp{CBC} has grown substantially over the past decade, the task of utilizing \acp{GW} to constrain astrophysical formation channels has proven difficult due to the many viable pathways for \ac{CBC} formation and their inherent physical uncertainties~\citep{2022PhR...955....1M,2021Sci...372.7397V,2021hgwa.bookE..16M}.
There are some robust signatures that can be attributed to a subset of channels on both the single-event and population level, such as measurable eccentricity~\citep{2003ApJ...598..419W,2012ApJ...757...27A,2014ApJ...781...45A,2018PhRvD..97j3014S,2018PhRvD..98l3005R,2021ApJ...921L..43Z,2021A&A...650A.189A,2022ApJ...940..171R}, large and misaligned spins~\citep{2017PhRvL.119a1101O,2018PhRvD..98h4036G,2021PhRvD.103f3032S,2021ApJ...920..157C}, and highly asymmetric masses~\citep{2020ApJ...899L...1Z,2022MNRAS.514.3886M,2026arXiv260901784G,2026arXiv260905128X}.
However, uncertainties in massive-star evolution~\citep{2022MNRAS.516.5737B,2026arXiv260628515B,2026arXiv260813648B}, potential systematic discrepancies in forward-modeling population synthesis codes~\citep{2026arXiv260821609G}, and the plausibility of multiple formation channels contributing to the full population of \acp{CBC}~\citep{2021ApJ...910..152Z,2023ApJ...955..127C,2025ApJ...988..189C,2026arXiv260600234P,2026ApJ..1005L..55R} make constraints on formation pathways difficult using comparisons with one-dimensional parameter distributions alone.
Fortunately, the growing catalog of \acp{CBC} has enabled the identification of complex structure in the multi-dimensional distribution of \ac{BBH} masses, redshifts, and spins, which can enable stronger constraints on \ac{CBC} formation pathways and progenitor astrophysics.
In Section~\ref{sec:correlations}, we described this structure and provided two possible interpretations: multiple distinct subpopulations or correlations between \ac{BBH} parameter distributions.
Here, we highlight astrophysical insights that can be gleaned from observed population features, placing the two interpretations on equal footing.

\subsection{Primary Mass Distribution Features}
We observe modulations in both \chieff and $q$ in various mass regimes (see Section~\ref{sec:mass modulations}).
These modulations are useful for identifying characteristics indicative of certain formation pathways that present themselves at different regions of the mass spectrum.

\textit{\textbf{The $\boldsymbol{\TenMsun}$ Peak}}.
The lowest-mass region identified in Figure~\ref{fig:mass modulations} (\regA) encapsulates the \TenMsun{} peak in the primary mass distribution and has a \chieff distribution concentrated at small, positive values and a $q$ distribution that prefers equal masses (Figure~\ref{fig:m1 slices}).
We explicitly model the \TenMsun{} peak as a separate subpopulation with the \isolatedpeak model, finding support for small spin magnitudes and mass ratios near unity.

This subpopulation is consistent with expectations from the evolution of isolated binaries.
Preferentially-aligned spins have long been posited as a useful feature to identify canonical isolated formation environments~\citep{2016ApJ...832L...2R,2017CQGra..34cLT01V,2017MNRAS.471.2801S,2017Natur.548..426F}.
Additionally, population synthesis of \acp{BBH} through isolated binary evolution is able to produce a global maximum similar to the observed \TenMsun{} feature~\citep{2018MNRAS.480.2011G,2019ApJ...885....1W,2020A&A...636A.104B,2021ApJ...910..152Z,2022ApJ...931...17V,2022MNRAS.511.5797M,2022ApJ...940..184V,2026A&A...714A.314W,2026PhRvD.114h3037A,2026arXiv260628506M}, which can be attributed to isolated binaries that underwent a common envelope phase~\citep{2022ApJ...931...17V,2026A&A...714A.314W,2026arXiv260628506M} or solely through stable mass transfer~\citep{2022ApJ...940..184V,2026arXiv260901784G}.

Alternatively, the \TenMsun{} peak may be populated by isolated stellar progenitors that undergo failed supernovae due to their core compactness, which are expected to also produce low and preferentially aligned \ac{BBH} spins~\citep{2023ApJ...950L...9S,2024ApJ...975..253A,2025A&A...694A.186G,2025ApJ...995..177T,2026PhRvD.114j3023L,2026arXiv260525994G}.
Studies have also been able to produce this global maximum, along with its preference for low and aligned spins, through \acp{BBH} as the inner binary of a hierarchical triple system~\citep{2026arXiv260930378S}.
In addition, the \TenMsun{} peak can be explained by mergers between remnants of an initially bound binary in dense stellar environments if the resultant \ac{BBH} did not participate in enough strong interactions prior to merger to erase its initial preference for alignment~\citep[e.g.,][]{2026arXiv260621691M,2026arXiv260614846O}, or if interactions with other stars in the cluster lead to accretion disks that reorient the \ac{BH} spin axis~\citep{2025ApJ...983L...9K,2025ApJ...994L..54P, 2026PhRvD.114h3037A}.

Precise measurements of the location and width of the \TenMsun{} feature may help to constrain aspects of binary evolution such as mass transfer efficiency and stability~\citep{2018MNRAS.480.2011G,2019ApJ...885....1W,2020A&A...636A.104B,2022ApJ...931...17V,2022ApJ...940..184V}, mass ratio reversal~\citep{2022ApJ...933...86Z,2022MNRAS.517.2738M,2022ApJ...938...45B,2024ApJ...964L...6A,2026arXiv260628506M}, aspects of core collapse and \ac{BH} formation~\citep{2026A&A...714A.314W,2025A&A...694A.186G,2026arXiv260525994G}, and the metallicity evolution of the Universe~\citep{2023ApJ...948..105V}.

\textit{\textbf{The $\boldsymbol{\ThirtyFiveMsun}$ Feature.}}
The feature in the mass distribution at \ThirtyFiveMsun{} is encapsulated by \regC and explicitly modeled as a subpopulation with \isolatedpeak.
In Figure~\ref{fig:p_m1m2}, we show that there is a potential peak at \ThirtyFiveMsun{} followed by a subsequent drop in the merger rate density at higher masses, with the steepness of the drop differing between the primary and secondary masses.
The dropoff and possible peak in the mass distribution at \ThirtyFiveMsun{} are likely too low-mass to be attributed to the pair-instability process limiting the maximum \ac{BH} mass in this regime~\citep[e.g.,][]{2019ApJ...887...53F, 2023MNRAS.526.4130H, 2024ApJ...976..121G}.
It has been suggested that the shallower dropoff of the $m_1$ distribution compared to the $m_2$ distribution (Figure~\ref{fig:p_m1m2}) may be caused by hierarchical mergers (systems where one or more \acp{BH} is the remnant of a previous merger) which are unique to dynamical environments.
Specifically, first-generation \acp{BH}  (those formed from the initial stellar population in the cluster) merging with second-generation primary \acp{BH} (previous merger remnants) can contaminate this region of mass space in the $m_1$ distribution but not the $m_2$ distribution~\citep{2026NatAs..10.1049A,2026ApJ...998L..20R,2026Natur.652..874T}.
Indeed, we show in Section~\ref{sec:correlations} that above the approximate start of this $m_1$ dropoff, a large fraction of \acp{BBH} exhibit large and isotropically-oriented spins.
However, the behavior of the marginal mass distributions alone are insufficient to indicate the presence of hierarchical mergers, since a steeper $m_2$ dropoff may arise entirely from the definition that $m_2 \leq m_1$~\citep{2026arXiv261009834A,2026arXiv261018962R}.
The two-dimensional $m_1\text{--}m_2$ merger-rate density also exhibits a ridge parallel to the $m_1$ axis, giving a preferred $m_2$ scale around $30\text{--}35\,\Msun$.
Asymmetries in the merger-rate density around this ridge would indicate the presence of processes that act differently on the two objects in the binary~\citep{2024ApJ...962...69F,2026arXiv261018962R}.

\subsection{Mass Ratio Distribution Features}
\textit{\textbf{Regions that prefer equal masses.}}
Other than \regA ($m_1\lesssim 11\,\Msun$), the mass distribution exhibits spins that are consistent with isotropy.
The mass ratio distribution, on the other hand, shows preference for equal masses in \regA and \regC, and broader support for asymmetric mass ratios in \regB and \regD.
One interpretation for this behavior is that \regA is predominantly composed of \acp{BBH} from isolated progenitors that prefer equal-mass pairings and have their low spins preferentially aligned with the orbital angular momentum, \regC ($20\lesssim m_1/\Msun \lesssim 40$) is predominantly composed of dynamical-origin \acp{BBH} that also prefer equal-mass pairings, and regions \textsc{B} and \textsc{D} are predominantly composed of \acp{BBH} from dynamical environments that have a second-generation component~\citep{2024PhRvL.133e1401L,2025PhRvL.134a1401A,2026PhRvD.114h3007T,2025arXiv250909123A,2026NatAs..10.1049A,2026Natur.652..874T,2026ApJ..1005L..55R,2026ApJ...998L..20R}.
Alternatively, regions \textsc{A} and \textsc{C} need not originate from different astrophysical formation channels.
Instead, their subtle differences may be the result of a mass-dependent process acting within one formation channel, such as lower-mass \acp{BH} acquiring high natal spins within isolated binary evolution due to particular mass-transfer phases such as a common envelope causing a higher degree of orbital hardening and making their progenitors susceptible to tidal spin-up~\citep[e.g.,][]{2020A&A...635A..97B}.

\textit{\textbf{Regions that prefer unequal masses.}}
The differing behavior in primary and secondary mass distributions above \ThirtyFiveMsun{} (corresponding to \regD), along with the presence of a transition in the primary spin distribution, also lends evidence towards mergers in this region being sourced by hierarchical mergers.
Hierarchical mergers exhibit a broader \chieff distribution due to the merger remnant inheriting a large spin from the orbital angular momentum of the prior merger~\citep[$\approx 0.7$, but dependent on the spin magnitudes, spin orientations, and mass ratio of the prior merger;][]{2003ApJ...585L.101H,2008PhRvD..77b6004B,2008PhRvD..78d4002R,2010CQGra..27k4006L}.
They are also expected to be more asymmetric since the primary mass, which is usually the merger remnant, will characteristically have a mass that is approximately twice that of its first-generation companion~\citep{1993ApJ...415..631S,1996ApJ...467..359H,2011MNRAS.416..133D}.
In standard cluster environments, mergers between a second-generation and first-generation \ac{BH} are about an order of magnitude more common than mergers between two second-generation \acp{BH}~\citep{2019PhRvD.100d3027R}, which would instead exhibit a preference for symmetric masses.

Similar to \regD, \regB shows signatures of hierarchical origin, (i.e., a broad distribution of mass ratios stretching to $q < 0.5$ and a broad \chieff distribution centered at $\chieff=0$).
The subdominant, highly-spinning components in the \isolatedpeak and \spinsubpop analyses peaking in \regB also supports this hypothesis (Figure~\ref{fig:subpops}).
The potential presence of hierarchical mergers in \regB would imply that lower-mass dynamical mergers would have to be present to supply the hierarchical mergers in this mass range; although dynamical pairing in cluster environments canonically predicted first-generation mergers to have component masses $\gtrsim 15~\Msun$~\citep[e.g.,][]{2019PhRvD.100d3027R}, recent work that incorporates updated assumptions for metallicity evolution of cluster environments finds an increased prevalence of lower-mass first-generation mergers~\citep{2026ApJ...997..267Y,2026arXiv260614846O}.

\subsection{Broadening of the \chieff and mass ratio distributions with redshift}
Marginalizing over primary mass, we infer that the \chieff distribution broadens with increasing redshift and towards unequal masses (Section~\ref{sec:chieff correlations}, Figure~\ref{fig:qzchi}).
With \gwtcsix, we also find tentative evidence for the broadening of the mass ratio distribution as a function of redshift --- which may be intrinsically tied to the correlations between \chieff and $q$ and between \chieff and $z$ --- and show that these correlations could be sourced by subpopulations with differing spin, mass ratio, and redshift properties.

As we discuss above, broader \chieff and $q$ distributions may be indicative of hierarchical mergers.
Thus, the observed broadening is an indication that hierarchical mergers between first-generation and second-generation \acp{BH} may have a higher propensity of merging at earlier times in the Universe's history than today~\citep{2026ApJ..1001L..40F}, consistent with such higher-mass mergers being dynamically processed on shorter timescales than the remainder of the \ac{BH} population.
The one-dimensional \ac{CBC} redshift distribution is consistent with that of the star formation history of the Universe (Figure~\ref{fig:zdist}), which suggests that the majority of mergers occur with short delay times~\citep{2021ApJ...914L..30F,2023MNRAS.523.4539K,2024ApJ...970..128S,2024ApJ...967..142T,2024ApJ...972..157V,2026arXiv260512858S,2026arXiv260602318P}.
Given that the highly-spinning subpopulation in \spinsubpop has a steeper evolution with redshift than the rest of the population (Figure~\ref{fig:subpops}), it is likewise indicative of a subpopulation of hierarchical mergers, as cluster formation typically peaks at earlier redshifts than the overall star formation history~\citep{2019MNRAS.482.4528E,2023MNRAS.522.5546F}.
We only place a confident lower bound on the peak of the redshift distribution in \gwtcsix (Figure~\ref{fig:zdist}), but resolving the peak of the \ac{CBC} redshift distribution, especially in different subpopulations, would also aid in the differentiation between different formation channels, such as those formed in dense stellar environments~\citep{2022MNRAS.511.5797M,2024ApJ...967...62Y,2025A&A...701A.252B,2026PhRvD.114h3037A}.

Hierarchical mergers are not the only proposed explanation for the broadening of \chieff and $q$ at higher redshifts.
Even when assuming efficient angular momentum transport in massive stars, spin can be imparted on \acp{BH} before, during, and after birth through tidal spinup of a stripped helium star~\citep{2020A&A...635A..97B}, axially asymmetric processes during core collapse and fallback~\citep{2024ApJ...963...63B,2023MNRAS.526.2880M}, and long-lived periods of stable accretion onto an existing compact object~\citep{2021A&A...647A.153B,2026A&A...710A.379B}, respectively.
Nevertheless, standard core-collapse prescriptions have difficulty in generating significant spin tilts in \acp{BH} at formation~\citep{2016ApJ...832L...2R,2018PhRvD..98h4036G,2021ApJ...920..157C}, particularly for \ac{BH} masses $\gtrsim 15~\Msun$ where mass fallback is expected to minimize the effect of the supernova kick~\citep{2012ApJ...749...91F}.
This is at odds with the symmetric \chieff distributions observed in regions of parameter space where \chieff and $q$ broaden (Figure~\ref{fig:m1 slices}).
However, preferential supernova kick directions~\citep{2026ApJ..1010...13B} or tumbling of the collapsing core due to off-axis supernova kicks~\citep{2022ApJ...938...66T,2025A&A...701L...3V} may be able to produce high or anti-aligned spin tilts in \acp{BH} at formation.
\acp{BBH} merging in triple systems driven to merger by the von Zeipel--Kozai--Lidov mechanism~\citep{2017ApJ...841...77A,2017ApJ...836...39S} may also exhibit a prevalence for in-plane spin configurations~\citep{2018MNRAS.480L..58A,2018ApJ...863....7R,2018ApJ...863...68L,2021PhRvD.103f3040S,2025ApJ...994L..47S}, which can resemble isotropic spin distributions even if there is some degree of asymmetry.
Furthermore, \ac{BBH} mergers that take place in migration traps embedded within the disks of active galactic nuclei can potentially yield highly asymmetric masses~\citep{2018ApJ...866...66M,2020ApJ...899...26T,2019PhRvL.123r1101Y,2020MNRAS.494.1203M,2024A&A...685A..51V,2026arXiv260509351B}.
As these correlations become more robust and precise with future observing runs, deviations (or lack thereof) from isotropy in spin tilts at regions where \chieff and $q$ broaden may help to elucidate which formation pathway or pathways are responsible for this behavior, and how these pathways become more or less prominent at earlier times.

The above is a simple, broad-strokes interpretation for the subpopulations and/or correlations present in the \gwtcsix data.
There are numerous proposed formation environments and evolutionary pathways that can produce aspects of the structure that we observe.
Furthermore, subchannels within a particular formation environment may occupy differing regions of mass space with unique \chieff and $q$ distributions, and distinct redshift evolution due to differing orbital hardening mechanisms and delay times.
As we are confronted with more data and better resolution of the subpopulations and/or correlations within the data, robust predictions such as spin magnitudes of hierarchical mergers become more useful in disentangling relevant formation pathways.
Coupling \ac{GW} observations of \ac{BH} mergers with \acp{BH} observed electromagnetically, such as the dozens of black holes in binary systems observed in X-ray binaries or identified by Gaia~\citep{2023MNRAS.518.1057E,2023MNRAS.521.4323E,2023AJ....166....6C,2026arXiv261204279G}, will further aid in interpreting the massive-star progenitors of compact objects~\citep{2022ApJ...929L..26F, 2026Ap&SS.371...36F,2026arXiv261209223V}.

\subsection{Broader GW Implications}
The improved knowledge of the \ac{CBC} population from \gwtcsix also has important implications for cosmological applications.
In the absence of multi-messenger observations, the existence of distinct features in the \ac{CBC} mass spectrum drives the \ac{GW} inference of the cosmic expansion rate, which can be enhanced by cross-matching \ac{GW} sky localizations with galaxy catalogs~\citep{GWTC:Cosmology}. 
In this context, the features identified in \gwtcsix are informative in different regimes, 
as discussed in detail in the \gwtcsix cosmology paper~\citep{GWTC:Cosmology}. 
In particular, while the \TenMsun{} peak and the \ThirtyFiveMsun{} turnover dominate the cosmological constraints, allowing for a feature at ${\sim}60\,\Msun$ also improves the determination of the cosmic expansion rate~\citep{2025PhRvD.111l3046G,2026JCAP...10..067P,GWTC:Cosmology}. 
Moreover, correlations between spin magnitude and mass provide additional constraining power~\citep{2025ApJ...985..220T,GWTC:Cosmology}. 
Moving forward, discerning the potential redshift evolution of these features will be crucial to understand their utility as standard sirens.

The characterization of the \ac{CBC} population also affects the expectations for observations of new phenomena in \ac{GW} data.
In particular, the merger rate history presented in Section~\ref{sec:redshift} is intrinsically connected to the likelihood of detecting \ac{GW} strong lensing~\citep{2026ApJ..1011..240A}, the stochastic \ac{GW} background of unresolved binaries~\citep{2021PhRvD.104b2004A}, and the possibility to measure cosmological \ac{GW} propagation~\citep{GWTC:Cosmology}.
Constraints from \gwtcsix indicate that the merger rate peaks at redshifts $z\gtrsim 1$ (Figure~\ref{fig:p_z_oneD}).
This lower limit, for example, already rules out the lowest rates for \ac{GW} lensing~\citep{2022ApJ...929....9X}, as the probability of lensing is only significant past $z \approx 1$.
Combining the population inference of resolved \acp{CBC} with 
upper bounds on the stochastic \ac{GW} background and the \ac{GW} strong lensing rate 
can also improve current constraints on the redshift at which the merger rate peaks~\citep{2020ApJ...896L..32C,2026arXiv260630144M}, which has broad implications for cosmology. 
Lastly, the absence of new \ac{BNS} detections has further lowered the inferred local \ac{BNS} merger rate, which, within uncertainties, could now even be lower than the \ac{BBH} rate (see Table~\ref{tab:rates}). 
These \ac{GW}-inferred \ac{BNS} rates are lower than those derived from electromagnetic observations (e.g., short gamma-ray bursts, r-process nucleosynthesis, and Galactic double \acp{NS})~\citep{2026ApJ..1006L..49F}. 
Comparing such rates provides insight into the physical processes probed by each messenger~\citep{2025ApJ...985..154C,2026arXiv260405046K,2026ApJ..1010...59S}. 

\section{Conclusions}
\label{sec:conclusion}

We have analyzed the \gwtcsixndet \ac{CBC} candidates with a \ac{FAR} $< 0.25\,\mathrm{yr}^{-1}$, from \gwtcsix{}~\citep{GWTC:Results} with multiple strongly- and weakly-parametrized models within a hierarchical Bayesian inference framework, confirming some previously-identified features at higher significance and identifying novel population-level correlations.
We continue to find structure beyond a power-law in the primary mass distribution with features at $m_1{\sim} 1.5\,\Msun$, $\TenMsun$, and $\ThirtyFiveMsun$.
Additionally, the \ac{CBC} merger rate density increases with redshift at a rate consistent with the cosmic star formation history and has a peak constrained to be $\zp > \Redshift[FullPopMD][zpeak][1st percentile]$.
Through analyses of both component and effective spin parameters, we show that \ac{BBH} spins are more likely to point above the orbital plane than below.
We also find that there is a small, but significant tail of systems with large spin magnitudes.

The larger dataset also allows us to make more detailed measurements of correlations between parameters.
We find that there is a dearth of \ac{BBH} systems with large spins close to anti-alignment.
When considering correlations between mass, spin, and redshift, we find modulations of the \chieff and $q$ distributions as a function of $m_1$, as well as positive correlations between $q$, $z$, and the width of the \chieff distribution.
We show that this multi-dimensional structure can originate from a combination of at least two distinct subpopulations.

With the first intermediate observing run (IR1) planned to start in the next year, we expect the forthcoming catalogs to yield ${\cal O}(100)$ more \acp{CBC}, further improving our understanding of the number, rates and properties of these populations.
These additional detections will help constrain the evolution of massive stars, the formation environments of \acp{CBC}, and the complex physics inherent to these formation pathways throughout cosmic time.

\section{Data Availability}
The analysis results and figure generation scripts used for this paper are released as~\citet{ligo_scientific_collaboration_2026_25102420}, the data products for estimating sensitivity can be found in~\citet{ligo_scientific_collaboration_2026_22286569}, and the default population models are released as an installable \texttt{python} package, \texttt{gwtc6\_population\_models}~\citep{gwtc6-population-models}.
\section*{Acknowledgements}
This material is based upon work supported by NSF's LIGO Laboratory, which is a
major facility fully funded by the National Science Foundation.
The authors also gratefully acknowledge the support of
the Science and Technology Facilities Council (STFC) of the
United Kingdom, the Max-Planck-Society (MPS), and the State of
Niedersachsen/Germany for support of the construction of Advanced LIGO 
and construction and operation of the GEO\,600 detector. 
Additional support for Advanced LIGO was provided by the Australian Research Council.
The authors gratefully acknowledge the Italian Istituto Nazionale di Fisica Nucleare (INFN),  
the French Centre National de la Recherche Scientifique (CNRS) and
the Netherlands Organization for Scientific Research (NWO)
for the construction and operation of the Virgo detector
and the creation and support  of the EGO consortium. 
The authors also gratefully acknowledge research support from these agencies as well as by 
the Council of Scientific and Industrial Research of India, 
the Department of Science and Technology, India,
the Science \& Engineering Research Board (SERB), India,
the Ministry of Human Resource Development, India,
the Spanish Agencia Estatal de Investigaci\'on (AEI),
the Spanish Ministerio de Ciencia, Innovaci\'on y Universidades,
the European Union NextGenerationEU/PRTR (PRTR-C17.I1),
the ICSC - Centro Nazionale di Ricerca in High Performance Computing, Big Data
and Quantum Computing, funded by the European Union NextGenerationEU,
the Comunitat Auton\`oma de les Illes Balears through the Conselleria d'Educaci\'o i Universitats,
the Conselleria d'Innovaci\'o, Universitats, Ci\`encia i Societat Digital de la Generalitat Valenciana and
the CERCA Programme Generalitat de Catalunya, Spain,
the Polish National Agency for Academic Exchange,
the National Science Centre of Poland and the European Union - European Regional
Development Fund;
the Foundation for Polish Science (FNP),
the Polish Ministry of Science and Higher Education,
the Swiss National Science Foundation (SNSF),
the Russian Science Foundation,
the European Commission,
the European Social Funds (ESF),
the European Regional Development Funds (ERDF),
the Royal Society, 
the Scottish Funding Council, 
the Scottish Universities Physics Alliance, 
the Hungarian Scientific Research Fund (OTKA),
the French Lyon Institute of Origins (LIO),
the Belgian Fonds de la Recherche Scientifique (FRS-FNRS), 
Actions de Recherche Concert\'ees (ARC) and
Fonds Wetenschappelijk Onderzoek - Vlaanderen (FWO), Belgium,
the Paris \^{I}le-de-France Region, 
the National Research, Development and Innovation Office of Hungary (NKFIH), 
the National Research Foundation of Korea,
the Natural Sciences and Engineering Research Council of Canada (NSERC),
the Canadian Foundation for Innovation (CFI),
the Brazilian Ministry of Science, Technology, and Innovations,
the International Center for Theoretical Physics South American Institute for Fundamental Research (ICTP-SAIFR), 
the Research Grants Council of Hong Kong,
the National Natural Science Foundation of China (NSFC),
the Israel Science Foundation (ISF),
the US-Israel Binational Science Fund (BSF),
the Leverhulme Trust, 
the Research Corporation,
the National Science and Technology Council (NSTC), Taiwan,
the United States Department of Energy,
and
the Kavli Foundation.
The authors gratefully acknowledge the support of the NSF, STFC, INFN and CNRS for provision of computational resources.

This work was supported by MEXT,
the JSPS Leading-edge Research Infrastructure Program,
JSPS Grant-in-Aid for Specially Promoted Research 26000005,
JSPS Grant-in-Aid for Scientific Research on Innovative Areas 2402: 24103006,
24103005, and 2905: JP17H06358, JP17H06361 and JP17H06364,
JSPS Core-to-Core Program A.\ Advanced Research Networks,
JSPS Grants-in-Aid for Scientific Research (S) 17H06133, 20H05639 and 26K21721,
JSPS Grant-in-Aid for Transformative Research Areas (A) 26A204: JP26H00407,
the joint research program of the Institute for Cosmic Ray Research,
University of Tokyo,
the National Research Foundation (NRF),
the Computing Infrastructure Project of the Global Science experimental Data hub
Center (GSDC) at KISTI,
the Korea Astronomy and Space Science Institute (KASI),
the Ministry of Science and ICT (MSIT) in Korea,
Academia Sinica (AS),
the AS Grid Center (ASGC) and the National Science and Technology Council (NSTC)
in Taiwan under grants including the Science Vanguard Research Program,
the Advanced Technology Center (ATC) of NAOJ, 
the Mechanical Engineering Center of KEK
and Vietnam National Foundation for Science and Technology Development 
(NAFOSTED) 103.01-2025.147.

Additional acknowledgements for support of individual authors may be found in the following document: \\
\texttt{https://dcc.ligo.org/LIGO-M2300033/public}.
For the purpose of open access, the authors have applied a Creative Commons Attribution (CC BY)
license to any Author Accepted Manuscript version arising.
We request that citations to this article use 'A. G. Abac {\it et al.} (LIGO-Virgo-KAGRA Collaboration), ...' or similar phrasing, depending on journal convention.


\software{\texttt{gwpopulation} \citep{2025JOSS...10.7753T},  
          \texttt{gwpopulation\_pipe} \citep{2021zndo...5654673T},
          \texttt{PixelPop} \citep{2025PhRvD.111f3043H},
          \texttt{GWInferno} \citep{2023ApJ...946...16E},
          \texttt{gwtc6\_population\_models} \citep{gwtc6-population-models},
          \texttt{popsummary},
          \texttt{Bilby} \citep{2019ApJS..241...27A},  
          \texttt{json2latex},
          \texttt{jax} \citep{jax2018github},
          \texttt{seaborn} \citep{2021zndo...5205191W},
          \texttt{scipy},
          \texttt{matplotlib} \citep{Hunter:2007}, and
          \texttt{numpy} \citep{numpy}.
} 
\appendix
\section{Model Details}\label{app:models}
\subsection{Default strongly-parametrized models}
\label{app:default models}

This section presents details of the default strongly-parametrized models used in this paper (see Table~\ref{tab:models}).
Most of the default models are consistent with the fiducial models used in \gwtcfour \citep{2026arXiv260527226T} and \gwtcfive \citep{2026arXiv260527226T}.
However, the models used to fit the full \ac{CBC} mass and \ac{BBH} spin magnitude spectrums have been updated to better describe the population properties in the light of new \ac{CBC} observations in \gwtcsix.

\subsubsection{\defbbh Model}
\label{app:defbbh}
\noindent
\textbf{\bpltp}: The fiducial \ac{BBH} mass model is a mixture between a broken power law and two left-truncated Gaussian peaks, with low-mass tapering applied to the full distribution.
The broken power law is given by
\begin{eqnarray}
	p_\text{BP}(m_1 \mid \alpha_1, \alpha_2, m_\text{break}, m_\text{1,low}, m_\text{high}) = \frac{1}{N}
	\begin{cases}
		  \left(\dfrac{m_1}{m_\text{break}}\right)^{-\alpha_1} & m_\text{1,low} \leq m_1  < m_\text{break} \\
		  \left(\dfrac{m_1}{m_\text{break}}\right)^{-\alpha_2} & m_\text{break} \leq m_1  < m_\text{high},
	\end{cases}
\end{eqnarray}
where $\alpha_1$ and $\alpha_2$ are the power-law indices, the transition between the low-mass and high-mass power law occurs at $m_\text{break}$, and the normalization constant is
\begin{equation}
	N = m_{\rm break} \left[
    \frac{1 - \left({m_{1,\rm low}}/{m_{\rm break}}\right)^{1-\alpha_1}}{1-\alpha_1}
    + \frac{\left({m_{\rm high}}/{m_{\rm break}}\right)^{1-\alpha_2} - 1}{1-\alpha_2}\right].
\end{equation}
The full mixture distribution is
\begin{align}
 p(m_1 )\propto & \Biggl[ \lambda_0 p_{\rm BP}(m_1\mid\alpha_1, \alpha_2, m_{\rm break}, m_{1,{\rm low}}, m_{\rm high}) + \lambda_1 \mathcal{N}_{lt}(m_1 \mid \mu_1, \sigma_1, \text{low} = m_{1,{\rm low}}) \\
& + (1 - \lambda_0 - \lambda_1) \mathcal{N}_{lt}(m_1\mid\mu_2, \sigma_2, \text{low} = m_{1,{\rm low}}) \Biggr] S(m_1 \mid m_{1,{\rm low}}, \delta_{m,1}),
\label{eq:default_bbh_m1_spec}
\end{align}
where $\mathcal{N}_{lt}$ is a left-truncated normal distribution.
The Planck tapering function $S$ ensures a smooth turn-on of the distribution in the range $(m_{\rm 1,low}, m_{\rm 1,low} + \delta_{m,1}]$ and is given by
\begin{eqnarray}
S(m\mid m_{\rm low}, \delta_m) =  \begin{cases}
0 & m < m_{\rm low}, \\\
[1 + f(m - m_{\rm low}, \delta_m)]^{-1}  & m_{\rm low} \leq m < m_{\rm low} + \delta_m, \\
1 & m_{\rm low} + \delta_m \leq m,
\end{cases}
\end{eqnarray}
with
\begin{equation}
f(m', \delta_m) = \text{exp} \Biggl( \frac{\delta_m}{m'} + \frac{\delta_m}{m' - \delta_m} \Biggr).
\end{equation}

\noindent
The mass ratio is modeled as a power law with index $\beta_q$ and low-mass tapering applied to secondary mass $m_2$, conditioned on primary mass $m_1$.
Table~\ref{tab:bpl2pk_parameters} shows the parameter descriptions and prior ranges.

\begin{deluxetable}{ccc}
\tablecaption{Summary of \bpltp model parameters and priors.}
\tablehead{
\colhead{Parameter} & \colhead{Description} & \colhead{Prior}
}
\label{tab:bpl2pk_parameters}
\startdata
$\alpha_1$ & {Power-law index} of 1st primary-mass power law & U$(-4, 12)$ \\
$\alpha_2$ & {Power-law index} of 2nd primary-mass power law & U$(-4, 12)$ \\
$m_{\rm break}$ & {Power-law break} location & U$(20, 50)$ \\
$\mu_1$ & Location of the first peak & U$(5, 20)$ \\
$\sigma_1$ & Width of the first peak & U$(0,10)$ \\
$\mu_2$ & Location of the second peak & U$(25, 60)$ \\
$\sigma_2$ & Width of the second peak & U$(0,10)$ \\
$m_{\rm 1, low}$ & Lower edge of taper function & U$(3, 10)$ \\
$\delta_{\rm m,1}$ & Mass range of low mass tapering & U$(0,10)$ \\
$\lambda_0, \lambda_1$ & Mixing fractions between power law and peaks & ${\rm Dir}(\mathbf{\alpha}=(1,1,1))$ \\
$m_{\rm high}$ & Maximum mass for distribution, which is pinned to $m_{\rm high} = 300\,\Msun$ by default & $\delta(m_{\rm high} - 300)$ \\
\tableline
$\beta_q$ & Power-law index of mass-ratio power law & U$(-2,7)$ \\
$m_{\rm 2, low}$ & Lower edge of taper function in $m_2$ & U$(3, m_{\rm 1, low})$ \\
$\delta_{\rm m,2}$ & Mass range of low-mass tapering in $m_2$ & U$(0,10)$ \\
\enddata
\end{deluxetable}

\noindent
\textbf{\defbbh component spin model}: We model the spin magnitudes ($\chi_i$) with two truncated Gaussian distributions between $0$ and $1$, assuming they are identically and independently distributed in all parameters except the mixing fraction between the two Gaussian components.
The mixing fractions $\lambda_{\chi_i}$ are allowed to differ between primary and secondary spins: 
\begin{equation}
    p(\chi_i \mid \mu_{1,\chi}, \sigma_{1, \chi}, \mu_{2,\chi}, \sigma_{2, \chi}, \lambda_{\chi_i}) = \lambda_{\chi_i}\mathcal{N}_{[0,1]}(\chi_i \mid \mu_{1, \chi}, \sigma_{1, \chi}) + (1 - \lambda_{\chi_i}) \mathcal{N}_{[0,1]}(\chi_i \mid \mu_{2, \chi}, \sigma_{2, \chi})\,.
\label{eqn:spin_mag_model}
\end{equation}

We considered four different priors for $\lambda_{\chi_i}$.
These are summarized along with $\log_{10}$ Bayes factors comparing each to the model used in \gwtcfive in Table~\ref{tab:spin_mag_model_bfs}.
While the \textsc{IID Two Gaussians} model is slightly preferred over \defbbh model, we choose to use the more flexible \defbbh as the preference is mild.
Figure~\ref{fig:gwtc5:spin} compares the inferred spin magnitude distributions of \defbbhfive with \defbbh, showing that the \defbbh model's added flexibility makes it more robust to the change in dataset between \gwtcfive and \gwtcsix.

\begin{deluxetable}{ccc}
\tablecaption{Summary of BBH spin magnitude models comparison study. The $\log_{10}$ Bayes Factors are computed with respect to the spin magnitude model used in \gwtcfive ($\lambda_{\chi_i} = 1$).}
\tablehead{
\colhead{Model} & \colhead{Prior} & \colhead{$\log_{10}$ Bayes factor}
}
\label{tab:spin_mag_model_bfs}
\startdata
\defbbh & $\lambda_{\chi_1}, \lambda_{\chi_2} {\sim} \mathcal{U}(0.5, 1)$ & $\SpinMagnitudeBayesFactor[log10_bayes_factor_default_two_gaussians]$ \\
\textsc{IID Two Gaussians} & $\lambda_{\chi_1} = \lambda_{\chi_2} {\sim} \mathcal{U}(0.5, 1)$ & $\SpinMagnitudeBayesFactor[log10_bayes_factor_iid_two_gaussians]$ \\
\textsc{IID Primary Two Gaussians} & $\lambda_{\chi_1} {\sim} \mathcal{U}(0.5, 1), \lambda_{\chi_2} = 1$ & $\SpinMagnitudeBayesFactor[log10_bayes_factor_iid_primary_two_gaussians]$ \\
\enddata
\end{deluxetable}

We model the distribution of the cosine spin tilt angle ($\cos\theta_i$) as a mixture between a Gaussian distribution truncated on $-1$ to $1$ and an isotropic distribution, assuming they are identically but \textit{not} independently distributed:
\begin{equation}
    p(\cos\theta_i \mid \mu_t, \sigma_t, \zeta ) = \zeta \,\mathcal{N}_{[-1,1]}(\cos\theta_1 \mid \mu_t, \sigma_t)\mathcal{N}_{[-1,1]}(\cos\theta_2 \mid \mu_t, \sigma_t) + \frac{1-\zeta}{4}\,.
\label{eqn:spin_tilt_model} 
\end{equation}
We here allow for the location of the Gaussian subpopulation to vary, following~\cite{2022A&A...668L...2V}. Priors on the hyperparameters are given in Table~\ref{tab:def_bbh_spin_priors}.

\begin{deluxetable}{ccc}
\tablecaption{Summary of \defbbh model parameters for spin magnitudes (Equation~\ref{eqn:spin_mag_model}) and tilt angles (Equation~\ref{eqn:spin_tilt_model}).}
\tablehead{
\colhead{Parameter} & \colhead{Description} & \colhead{Prior}
}
\label{tab:def_bbh_spin_priors}
\startdata
$\mu_{i,\chi}$ & Location of the $i^{\rm th}$ truncated Gaussian & U($0$, $1$) \\
$\sigma_{i, \chi}$ & Width of the $i^{\rm th}$ truncated Gaussian & U($0.005$, $1$) \\
$\lambda_{\chi_1}$ & mixing fraction of the first truncated Gaussian for the primary spin magnitude & U($0.5$, $1$) \\
$\lambda_{\chi_2}$ & mixing fraction of the first truncated Gaussian for the secondary spin magnitude & U($0.5$, $1$) \\
$\mu_t$ & Location of the Gaussian component of the $\cos\theta$ distribution & U($-1$, $1$) \\
$\sigma_t$ & Width of the Gaussian component of the $\cos\theta$ distribution & U($0.01$, $4$) \\
$\zeta$ & Fraction in the Gaussian component of the $\cos\theta$ distribution & U($0$, $1$) \\
\enddata
\end{deluxetable}

\noindent
\textbf{\defbbh redshift model}: We model the redshift merger rate evolution with a power law on top of the time-dilated differential comoving volume:
\begin{equation}
p(z\mid\kappa) \propto \frac{1}{1+z}\frac{d V_c}{d z}(1+z)^\kappa,
\label{eq:powerlawredshift}
\end{equation}
where the prefactor converts from a rate density in comoving volume and source-frame time to detector-frame time and redshift.
In other words, the comoving rate density scales as $\mathcal{R} \propto (1+z)^\kappa$.
We use a prior on $\kappa$ as specified in Table~\ref{tab:redshift_model_priors}. The posterior inferences of the parameters are shown in Figure~\ref{fig:zdist}.

\begin{deluxetable}{ccc}
\tablecaption{Summary of \defbbh redshift model parameter (top) and priors and \fullpopMD model parameters (bottom), and the corresponding priors.}
\tablehead{
\colhead{Parameter} & \colhead{Description} & \colhead{Prior}
}
\label{tab:redshift_model_priors}
\startdata
$\kappa_z$ & Power-law index on comoving merger rate evolution & U($-10, 10$) \\
\tableline
$\gamma$ & The low redshift index of the \fullpopMD model & U($-10, 10$) \\
$z_{\rm peak}$ & The peak redshift parameter of the \fullpopMD model & U($0, 2.3$)\\
$\alpha$ & The high redshift index of the \fullpopMD model & U($0, 10$) \\
\enddata
\end{deluxetable}

\subsubsection{\fullpop Model}
\label{app:fullpop}
The strongly parametrized \fullpop model fits the complete \ac{CBC} spectrum in primary mass and mass ratio.
The \fullpop model is derived from \defbbh by adding a third power-law to model the \ac{NS} or mass-gap compact object population,
\begin{eqnarray}
	p_\text{BP}(m_1 \mid \alpha_1, \alpha_2, \alpha_3, m_\text{break, 1}, m_\text{break, 2}, m_\text{1,low}, m_\text{high}) = \frac{1}{N}
	\begin{cases}
		  K_1 K_2 C_1 m_1^{-\alpha_1} & m_\text{1,low} \leq m_1  < m_\text{break, 1} \\
		  K_2 C_2 m_1^{-\alpha_2} & m_\text{break, 1} \leq m_1  < m_\text{break, 2} \\
		  C_3 m_1^{-\alpha_3} & m_\text{break, 2} \leq m_1  < m_\text{high},
	\end{cases}
	\label{eq:default_cbc_m1_pl_spec}
\end{eqnarray}
where $\alpha_1, \alpha_2,$ and $\alpha_3$ are the power-law indices, the transition between these different power laws occur at $m_\text{break, 1}$ and $m_\text{break, 2}$.
The factors $C_1, C_2,$ and $C_3$ are normalizations of individual powers in their respective mass ranges
\begin{equation}
C_1 = \frac{1 - \alpha_1}{m_\text{break, 1}^{1 - \alpha_1} - m_\text{1, low}^{1 - \alpha_1}}; \ C_2 = \frac{1 - \alpha_2}{m_\text{break, 2}^{1 - \alpha_2} - m_\text{break, 2}^{1 - \alpha_2}}; \ C_3 = \frac{1 - \alpha_3}{m_\text{high}^{1 - \alpha_3} - m_\text{break, 2}^{1 - \alpha_3}},
\end{equation}
and $K_1$ and $K_2$ are correction factors to ensure the continuities at the first and second break in the power-law
\begin{equation}
K_1 = \frac{C_2}{C_1} m_\text{break, 1}^{\alpha_1 - \alpha_2}; K_2 = \frac{C_3}{C_2} m_\text{break, 2}^{\alpha_2 - \alpha_3},
\end{equation}
The overall normalization constant $N$ is given by 
\begin{equation}
N = K_1 K_2 + K_2 + 1.
\end{equation}
The combined distribution is represented by Equation (\ref{eq:default_bbh_m1_spec}) except that the power-law is replaced by the expression in Equation (\ref{eq:default_cbc_m1_pl_spec}) for modelling full CBC population.

We model the full CBC mass ratio spectrum using three power laws where each power-law fits a different \ac{CBC} population, namely, \acp{BNS}, \acp{NSBH}, and \acp{BBH} with power-law indices $\beta_{\rm{BNS}}, \beta_{\rm{NSBH}}$ and $\beta_{\rm{BBH}}$ respectively, conditioned on primary mass $m_1$,
\begin{eqnarray}
p(q \mid \beta_{\rm{BNS}}, \beta_{\rm{NSBH}}, \beta_{\rm{BBH}}, m_{\textsc{1,low}}, m_1) \propto \begin{cases}
q^{\beta_{\rm{BNS}}}, \ \  m_1 \leq 2.5 \\
q^{\beta_{\rm{NSBH}}}, \ \  m_1 > 2.5,\ q\,m_1 \leq 2.5 \\
q^{\beta_{\rm{BBH}}}, \ \  q\,m_1 > 2.5
\end{cases}
\end{eqnarray}

\noindent
\textbf{\fullpop spin and redshift models}: The spin magnitude, spin tilt, and redshift distributions are the same as in \defbbh (Appendix~\ref{app:defbbh}), except that the spin magnitude of any \ac{NS} component (in \acp{BNS} and \acp{NSBH}) is truncated at 0.4 rather than 1 (Table~\ref{tab:models}).

\fullpop differs from \fullpopfive, the default full-spectrum model used in \gwtcfive, in two major ways.
First, \fullpopfive modeled the two-dimensional mass distribution using primary and secondary mass rather than a conditional mass ratio distribution, which yielded higher \ac{BNS} rates, as these rates are sensitive to mass ratio modeling choices.
Second, \fullpop does not explicitly model a lower or upper mass gap, whereas \fullpopfive did.
As previous catalogs have continued to rule out a completely empty lower mass gap, we did not find it necessary to retain this model complexity~\citep{2026arXiv261214157C}.
However, \fullpop is not necessarily a better fit to the data than \fullpopfive.
Both models perform well in posterior predictive checks, and their prior volumes are too different to reliably compare Bayes factors.
The transition to \fullpop was instead motivated by this model's simplicity and ability to directly compare with \defbbh.
Figure~\ref{fig:gwtc5:mass} compares the primary mass distributions of \fullpop and \fullpopfive.

\begin{deluxetable}{ccc}
\tablecaption{Summary of \fullpop model parameters and priors.}
\tablehead{
\colhead{Parameter} & \colhead{Description} & \colhead{Prior}
}
\label{tab:fullpop6_parameters}
\startdata
$\alpha_i$ & {Power-law index} of i$^{\rm th}$ primary-mass power law & U$(-4, 12)$ \\
$m_{\rm break, 1}$ & {1st Power-law break} location & U$(3, 10)$ \\
$m_{\rm break, 2}$ & {2nd Power-law break} location & U$(20, 50)$ \\
$\mu_1$ & Location of the first peak & U$(5, 20)$ \\
$\sigma_1$ & Width of the first peak & U$(0,10)$ \\
$\mu_2$ & Location of the second peak & U$(25, 60)$ \\
$\sigma_2$ & Width of the second peak & U$(0,10)$ \\
$m_{\rm 1, low}$ & Lower edge of taper function & U$(1, 1.4)$ \\
$\delta_{\rm m,1}$ & Mass range of low mass tapering & U$(0,10)$ \\
$\lambda_0, \lambda_1$ & Mixing fractions between power law and peaks & ${\rm Dir}(\mathbf{\alpha}=(1,1,1))$ \\
$m_{\rm high}$ & Maximum mass for distribution, which is pinned to $m_{\rm high} = 300\,\Msun$ by default & $\delta(m_{\rm high} - 300)$ \\
\tableline
$\beta_{\rm BBH}$ & Power-law index of mass-ratio power law for \acp{BBH} & U$(-2,7)$ \\
$\beta_{\rm BNS}$ & Power-law index of mass-ratio power law for \acp{BNS} & U$(-2,7)$ \\
$\beta_{\rm NSBH}$ & Power-law index of mass-ratio power law for \acp{NSBH} & U$(-8,3)$ \\
$m_{\rm 2, low}$ & Lower edge of taper function in $m_2$ & U$(1, m_{\rm 1, low})$ \\
$\delta_{\rm m,2}$ & Mass range of low-mass tapering in $m_2$ & U$(0,10)$ \\
\enddata
\end{deluxetable}

\subsection{\pixelpop}
\label{sec:pixelpop}

We use \pixelpop as our default weakly-parametrized model. We describe the details of the \pixelpop models used here. Relative to the previous implementations described in \cite{2025PhRvD.111f3043H, 2025PhRvD.111f1305H, 2026ApJ..1006L...5A} and which was used in our previous analysis \cite{2026arXiv260527226T}, the \pixelpop model here incorporates a more sophisticated latent field prior. For a general description on the improved field prior, see \cite{LIGO-T2600472}.
The general approach remains the same, however: \pixelpop defines a binned latent field $\mathcal{R}(\theta)$ over a multivariate domain $\theta$ (for instance, $\theta = [m_1, q]$ is set to primary mass and mass ratio for \pixelpop[m_1][q]).
The additional population parameters which are not part of the latent field are modeled using the default parametric models described in Table~\ref{tab:models}. 
The latent field prior is determined by a set of three additional meta-parameters (or hyper-hyperparameters), $\sigma$, $\nu$ and $\vec{\ell}$. In short, $\sigma$ is the overall scale of the latent field, $\nu$ is the smoothness of the latent field, and $\vec{\ell}$ is a vector of correlation lengths for each dimension of the latent field. 
The implementation of the latent field prior is based on the stochastic partial differential equation approximation to the Mat\'ern Gaussian process, which is identical to a Gaussian process with a Mat\'ern kernel (apart from the boundaries, where the uncertainty envelope doubles relative to the standard Gaussian process), but is more computationally efficient.

For some parameters, we restrict the space using additional constraints. In the \pixelpop inferences involving mass ratio $q$, we restrict the space so that the secondary mass $m_2 = q m_1$ is always above $1\,\Msun$ for the full-\ac{CBC} inferences, or $m_2 > 3\,\Msun$ for the \ac{BBH}-only inferences. 
In the all-\ac{CBC} inferences, we also excise the region where $m_1 > 60\,\Msun$ and $m_2 < 3\,\Msun$, which was not covered by GWTC-3.0 injections and so search sensitivity cannot be estimated self-consistently.

\begin{figure*}[ht]
	\centering
	    \includegraphics[width=1.0\textwidth]{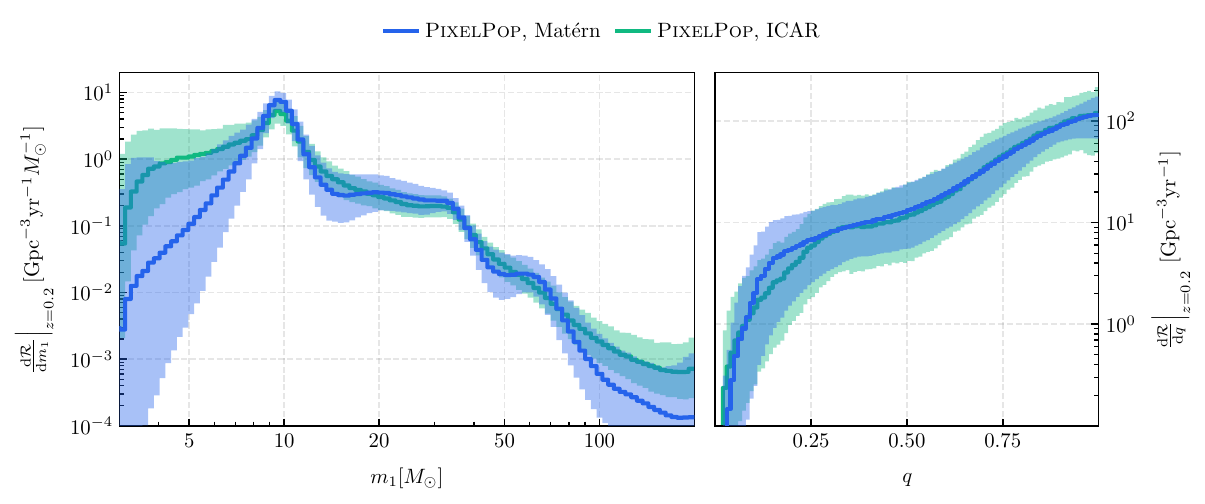}
	    \caption{Primary mass (\emph{left}) and mass ratio (\emph{right}) distributions of \acp{BBH} inferred by \pixelpop[m_1][q] with the Mat\'ern (\emph{blue}) and \ac{ICAR} (\emph{green}) field priors.}
        \label{fig:pixelpop_icar_m1q}
\end{figure*}

\begin{figure*}[ht]
	\centering
	    \includegraphics[width=1.0\textwidth]{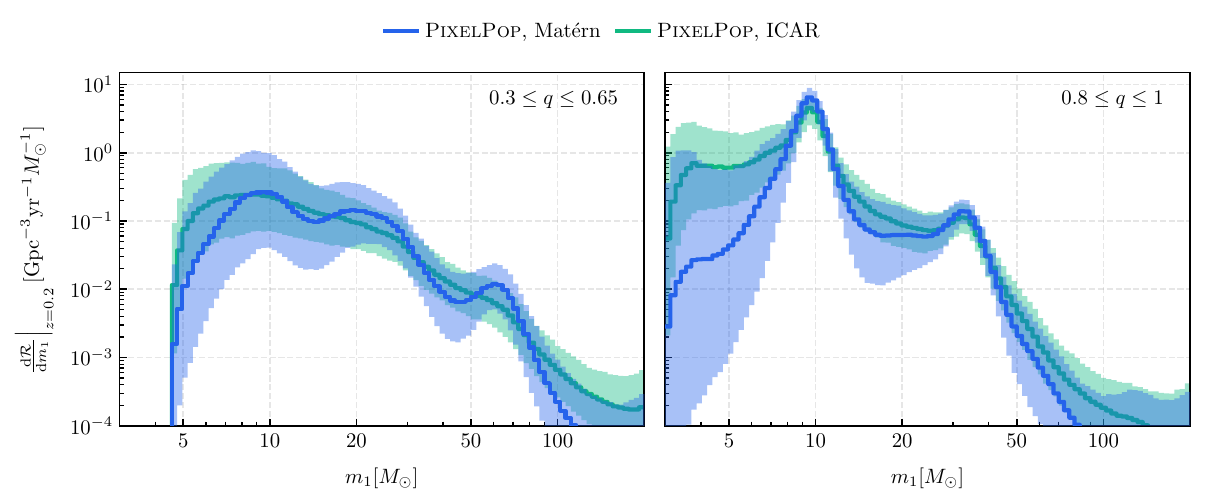}
	    \includegraphics[width=1.0\textwidth]{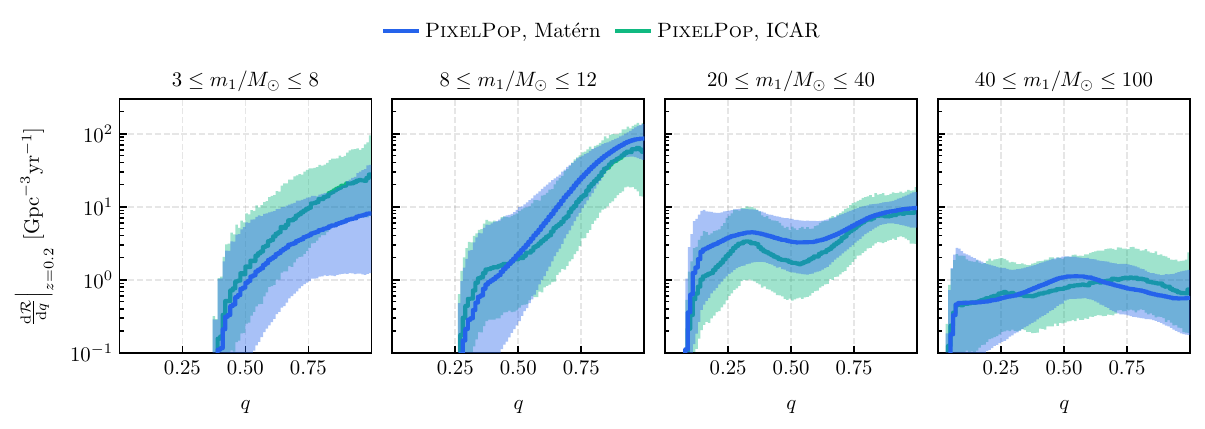}
	    \caption{As Figure~\ref{fig:pixelpop_icar_m1q}, but with the rate integrated over the indicated ranges of mass ratio (\emph{top}) and primary mass (\emph{bottom}).}
        \label{fig:pixelpop_icar_slices}
\end{figure*}

To test the sensitivity of our results to the choice of field prior, we repeat the \ac{BBH}-only \pixelpop[m_1][q] inference with the Mat\'ern prior replaced by the older version, isotropic \ac{ICAR} prior, which has a single isotropic coupling parameter and smoothness parameter.
Figures~\ref{fig:pixelpop_icar_m1q}--\ref{fig:pixelpop_icar_slices} compare the two.
Where the data are informative the inferences agree, including the \TenMsun and \ThirtyFiveMsun features and the preference for equal-mass systems.
They differ only where few events are observed: below $m_1 {\sim} 6\,\Msun$ near $q {\sim} 1$ and above $m_1 {\sim} 80\,\Msun$, the \ac{ICAR} prior extrapolates a roughly constant rate, whereas the Mat\'ern prior lets the rate fall off.
Merger rates in these regions are therefore more prior-dependent. 
In general, the Mat\'ern field prior pools information more realistically which leads to sharper constraints on the population in well-informed regions (e.g., the $10\,\Msun$ peak), while remaining more uncertain in regions with lower information.

\subsection{Additional Models}
\subsubsection{\mtwogap}
\label{app:m2gap}

We adopt the secondary-mass gap prescription of \citet{2026Natur.652..874T} in our \mtwogap mass model.
The primary mass distribution follows the \bpltp model described in Appendix~\ref{app:defbbh}.
The conditional secondary mass distribution is
\begin{equation}
    p(m_2\mid m_1,\Lambda) =
    F(m_1) S(m_2\mid m_{\mathrm{2,low}},\delta_{m,2})
    \begin{cases}
        m_2^{\beta_q}, & m_{\mathrm{2,low}} \leq m_2 \leq m_1 \leq m_g,\\
        m_2^{\beta_q}, & m_1 > m_g \text{ and } m_2 \in [m_{\mathrm{2,low}}, m_g) \cup (m_g + w_g, m_1],\\
        0, & \mathrm{else}.
    \end{cases}
    \label{eq:m2gap_secondary}
\end{equation}
Here $S$ is the low-mass taper defined in Appendix~\ref{app:defbbh}, $\beta_q$ is the mass ratio power-law index, $m_g$ and $w_g$ are the lower edge and width of the mass gap, and $F(m_1)$ is a primary-mass dependent normalization factor.
We use the same priors as \citet{2026Natur.652..874T}: $m_g{\sim}\mathcal{U}(20,150)\,\Msun$ and $w_g{\sim}\mathcal{U}(0,150)\,\Msun$.
The gap is imposed only on $m_2$.
Primary black holes can lie within this interval.
We use the default spin magnitude, spin tilt, and redshift models described in Appendix~\ref{app:defbbh}.
\subsubsection{\bivskewnorm}
\label{app:bivskewnorm}

The \bivskewnorm model describes the two-dimensional distribution of effective spins as a truncated version of a standard multivariate skew-normal model~\citep{Azzalini:1996}. 
First used in \cite{2026arXiv260527226T}, \bivskewnorm combines the bivariate Gaussian model~\citep{2020ApJ...895..128M} used in previous \ac{LVK} analyses~\citep{2026ApJ..1005L..51A, 2023PhRvX..13a1048A} with the skew-normal $\chieff$ model proposed in \cite{2025ApJ...990..147B}.
The \bivskewnorm model is formally defined as,
\begin{equation}
	p(\chieff, \chip) \propto
  \begin{cases}
     2 \mathcal{N} (\vec{\chi} \mid \vec{\mu}, \Sigma) \, \Phi \big((\vec{\chi} - \vec{\mu}) \cdot \vec{\alpha}\big)  & \text{if } \chieff \in [-1, 1] \text{ and } \chip \in [0, 1], \\
   0 & \text{otherwise,}\\
  \end{cases}
  \label{eqn:bivskewnorm}
\end{equation}
where $\mathcal{N}$ is a multidimensional normal distribution and $\Phi$ is the cumulative distribution function of a standard normal distribution.
Here, $\vec{\mu} = (\mu_{\rm eff}, \mu_{\rm p})$ is the mean vector in effective spin space, and $\Sigma$ is the covariance matrix, parametrized by the normalized covariance $\rho$:
\begin{equation}
	\Sigma = \begin{bmatrix}
\sigma^2_{\rm eff} & \rho \sigma_{\rm eff} \sigma_{\rm p}\\
\rho \sigma_{\rm eff} & \sigma_{\rm p}^2
	\end{bmatrix}.
\end{equation}
The vector $\vec{\alpha} = (\alpha_{\rm eff}, \alpha_{\rm p})$ defines a two-dimensional skew, with components that can formally can take any real numbered value.
The components $\alpha_{\rm eff}$ and $\alpha_{\rm p}$ are not directly interpretable as the skew of the \textit{marginal} $\chieff (\chip)$ distributions. 
Rather, $\vec \alpha$ points along the axis of skew in the two-dimensional effective spin plane and its magnitude represents the degree of skew about that axis. 
Instead of looking at $\vec \alpha$ directly, we compute a model-independent measure of the skew of the marginal distributions (quoted in Section~\ref{sec:effective spin}), defined as the standardized third central moment, 
\begin{equation}
    \mathrm{skew}[x] = \frac{
        E\left[\left(x - E[x]\right)^3\right]
    }{
        E\left[\left(x - E[x]\right)^2\right]^{3/2}
    }
\label{eqn:skew}
\end{equation}
where $E[...]$ denotes the expectation value and $x \in \{\chieff, \chip\}$. 
Negative (positive) values of the skew indicate that the distribution of $x$ is wider to the left (right) of the peak.
We also calculate a model-independent measure of the correlation between $\chieff$ and $\chip$, the Pearson correlation coefficient~\citep{1895RSPS...58..240P}, defined as 
\begin{equation}
    \mathrm{corr}[x,y] = \frac{E[xy]-E[x]E[y]}
{\sqrt{\left(E[x^2]-E[x]^2\right)\left(E[y^2]-E[y]^2\right)}}~.
    \label{eqn:corr}
\end{equation}
Priors for the \bivskewnorm model are listed in Table~\ref{tab:bivskewnorm_priors}.

\begin{deluxetable}{ccc}
\tablecaption{Summary of parameters sampled for the \bivskewnorm model and their priors.}
\tablehead{
\colhead{Parameter} & \colhead{Description} & \colhead{Prior}
}
\label{tab:bivskewnorm_priors}
\startdata
$\mu_{\rm eff}$ & {Location of peak of $\chieff$ distribution} & U$(-1, 1)$ \\
$\mu_{\rm p}$ & {Location of peak of $\chip$ distribution} & U$(0.05, 1)$ \\
$\sigma_{\rm eff}$ & {Width of $\chieff$ distribution} & U$(0, 1)$ \\
$\sigma_{\rm p}$ & {Width of $\chip$ distribution} & U$(0.07, 1)$ \\
$\epsilon_{\rm eff}$ & {$\chieff$ component of the scaled, two-dimensional skew} & U$(-1, 1)$ \\
$\epsilon_{\rm p}$ & {$\chip$ component of the scaled, two-dimensional skew} & U$(-1, 1)$ \\
$\rho$ & {Covariance between $\chieff$ and $\chip$} & U$(-1, 1)$ \\
\enddata
\tablecomments{For ease of consistency with past analyses \citep{2025ApJ...990..147B,2026arXiv260527226T}, we define our priors in terms of $\epsilon_{\rm eff}$ and $\epsilon_{\rm p}$, quantities bounded on $(-1, 1)$ and related to $\alpha_{\rm eff (p)}$ (Equation~\ref{eqn:bivskewnorm}) with $\alpha_{\rm eff (p)} = \epsilon_{\rm eff (p)} + \tan (\frac{\pi}{2} \epsilon_{\rm eff (p)})$.}
\end{deluxetable}
\subsubsection{\gtwou}
\label{app:gtwou}

We use a modified version of the \gtwou model defined in Equation~(S1) of~\citet{2026arXiv260612205A} as our primary model for a mass-evolving $\chieff$ distribution.
The model is defined as
\begin{multline}
  p(\chieff \mid m_1) = \xi_G(m_1)\, \mathcal{N}_{[-1,1]}\left(\chieff \mid \mu_{\rm eff}(m_1),\sigma_{\rm eff}(m_1) \right) \\
  + \left[1-\xi_G(m_1)\right]
  \left(\xi_U^+(m_1)\, \widetilde{U}_{[0, \chi_{\rm eff}^{\max}]}\left(\chieff\right) + \left[1-\xi_U^+(m_1)\right]\, \widetilde{U}_{[\chi_{\rm eff}^{\min},0]}\left(\chieff\right) \right),
\label{eq:gtwou}
\end{multline}
where $\widetilde{U}^+$ and $\widetilde{U}^-$ describe the uniform components on the positive and negative sides of $\chieff=0$, respectively.
Their inner edges are fixed at zero and smoothed with a normal cumulative distribution function of width $0.01$ to remove discontinuities.
Their outer edges, $\chi_{\rm eff}^{\max}$ and $\chi_{\rm eff}^{\min}$, are inferred from the data. 
The skew-normal bulk of the original model in \citet{2026arXiv260612205A} is replaced with a truncated normal.
We let the location $\mu_{\rm eff}$ and width $\sigma_{\rm eff}$ of the Gaussian evolve with primary mass via cubic splines with seven nodes equally spaced in $\log m_1$ over $m_1 \in [3,300]\,\Msun$.
At each node, we allow $\mu_{\rm eff}$ to vary between $-1$ and $1$ and impose an upper bound of $0.15$ on $\sigma_{\rm eff}$ to prevent degeneracies between a broad Gaussian bulk and the uniforms. 

The relative contributions of the three components are controlled by the mixing fractions $\xi_G(m_1),\,\xi_U^+(m_1)\in[0,1]$: $\xi_G(m_1)$ determines the fraction of the population in the Gaussian bulk, with the remaining $1-\xi_G(m_1)$ shared between the two uniforms.
Within this non-Gaussian component, $\xi_U^+(m_1)$ gives the fraction in the positive uniform and $1-\xi_U^+(m_1)$ the fraction in the negative uniform.
We model the mass dependence of the mixing fractions with latent cubic splines, using 10 (8) nodes for $\xi_G$ ($\xi_U^+$), which are equally spaced in $\log m_1$ over $m_1 \in [3,300]\,\Msun$.
The splines are mapped to mixing fractions using the spike-and-slab prescription in Equation~(S2) of~\citet{2026arXiv260612205A}.

The effective-spin parameters and priors of the \gtwou model are summarized in Table~\ref{tab:g_two_u_parameters}.

\begin{deluxetable}{ccc}
\tablecaption{Summary of the \gtwou model parameters and priors.}
\tablehead{
\colhead{Parameter} & \colhead{Description} & \colhead{Prior}
}
\label{tab:g_two_u_parameters}
\startdata
$\mu_{{\rm eff},i}$ & Gaussian location at the $i^{\rm th}$ spline node & $U(-1, 1)$ \\
$\sigma_{{\rm eff},i}$ & Gaussian width at the $i^{\rm th}$ spline node & $U(0.005, 0.15)$ \\
$u^{G}_i$ & Latent value of $\xi_G(m_1)$ at the $i^{\rm th}$ spline node & $\mathcal{N}(0, 1)$ \\
$u^{U}_i$ & Latent value of $\xi_U^+(m_1)$ at the $i^{\rm th}$ spline node & $\mathcal{N}(0, 1)$ \\
$\chieff^{\max}$ & Outer edge of the $\chieff>0$ uniform & $U(0.05, 1)$ \\
$\chieff^{\min}$ & Outer edge of the $\chieff<0$ uniform & $U(-1, -0.05)$ \\
\enddata
\end{deluxetable}

\subsubsection{\spinsubpop}
\label{app:spinsubpop}

\spinsubpop is a phenomenological mixture model designed to search for a subpopulation of hierarchical mergers, identical to the model described in Appendix~E of \citet{2026ApJ..1001L..40F}.
The subdominant population is defined by its primary spin magnitude distribution, which is peaked at $\chi_1=0.69$, the characteristic spin of a remnant from the merger of two comparable-mass, nonspinning black holes~\citep[e.g.,][]{2016ApJ...825L..19H,2016ApJ...831..187A,2017PhRvD..95l4046G,2017ApJ...840L..24F,2019PhRvD.100d3027R}.
We emphasize that although this is a strong prior choice, we do not enforce the existence of this subpopulation.
The subdominant population's other dimensions (i.e. its mass, spin orientation, and redshift distributions) are fit separately from the main population.
The mixture model therefore has the form
\begin{equation}
\begin{aligned}
    p(m_1,\cos{\theta_1},\chi_1,m_2,\cos{\theta_2},\chi_2, z | \Lambda) &= f p_S(m_1, m_2, \cos{\theta_1},\cos{\theta_2}, z|\lambda_S)\mathcal{N}_{[0,1]}(\chi_1 \mid \mu^{\chi_1}_S,\sigma^{\chi_1}_S) \mathcal{N}_{[0,1]}(\chi_2 \mid \mu^{\chi_2}_S,\sigma^{\chi_2}_S) \\
    &+ (1-f) p_M(m_1, m_2, \cos{\theta_1},\cos{\theta_2}, z |\lambda_M)\mathcal{N}_{[0,1]}(\chi_1 \mid \mu^{\chi},\sigma^{\chi}) \mathcal{N}_{[0,1]}(\chi_2 \mid \mu^{\chi},\sigma^{\chi}) ,
\end{aligned}
\end{equation}
where $f$ is the fraction of systems in the subdominant population.
Here,  $\lambda_j$ are the sets of hyperparameters that govern the distribution of masses and spin tilts for both subpopulations, and $j=\{S,M\}$ labels the subdominant ($S$) and main ($M$) populations.

The functional forms for the main population and subpopulation are similar, though all parameters of these models differ between the two.
The redshift and spin tilt distributions within each subpopulation follow the default \ac{BBH} models in Table~\ref{tab:models}.
The main population is required to have independent but identically distributed spin magnitudes ($\mu^{\chi_1}_M=\mu^{\chi_2}_M=\mu^\chi_M$ and $\sigma^{\chi_1}_M=\sigma^{\chi_2}_M=\sigma^\chi_M$), whereas the subpopulation is allowed to have a different distribution of primary and secondary spin magnitudes ($\mu^{\chi_1}_S\neq\mu^{\chi_2}_S$, $\sigma^{\chi_1}_S\neq\sigma^{\chi_2}_S$), to allow for a scenario with one second-generation and one first-generation component.
We additionally fix $\mu^{\chi_1}_S=0.69$ and $\sigma_S^{\chi_1}=0.1$, but $f$ is a free parameter that is allowed to be zero.
We place a uniform prior on $f$ in the range $[0,0.5]$.

Both subpopulations use a pairing function formalism for the mass distribution, allowing us to fit for separate component mass distributions along with their mass-ratio dependent pairing \citep{2020ApJ...891L..27F}.
We employ a Gaussian pairing function in mass ratio, $q=m_2/m_1$, truncated in the range $(0,1]$.
Inspired by \citet{2026Natur.652..874T} and \citet{2024ApJ...962...69F}, the hyperparameters governing both components are identical for the main population, except that we allow differing maximum masses for the primary and secondary components.
For the subpopulation, all hyperparameters are allowed to differ between the primary and secondary masses, as we expect first-generation BHs to have a different mass distribution than second-generation BHs.
All component mass distributions match the functional form of the default \ac{BBH} model's primary mass in Table~\ref{tab:models}, which we abbreviate as \textsc{BP2P}.
For a given subpopulation, the resulting two-dimensional mass distribution is then
\begin{equation}
    p_j(m_1,m_2|\lambda_j) \propto \text{BP2P}(m_1|\lambda_j^{m_1})\text{BP2P}(m_2|\lambda_j^{m_2})\mathcal{N}(q|\mu^q_j,\sigma^q_j) ,
\end{equation}

As \spinsubpop has $\mathcal{O}(70)$ hyperparameters, we do not list them all here and instead refer readers to Appendix~\ref{app:default models}, as \spinsubpop uses the same hyperpriors as \defbbh for all analogous hyperparameters.

\subsubsection{\isolatedpeak}
\label{app:isolatedpeak}

The \isolatedpeak model is derived from the \textsc{Isolated Peak} model used in our \gwtcfour (Appendix~C.1 of \citet{2026ApJ..1005L..51A}) and \gwtcfive studies.
Here, we add another subpopulation in the form of a strongly-modelled component at $m_1\ThirtyFiveMsun$.
The peaks in the primary mass distribution are described by log-Gaussian peaks and Table~\ref{tab:isolatedpeak_parameters} shows the parameter descriptions and prior ranges for these peaks.
\begin{deluxetable}{ccc}
\tablecaption{Summary of \isolatedpeak model parameters and priors.}
\tablehead{
\colhead{Parameter} & \colhead{Description} & \colhead{Prior}
}
\label{tab:isolatedpeak_parameters}
\startdata
$\mu_1$ & Location of the first peak & N$_{[7, 15]}(10, 5)$ \\
$\sigma_1$ & Width of the first peak & N$_{[0.04, 0.2]}(0, 0.2)$ \\
$\mu_2$ & Location of the second peak & N$_{[28, 40]}(35, 5)$ \\
$\sigma_2$ & Width of the second peak & N$_{[0.04, 0.3]}(0, 0.2)$ \\
$\lambda_0, \lambda_1$ & Mixing fractions between peaks and continuum & ${\rm Dir}(\mathbf{\alpha}=(1,1,1))$ \\
\enddata
\end{deluxetable}

\noindent
We explored a modified \isolatedpeak model that truncates the log-Gaussian peaks, and found that the prior choices for the truncation of the peaks is not informative of the bounds of the peaks.
\subsubsection{\linskew: Mass ratio and redshift correlations with the location, width, and skew of the \chieff distribution}
\label{app:linskew}

\begin{deluxetable}{ccc}
\tablecaption{Summary of parameters sampled for the two \linskew model variants and their priors. Here, $x$ is either $q$ or $z$, with $x_{\max}=1$ for $x=q$ and $x_{\max}=1.9$ for $x=z$.}
\tablehead{
\colhead{Parameter} & \colhead{Description} & \colhead{Prior}
}
\label{tab:linskew_priors}
\startdata
    $\mu_{\rm eff}|_{1,x}$ & {Location of peak of the $\chieff$ distribution at $x=x_{\max}$} & U$(-1,1)$ \\
    $\mu_{\rm eff}|_{0,x}$ & {Location of peak of the $\chieff$ distribution at $x=0$} & U$(-1,1)$ \\
    $\log\sigma_{\rm eff}|_{1,x}$ & {Natural log of the width of the $\chieff$ distribution at $x=x_{\max}$} & U$(-1.5,0.3)$ \\
    $\log\sigma_{\rm eff}|_{0,x}$ & {Natural log of the width of the $\chieff$ distribution at $x=0$} & U$(-1.5,0.3)$ \\
    $\epsilon_{\rm eff}|_{1,x}$ & {Skewness of the $\chieff$ distribution at $x=x_{\max}$} & U$(-1,1)$ \\
    $\epsilon_{\rm eff}|_{0,x}$ & {Skewness of the $\chieff$ distribution at $x=0$} & U$(-1,1)$ \\
    \enddata
\end{deluxetable}

We explore correlations between $\chieff$ and mass ratio or redshift through the \linskew model, which describes the marginal $\chieff$ distribution as an epsilon skew-normal distribution with a location, width, and skew allowed to vary linearly with $q$ or $z$. 
The model combines \cite{2025ApJ...990..147B} with \cite{2021ApJ...922L...5C} and \cite{2022ApJ...932L..19B}, and was first presented in Appendix~C and Appendix~D of \citet{2026arXiv260527226T}.
The \linskew model is formally defined as
\begin{equation}
    p(\chieff \mid x) \propto 
    \begin{cases}
        \left(1+\epsilon_{\rm eff}(x)\right) 
            \mathcal{N}_{[-1,1]}\left(\chieff \mid \mu_{\rm eff}(x), \sigma_{\rm eff}(x)\left(1+\epsilon_{\rm eff}(x)\right)\right)
                 \qquad \chieff \leq \mu_{\rm eff}(x) \\
        \left(1-\epsilon_{\rm eff}(x)\right) 
            \mathcal{N}_{[-1,1]}\left(\chieff \mid \mu_{\rm eff}(x), \sigma_{\rm eff}(x)\left(1-\epsilon_{\rm eff}(x)\right)\right)
                 \qquad \chieff \geq \mu_{\rm eff}(x)

    \end{cases}
\end{equation}\
where $x\in \{q, z\}$ and 
\begin{equation}
    \label{eqn:linskew_mu}
    \mu_{\rm eff}(x) = \mu_{\rm eff}|_{0,x} + \delta\mu_{\rm eff}|_x x,
\end{equation}
\begin{equation}
    \label{eqn:linskew_logsigma}
    \log\sigma_{\rm eff}(x) = \log\sigma_{\rm eff}|_{0,x} + \delta\log\sigma_{\rm eff}|_x x, 
\end{equation}
\begin{equation}
    \label{eqn:linskew_epsilon}
    \epsilon_{\rm eff}(x) = \epsilon_{\rm eff}|_{0,x} + \delta\epsilon_{\rm eff}|_x x.
\end{equation}
Instead of directly sampling the slope and intercept of each quantity (e.g., $\delta\mu_{\rm eff}|_x$ and $\mu_{\rm eff}|_{0,x}$), we sample the quantity at each physical boundary of $x$ and use these to calculate the slope and intercept. 
Setting priors in this way ensures that the model is well-behaved across the entire range of $x$ and avoids unphysical behavior at the boundaries.
Priors for the two \linskew model variants are listed in Table~\ref{tab:linskew_priors}.

\begin{figure}
    \centering
    \includegraphics[width=\textwidth]{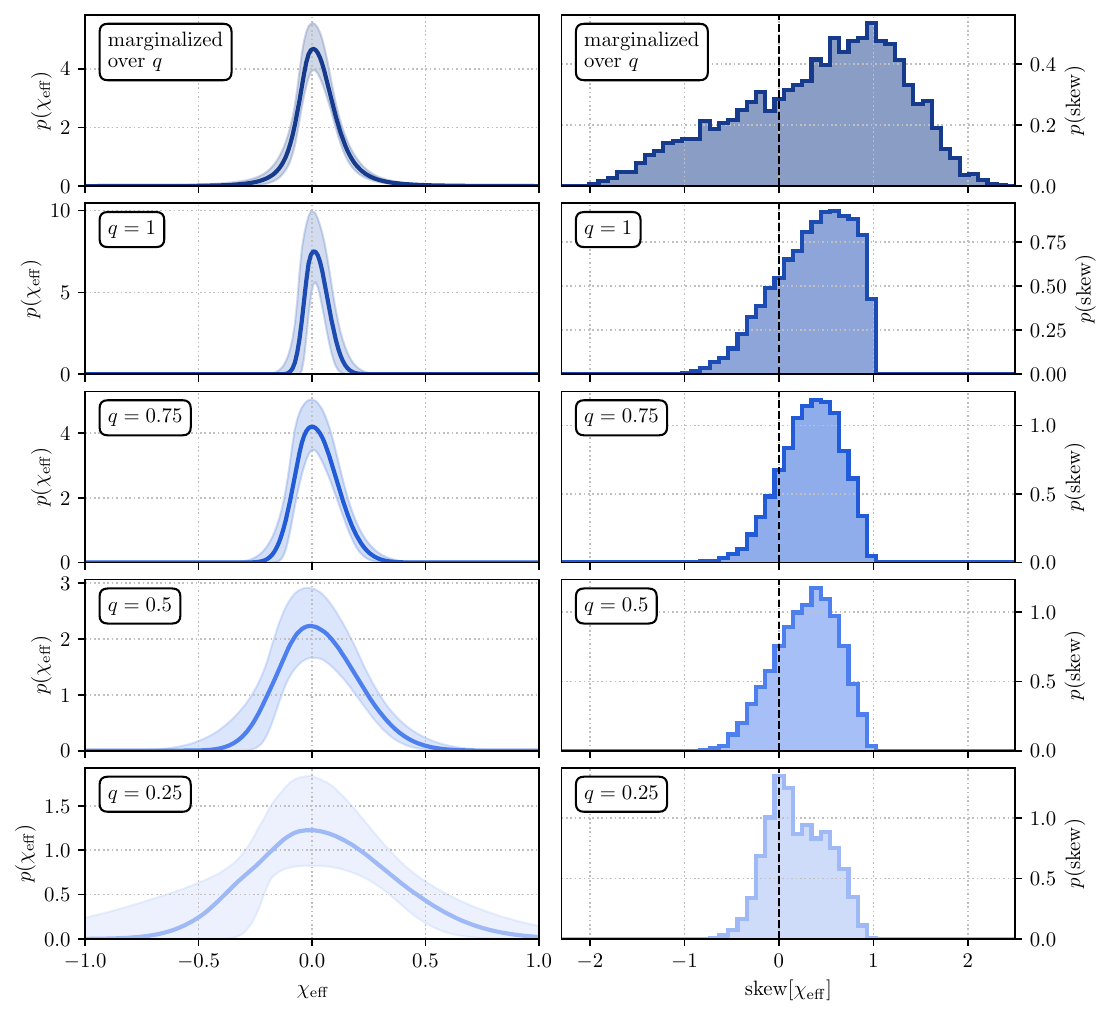}
    \caption{
        $\chieff$ population distributions and skew  under the $q$ variation of the \linskew model. 
        In the lefthand column, lines are medians and bands are 90\% credible intervals. 
        In the righthand column, histograms are posteriors on the skew (Equation~\ref{eqn:skew}) and the dashed lines mark zero skew (symmetric distribution).
        The top row shows results fully marginalized over $q$, while the following rows are conditioned on specific values of $q$, going from equal mass (second row) to increasingly unequal mass.
    }
    \label{fig:linskew_appendix}
\end{figure}

Results from the \linskew model are shown in Figure~\ref{fig:qzchi} in the main text, with Figure~\ref{fig:linskew_appendix} providing further details from the $q$ variation.
Figure \ref{fig:linskew_appendix} shows the $\chieff$ distribution at different values of $q$ and fully marginalized, along with the skew (Equation~\ref{eqn:skew}) of each distribution.
Even as the width of the $\chieff$ distribution increases towards unequal masses, its asymmetry remains approximately constant.
The greater uncertainty in the skew of the marginal $\chieff$ distribution (top row) is expected, as marginalizing over $q$ can produce a skewed $\chieff$ distribution even when $p(\chieff \mid q)$ is non-skewed~\citep{2021ApJ...922L...5C}.
Comparison of the $\chieff$ skew with other models is shown in Figure~\ref{fig:chieff_model_comparison} in Appendix~\ref{app:chieff asymmetry}.

\subsubsection{\copcorr: Mass ratio and redshift correlations with a copula correlation model}
\label{app:qzcopula}

Copula models allow for correlations between two parameters, while keeping their marginal distributions fixed.
Here, we are interested in the correlation between the mass ratio $q$ and the redshift $z$.
A copula can be defined using each variable's cumulative distribution function (CDF) $u$ and $v$, which are themselves uniformly distributed variables between $0$ and $1$.
A copula density function can be specified for the correlated two-dimensional density between $u$ and $v$, which determines the strength of correlation.
A coordinate transformation then provides a correlated two-dimensional density in the desired coordinates.
Formally,
\begin{equation}\label{eqn:copula_joint}
    p_{qz}(q,z\mid m_1,\Lambda,\eta_{q,z}) = p_c\big(u(q\mid m_1,\Lambda), v(z\mid\Lambda)\mid \eta_{q,z}\big)\,p_q(q\mid m_1,\Lambda)\,p_z(z\mid\Lambda),
\end{equation}
where $p_q$ and $p_z$ are the marginal distributions of $q$ and $z$.
We model correlations using a Frank copula density function~\citep{Frank1979-po},
\begin{equation}\label{eqn:frank}
    p_c(u,v \mid \eta_{q,z}) = \frac{\eta_{q,z} e^{-\eta_{q,z}(u+v)}\left(1-e^{-\eta_{q,z}}\right)}{\left(e^{-\eta_{q,z}}-e^{-\eta_{q,z}u}-e^{-\eta_{q,z}v}+e^{-\eta_{q,z}(u+v)}\right)^2} .
\end{equation}
Here, a positive value of $\eta_{q,z}$ implies a positive correlation, while a negative value implies an anti-correlation.
As the copula density is not defined at $\eta_{q,z}=0$, but $\eta_{q,z}\rightarrow 0$ implies no correlation, we assume $p_c(u,v\mid \eta_{q,z}=0)=1$.
We use the Frank copula density function as it allows for both positive and negative correlations, which are symmetric about $\eta_{q,z}= 0$, and gives physically reasonable correlated distributions~\citep{2022MNRAS.517.3928A}. 
We adopt a uniform prior on $\eta_{q,z}$ in the range $(-10,10)$.
The mass and marginal redshift distributions follow the \defbbh model, and we assume uncorrelated truncated Gaussian distributions on both $\chieff$ and $\chip$.
\subsubsection{\fullpopMD}
\label{sec:md_model}

In addition to the power-law redshift model of \fullpop (Equation~\ref{eq:powerlawredshift}), we test an alternative redshift model based on the parametric form of the Madau--Dickinson Star Formation Rate:

\begin{equation}
    \psi(z \mid \gamma, \alpha, \zeta) \propto \frac{(1 + z)^\gamma}{1 + \left[(1 + z)/(1 + \zeta)\right]^\alpha}.
    \label{Eq:MD}
\end{equation}

\noindent
The maximum of $\psi$ occurs at
\begin{equation}
    \zp = \left(\zeta + 1\right) \left[\frac{\gamma}{\alpha - \gamma}\right]^{1/\alpha} - 1
    \label{eq:zpeak}
\end{equation}
for $\gamma < \alpha$ and $\gamma \geq 0$.
When $\gamma < 0$, the redshift distribution is monotonically decreasing and peaks at $z=0$.
When $\gamma \geq \alpha$, the redshift distribution increases monotonically, and there is no turnover. At $z \ll \zp$, the spectral index of the model is given by 
\begin{equation}
    \kappa_{\rm eff} = \gamma - \frac{\alpha}{1 + (1 + \zeta)^\alpha}
    \label{Eq:lowz_MD}
\end{equation}

\noindent
Model priors are shown in Table~\ref{tab:redshift_model_priors} and the inferred redshift distribution in Figure~\ref{fig:zdist}.
No major deviations are noticeable between the inferred redshift distribution of the \fullpopMD model and the \defbbh redshift model.

\section{Analysis checks and null results}\label{app:systematics}
\subsection{Consistency checks with more stringent detection thresholds}
\label{app:ifars}

Contamination from noise transients or mis-estimation of the population likelihood can bias astrophysical inferences.
Furthermore, the accuracy of the population log-likelihood Monte Carlo estimator decreases as the number of analyzed sources increases \citep{2022arXiv220400461E, 2023MNRAS.526.3495T, 2025arXiv250907221H}.
More stringent detection thresholds can ameliorate these biases while preserving most of the information about the population distributions of \ac{BH} masses and spins \citep{2026PhRvD.113j3025W}.
As such, we repeat the \defbbh and \bivskewnorm analyses with the sources passing more stringent \ac{FAR} thresholds.
For simplicity,
we do not apply more stringent detection thresholds to \ac{O1}/\ac{O2} data:
we retain the same semi-analytic \ac{SNR} threshold,
and include the same 10 events observed through \ac{O2},
as in the main body.
For \ac{O3} onward,
we apply two more stringent \ac{FAR} thresholds of $10^{-3}\,\mathrm{yr}^{-1}$ and $10^{-5}\,\mathrm{yr}^{-1}$,
satisfied by 210 and 153 sources, respectively, in \ac{O3} and \ac{O4}.

\begin{figure*}[ht]
	\centering
	    \includegraphics[width=1.0\textwidth]{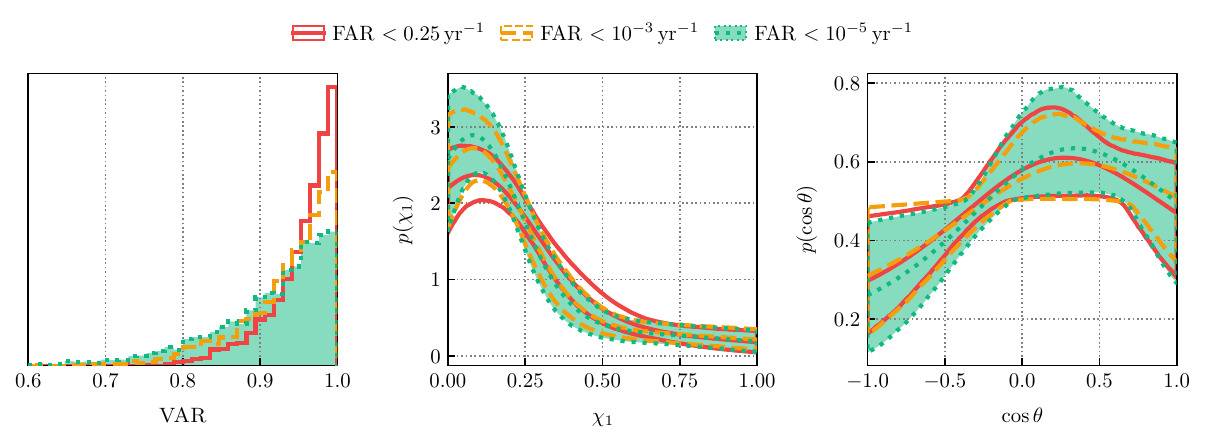}
        \caption{
        The Monte Carlo variance \var{} (\emph{left}),
        inferred primary spin magnitude distribution (\emph{middle}),
        and spin tilt distributions (\emph{right})
        obtained with the \defbbh model when analyzing sources with
        \ac{FAR} $< 0.25\,\mathrm{yr}^{-1}$ (\emph{red}),
        \ac{FAR} $< 10^{-3}\,\mathrm{yr}^{-1}$ (\emph{orange, dashed}),
        and \ac{FAR} $< 10^{-5}\,\mathrm{yr}^{-1}$ (\emph{green, dotted}).
        The left panel shows \var{} over each posterior.
        }
        \label{fig:ifars-default-component-spin}
\end{figure*}

In Figure~\ref{fig:ifars-default-component-spin} we compare the component spin magnitude and tilt distributions inferred
under these \ac{FAR} thresholds to the results presented in Figure~\ref{fig:p_bbh_component_spins}.
Primary and secondary spin magnitudes are not required to be distributed identically;
for clarity, we only show primary spin magnitudes
since the primary and secondary spin magnitude distributions are statistically consistent
under each \ac{FAR} threshold.
We also compare the Monte Carlo variance of the log-likelihood estimator across the posterior obtained under all three \ac{FAR} thresholds.
With more stringent \ac{FAR} thresholds, we find more support for spin magnitudes $\chi \lesssim 0.2$.
We also find more support for spin tilts aligned to some degree with the orbital angular momentum.
Based on the relative fraction $Y$ of sources with $\cos \theta > 0$ versus
 $\cos \theta < 0$, with $Y = 1$ indicating isotropy,
we find that the tilt distribution deviates from isotropy and requires $Y > 1$ at the
$\IFARsDefaultComponentSpin[ifar4e0][prefersAlignedTiltsAt]$\%,
$\IFARsDefaultComponentSpin[ifar1e3][prefersAlignedTiltsAt]$\%,
and $\IFARsDefaultComponentSpin[ifar1e5][prefersAlignedTiltsAt]$\%
credible levels under \ac{FAR} thresholds of $0.25\,\mathrm{yr}^{-1}$, $10^{-3}\,\mathrm{yr}^{-1}$, and $10^{-5}\,\mathrm{yr}^{-1}$, respectively.
These inferences coincide with a reduction in the Monte Carlo variance as the \ac{FAR} threshold becomes more stringent;
by analyzing fewer events, we are able to probe narrow spin distributions near the edge of their physical domain
which are otherwise penalized by larger variances when analyzing the full set of \gwtcsixnbbh \ac{BBH} sources.
The inferred \ac{BBH} mass and redshift distributions are statistically consistent with the results in the main body,
albeit statistical uncertainty about the redshift distribution noticeably grows with increasingly stringent detection thresholds.

\begin{figure*}[ht]
	\centering
	    \includegraphics[width=0.6\textwidth]{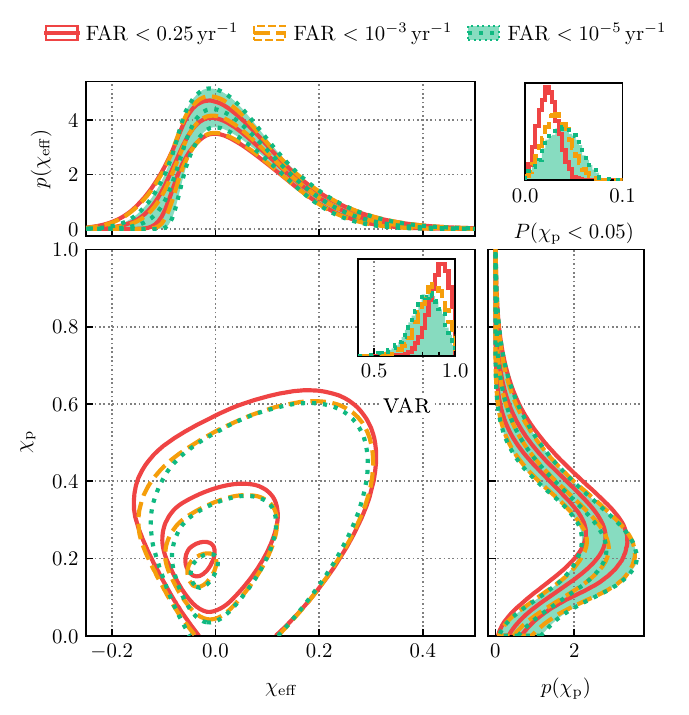}
        \caption{
        The inferred effective spin distributions
        obtained with the \bivskewnorm model when analyzing sources with
        \ac{FAR} $< 0.25\,\mathrm{yr}^{-1}$ (\emph{red}),
        \ac{FAR} $< 10^{-3}\,\mathrm{yr}^{-1}$ (\emph{orange, dashed}),
        and \ac{FAR} $< 10^{-5}\,\mathrm{yr}^{-1}$ (\emph{green, dotted and filled}).
        In the lower left panel, contours enclose the 5\%, 50\%, and 95\% quantiles of the median joint \chieff--\chip distribution.
        The upper left (lower right) plot shows the marginal \chieff (\chip) population distribution.
        The inset in the lower left panel shows the Monte Carlo variance \var{} over each posterior.
        The upper right panel shows the inferred fraction of sources with $\chip < 0.05$.
        }
        \label{fig:ifars-bivskewnorm}
\end{figure*}

In Figure~\ref{fig:ifars-bivskewnorm} we repeat the same comparison with the \bivskewnorm analysis.
With more stringent detection thresholds, we see a noticeable reduction in posterior railing against the Monte Carlo variance threshold.
In turn, we also find slightly greater posterior support for small \chip values;
the fraction of sources with $\chi_p < 0.05$ is inferred to be
$\CIPlusMinus{\IFARsBivSkewNorm[ifar4e0][chipDensityNearZero]}$,
$\CIPlusMinus{\IFARsBivSkewNorm[ifar1e3][chipDensityNearZero]}$,
and $\CIPlusMinus{\IFARsBivSkewNorm[ifar1e5][chipDensityNearZero]}$
under \ac{FAR} thresholds of $0.25\,\mathrm{yr}^{-1}$, $10^{-3}\,\mathrm{yr}^{-1}$, and $10^{-5}\,\mathrm{yr}^{-1}$, respectively.
Similarly, the location of the peak in the \chip distribution moves towards smaller values under more stringent thresholds.
We find the peak at
$\chi_p = \CIPlusMinus{\IFARsBivSkewNorm[ifar4e0][chipPeakLocation]}$,
$\CIPlusMinus{\IFARsBivSkewNorm[ifar1e3][chipPeakLocation]}$,
$\CIPlusMinus{\IFARsBivSkewNorm[ifar1e5][chipPeakLocation]}$
under each \ac{FAR} threshold.
Overall, results obtained with all three detection thresholds are consistent at the 90\% credible level.
Figures~\ref{fig:bivskewnorm_varcut} and~\ref{fig:chip_slices_appendix} (Appendix~\ref{app:variance_bivskewnorm}) show complementary results for this model under different choices of the maximum variance in the log-likelihood estimator.

\subsection{Monte Carlo variance of the log-likelihood estimator}

\label{app:variance}

We test the impact of modeling choices regarding likelihood convergence by comparing different thresholds on the Monte Carlo variance of the log-likelihood estimator (\var): \var~$\leq 1$ (the default used in this work) versus \var~$\leq 4$ (a less stringent criterion).

\subsubsection{Masses, component spins, and redshift}
\label{app:variance_default}

\begin{figure}
    \centering
    \includegraphics[width=1.0\textwidth]{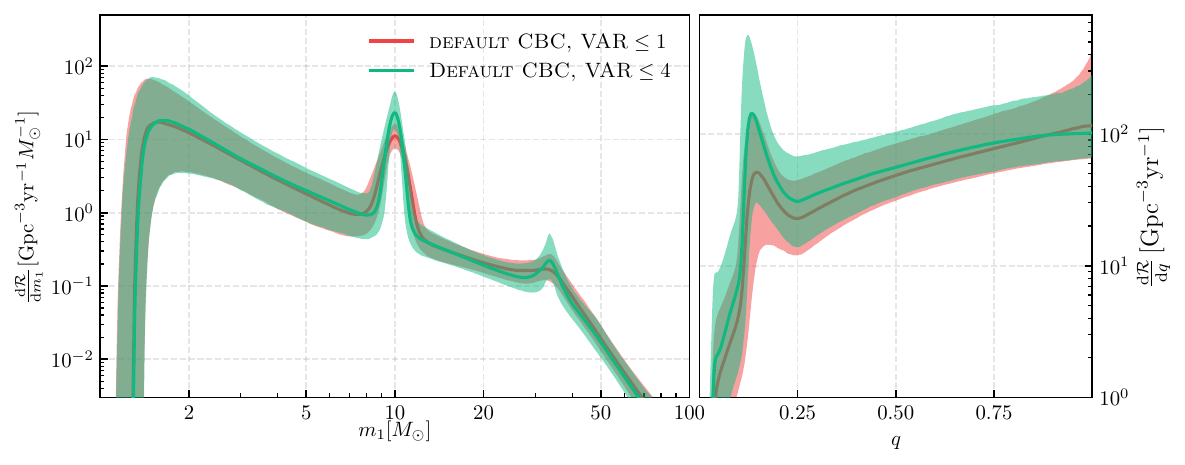}
    \caption{The local primary mass (\emph{left}) and mass ratio (\emph{right}) merger rate densities inferred with the \fullpop model for two choices of Monte Carlo variance thresholds: maximum \var~$\leq 1$ (\emph{red}) and \var~$\leq 4$ (\emph{green}). Allowing for larger variance in the likelihood results in sharper features at ${\sim} 10 M_\odot$ and ${\sim} 33 M_\odot$.}
    \label{fig:cbc_masses_variance}
\end{figure}

\begin{figure}
    \centering
    \includegraphics[width=0.8\textwidth]{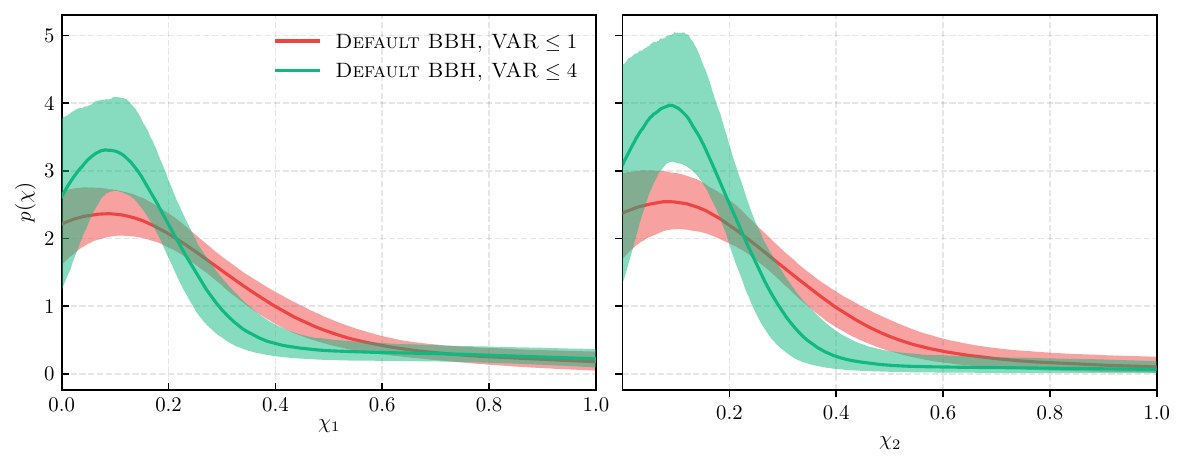}
    \caption{The component spin magnitude distributions inferred with the \defbbh spin magnitude model for two choices of Monte Carlo variance thresholds: maximum \var~$\leq 1$ (\emph{red}) and \var~$\leq 4$ (\emph{green}). Allowing for larger variance in the likelihood leads to more support for smaller spins and a potential peak at $\chi_{1,2}{\sim} 0.1$.}
    \label{fig:def_spin_marginals_variance} 
\end{figure}

\begin{figure}
    \centering
    \includegraphics[width=0.65\textwidth]{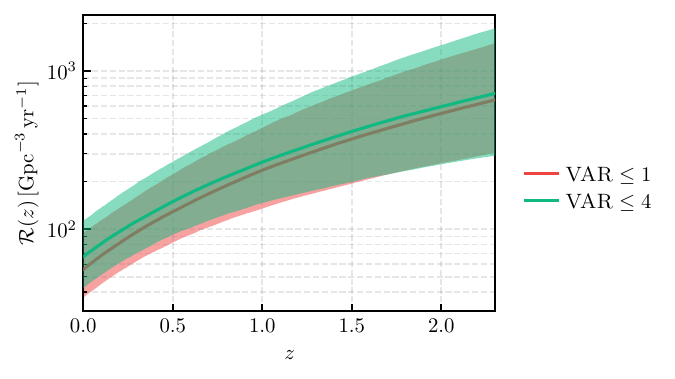}
    	    \caption{The redshift distribution inferred with the \defbbh redshift model for two choices of Monte Carlo variance thresholds: maximum \var~$\leq 1$ (\emph{red}) and \var~$\leq 4$ (\emph{green}). Larger variance threshold does not change the shape of inferred redshift distribution but results increases the differential merger rate. This is driven by the peakier merger rate density in the primary mass distribution for \var~$\leq 4$ threshold.}
    \label{fig:cbc_redshift_variance}
\end{figure}

We first look at the impact of the variance threshold on our default strongly-parametrized models.
Figures~\ref{fig:cbc_masses_variance}, \ref{fig:def_spin_marginals_variance}, and \ref{fig:cbc_redshift_variance} show the inferred distributions of masses, spin magnitudes, and redshift, respectively, under two different variance thresholds.
The more lenient threshold results in narrower mass and spin distributions, leading to a slightly higher overall rate.

\subsubsection{Effective spins}
\label{app:variance_bivskewnorm}

\begin{figure}
    \centering
    \includegraphics[width=\textwidth]{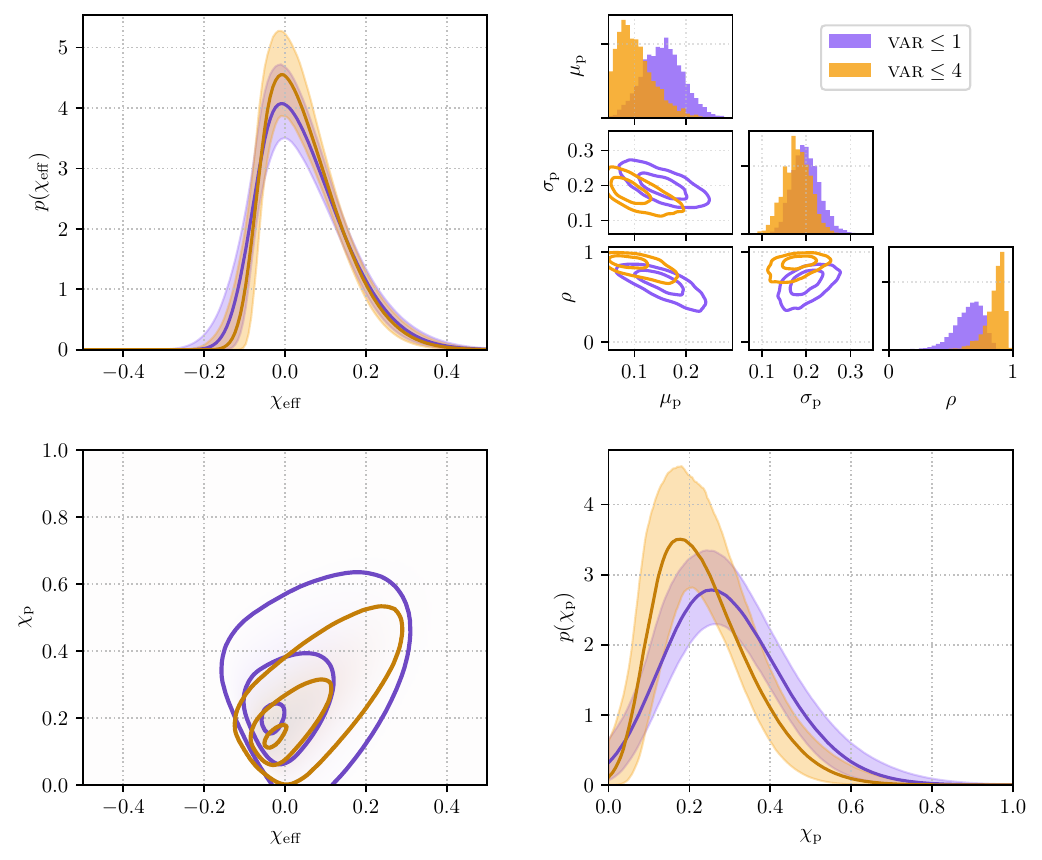}
    \caption{
        Comparison of \bivskewnorm results with two different thresholds on the Monte Carlo variance of the log-likelihood estimator (\textsc{var}): in purple, \var~$\leq 1$ (the default cut used in this work) and in orange, \var~$\leq 4$ (a less stringent cut).
        The upper left and lower right panels show the marginal population distributions for $\chieff$ and $\chip$, respectively, while the lower left panel shows their median joint distribution, with contours indicating the 5\%, 50\%, and 95\% quantiles. 
        The upper right quadrant contains marginal and joint hyper-posteriors on $\mu_{\rm p}$, $\sigma_{\rm p}$, and $\rho$: the three \bivskewnorm hyperparameters most impacted by changing the variance threshold. Here, contours indicate the 50\% and 90\% credible intervals. 
    }
    \label{fig:bivskewnorm_varcut}
\end{figure}

\begin{figure}
    \centering
    \includegraphics[width=\textwidth]{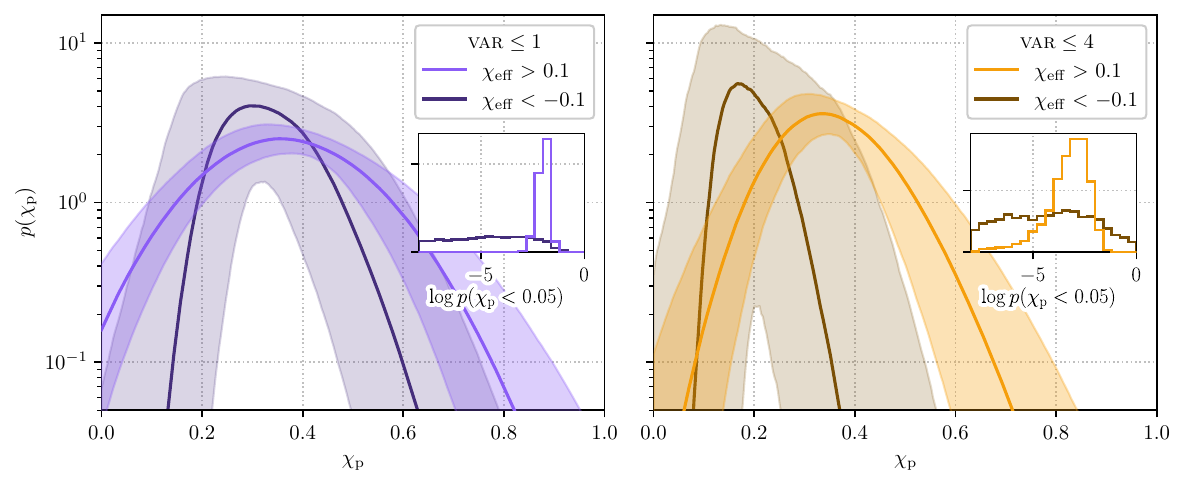}
    \caption{
        Comparison of the marginalized $\chip$ distributions when $\chieff<-0.1$ (\emph{darker shades}) and $\chieff>0.1$ (\emph{lighter shades}) under the \bivskewnorm model with total log-likelihood variance \var~$\leq 1$ (purple, left panel) and \var~$\leq 4$ (\emph{orange, right panel}). 
        The insets show histograms of the probability that $\chip<0.05$ in each $\chieff$ region.  
    }
    \label{fig:chip_slices_appendix}
\end{figure}

Features in the $\chip$ distribution are especially impacted by the choice of variance threshold.
This particular sensitivity is largely a Jacobian effect: uniform and isotropic spin priors are used in single-event parameter estimation \citep{GWTC:Methods}, inducing a $\chip$ prior with zero support at $\chip=0$ and $\chip=1$ \citep[e.g.,][]{2015PhRvD..91b4043S,2021PhRvD.103f4067G,2021PhRvD.103h3022T,2025PhRvD.111j3046I,2026PhRvD.114f4029K,2026arXiv260212859P}.
Strict variance cuts thus strongly limit our ability to infer features in the population at the domain edges of $\chip$, and any conclusions about such features should be understood as occurring in regions of parameter space that existing data may not allow us reliably probe~\citep[see also Appendix~D.3 of][]{2026ApJ..1005L..51A}.

Figure~\ref{fig:bivskewnorm_varcut} compares \bivskewnorm results where we impose that the maximum allowed total variance in the log-likelihood estimator is one and four.
When the maximum variance is four, the $\chip$ distribution narrows and shifts to lower values, and the covariance between $\chieff$ and $\chip$ increases. 
For both variance thresholds, we observe a correlation between the hyperparameters $\mu_{\rm p}$ and $\sigma_{\rm p}$: the data prefer a $\chip$ distribution which is either narrower and located at higher values or wider and located at lower values, both of which produce bulk support at $\chip{\sim} 0.2$--$0.4$.
With the larger variance threshold, the joint $\mu_{\rm p}$--$\sigma_{\rm p}$ posterior shifts towards greater support for a narrower $\chip$ distribution centered at lower values.
Further, the $\rho$ posterior (covariance between $\chieff$ and $\chip$) shifts to higher values, corresponding to a narrowing along the axis of correlation.
Combined, these features point towards the impact of both the $\chip$ Jacobian and general preference against narrow distributions in the \var~$\leq 1$ results, consistent with our expectation that a more stringent variance cut yields a broader inferred distribution \citep{2023MNRAS.526.3495T}.

Figure~\ref{fig:bbh_effective_spins} in the main text highlights how both the \bivskewnorm model and \pixelpop[\chieff][\chip] find a diagonal ``cliff'' in the median joint $\chieff$-$\chip$ distribution, corresponding to a relative dearth of \acp{BBH} with both negative $\chieff$ and near-zero $\chip$.
Physically, these are systems with spins that are nearly antiparallel with the orbital angular momentum.
In the left-hand panel of Figure~\ref{fig:chip_slices_appendix}, we complement Figure~\ref{fig:bbh_effective_spins} by showing the marginal $\chip$ distributions when $\chieff<-0.1$ (left of the cliff) and $\chieff >0.1$ (symmetric interval to the right of the cliff) under the \bivskewnorm model, allowing us to better visualize measurement uncertainty.
In the positive $\chieff$ region, the $\chip$ distribution is broader, with support for $\chip=0$ (inset) and extending up to $\chip{\sim} 0.9$.
When $\chieff$ is negative, the $\chip$ distribution is narrower, clustered at $\chip{\sim} 0.3$, without support for $\chip=0$ or $\chip\gtrsim 0.8$.
The right-hand panel of Figure~\ref{fig:chip_slices_appendix} shows the same result with \var~$\leq 4$.
Under the more relaxed threshold, both the distributions of $\chip$ to the right and left of the cliff now have support for $\chip\approx0$.
On the other hand, the difference in the distributions at large $\chip$ persists regardless of the variance threshold: \acp{BBH} with positive $\chieff$ are more likely to have large $\chip$ than \acp{BBH} with negative $\chieff$.

Figure~\ref{fig:ifars-bivskewnorm} and the surrounding discussion in Appendix~\ref{app:ifars} provide a complementary exploration of how the inferred $\chip$ distribution is sensitive to the in-/exclusion of marginal events.
The fact that a stricter FAR threshold leads to a narrower $\chip$ distribution suggests that this may be a real feature in the data, rather than a spurious result driven by high likelihood variance.

\subsection{Asymmetry in the \chieff distribution}
\label{app:chieff asymmetry}

\begin{figure}
    \centering
    \includegraphics[width=\textwidth]{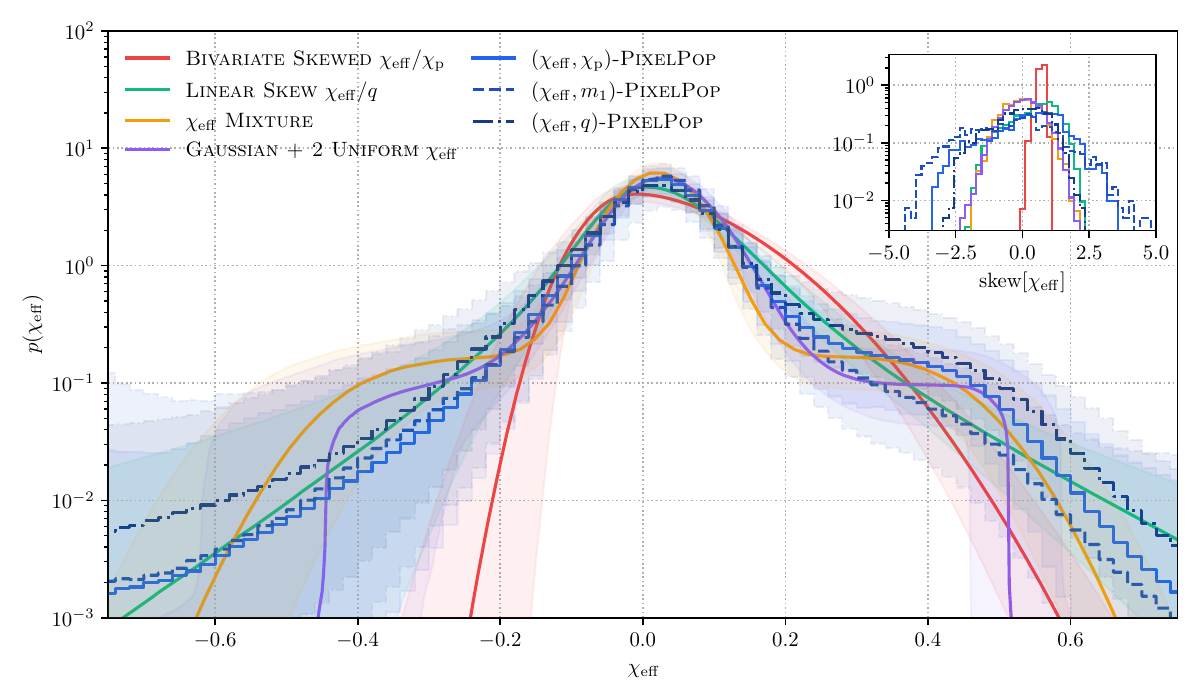}
    \caption{
        Marginal $\chieff$ population distributions (\emph{main figure}) and skew (\emph{inset}; Equation \ref{eqn:skew}) inferred with the \bivskewnorm (\emph{red}), \linskew (\emph{green}), \chieffmixture (\emph{orange}), \gtwou (\emph{purple}), and \pixelpop (\emph{blue}) models.
    }
    \label{fig:chieff_model_comparison}
\end{figure}

Figure \ref{fig:chieff_model_comparison} compares the marginal $\chieff$ distribution and its skew inferred with various strongly- and weakly-parametrized models which consider correlations with $\chip$, $q$, or $m_1$.
Directly inferring skew with the \bivskewnorm model (Appendix~\ref{app:bivskewnorm}) yields the strongest evidence for positive skew, finding that the marginal $\chieff$ distribution is positively skewed with $>99.9\%$ confidence. 
This evidence decreases under the \linskew model (Appendix~\ref{app:linskew}), where we find that the distribution is asymmetric at the \linskewAppendix[confidencePositiveSkew][linskew_q]\% credible level. 
The remaining models find a preferentially symmetric marginal $\chieff$ distribution.
For instance, \pixelpop[\chieff][\chip] finds positive skew at \linskewAppendix[confidencePositiveSkew][pixelpop_chieff_chip]\% confidence, and \pixelpop[\chieff][q] at \linskewAppendix[confidencePositiveSkew][pixelpop_chieff_q]\%.
None of our models include correlations between all four of $\chieff$, $\chip$, $q$, and $m_1$.
Not including all correlations can lead to incomplete conclusions, although at present doing so remains computationally infeasible\citep[though c.f.][]{2026arXiv261218144H}.
Additionally, the skew is sensitive to tails of the $\chieff$ distribution, a data-poor region of parameter space that can be substantially influenced by modeling choices~\citep{2026arXiv261218010M}. 
The negative $\chieff$ tail is particularly data-poor, reflected in the fact that all models find more precise constraints in the positive side of the $\chieff$ distribution than the negative. 
Therefore, whether the marginal $\chieff$ is distribution skewed or is not skewed remains inconclusive.

Additionally, previous studies on \gwtcfive have found hints of asymmetry in the \textit{mass-dependent} \chieff distribution, suggesting that regions \textsc{B} and \textsc{D} (Figure \ref{fig:mass modulations}) may have more support in the distribution at positive \chieff than negative \chieff \citep{2026arXiv260612205A, 2026ApJ..1011L..53F}.
Despite the fact that the \chieff posterior median plotted in Figure~\ref{fig:mass modulations} appears somewhat asymmetric in those regions, we find that the fraction of \acp{BBH} with negative \chieff is consistent with $1/2$ at the $90\%$ level in both regions \textsc{B} and \textsc{D}.
We note, though, that asymmetries in the shape of the distribution can still produce equal fractions of positive versus negative \chieff systems, for example if the positive side has a peak whereas the negative side exhibits an extended, narrow tail.
The fraction of negative \chieff \acp{BBH} is lower for regions \textsc{A} and \textsc{C}, which indicates a preference for spins aligned with the orbital angular momentum.
Some models, such as the \chieffmixture model used in \gwtcfive (Appendix~\ref{app:chieffchipmixture}), also find that the \chieff distribution is positively skewed in regions \textsc{A} and \textsc{C}, with more support to the right of the peak than to its left.
However, \pixelpop and \gtwou (Appendix~\ref{app:gtwou}) only find this asymmetry in the mass-marginalized \chieff distribution and not in any of the mass regions alone.
All models considered find the first percentile of the \chieff distribution to be negative at greater than $95\%$ credibility for all regions.
In these ways, regions \textsc{A} and \textsc{C} are consistent with the characteristics of the mass-marginalized \chieff distribution reported in earlier catalogs \citep{2023PhRvX..13a1048A, 2026ApJ..1005L..51A, 2026arXiv260527226T}.
\subsection{Consistency checks for mass-dependent \chieff distributions}
\label{app:chieffchipmixture}

Next, we assess the robustness of the mass-dependent transitions in the effective spin distribution (Figure~\ref{fig:mixture fraction}) to model variation.
We consider two models in addition to \gtwou, all three of which use a hybrid of strongly-parametrized and weakly-parametrized components to characterize the mixing fraction between various effective spin subpopulations.
The regions they find are compared in Table~\ref{tab:massregions} and Figure~\ref{fig:mass_dep_mix}, with details given below.

\subsubsection{\chieffmixture models}

The \chieffmixture model describes the \chieff distribution at fixed $m_1$ as a mixture of a Gaussian truncated between $[-1,\, 1]$ and a uniform component \citep{2026NatAs..10.1049A, 2026ApJ..1011L..53F}. 
\begin{equation}
	\pi(\chieff\mid m_1,\Lambda)=
	\zeta(m_1)\,\mathcal{U}(\chieff\mid \chi_{\min},\chi_{\max})
	+\bigl(1-\zeta(m_1)\bigr)\,\mathcal{N}_{[-1, 1]}(\chieff\mid \mu,\sigma).
\end{equation}
Here, $\mu$ and $\sigma$ describe the Gaussian component, while $\chi_{\min}$ and $\chi_{\max}$ define the support of the uniform component. 
The mass dependence is encoded in the mixture fraction $\zeta(m_1)$, which is described with a weakly-parametrized model as
\begin{equation}
	\zeta(m_1)=S\!\bigl(\Psi(\ln m_1)\bigr),
\end{equation}
where $S(x)=(1+e^{-x})^{-1}$ ensures $0\leq\zeta(m_1)\leq1$. The latent function $\Psi$ is drawn from a Gaussian process,
\begin{equation}
	\Psi(\ln m_1){\sim} \mathcal{GP}\bigl(0,k(x,x';a_\zeta,\ell_\zeta)\bigr),
\end{equation}
with squared-exponential kernel $k$. The hyperparameters $a_\zeta$ and $\ell_\zeta$ control the amplitude and correlation length of the process, respectively.
The Gaussian process is evaluated on a grid uniform in $\ln m_1$, and $\zeta(m_1)$ is obtained via interpolation between grid points.

\subsubsection{\chieffchipmixture model}

Introduced in \citet{2026PhRvL.137b1404P}, the \chieffchipmixture model probes the existence and morphology of a hierarchical-like subpopulation in the joint \chieff--\chip space.
By incorporating a precessing degree of freedom, \chieffchipmixture can corroborate the findings of \chieff-only models in the bivariate effective spin space and provide a higher-dimensional view of population spin structure.
\chieffchipmixture describes the \chieff--\chip distribution as a mass-dependent mixture of two components: a multivariate Gaussian and an ellipse-boundary, the latter of which is capable of fitting the theoretical expectation for hierarchical mergers~\citep{2024ApJ...966L..16P,2026PhRvL.137b1404P}.
The mixing fraction between the components is modeled as a cubic spline function of primary mass with 12 nodes equally log-spaced between $3\,\Msun$ and $300\,\Msun$; the number and placement of nodes has minimal impact on the inferred mixing fraction.
Latent spline node values are drawn from standard normals.
The interpolated mixing fraction is constrained to the unit interval via the normal CDF.

\subsubsection{Comparison}

\begin{table}
    \centering
\begin{tabular}{l c c c}
\hline
\hline
    Transition & \chieffmixture & \chieffchipmixture & \gtwou\\
\hline
A $\leftrightarrow$ B & $\CIPlusMinus{\MassRegionsChieffMixture[ChieffMixture][regionA][upperbound]}\,\Msun$ &
    $\CIPlusMinus{\MassRegionsChieffChipMixture[ChieffChipMixture][regionA][upperbound]}\,\Msun$ &
    $\CIPlusMinus{\MassRegions[GtwoU][regionA][upperbound]}\,\Msun$ \\
B $\leftrightarrow$ C & $\CIPlusMinus{\MassRegionsChieffMixture[ChieffMixture][regionB][upperbound]}\,\Msun$ &
    $\CIPlusMinus{\MassRegionsChieffChipMixture[ChieffChipMixture][regionB][upperbound]}\,\Msun$ & 
    $\CIPlusMinus{\MassRegions[GtwoU][regionB][upperbound]}\,\Msun$ \\
C $\leftrightarrow$ D & $\CIPlusMinus{\MassRegionsChieffMixture[ChieffMixture][regionC][upperbound]}\,\Msun$ &
    $\CIPlusMinus{\MassRegionsChieffChipMixture[ChieffChipMixture][regionC][upperbound]}\,\Msun$ &
    $\CIPlusMinus{\MassRegions[GtwoU][regionC][upperbound]}\,\Msun$ \\
\noalign{\vskip 2pt}
\hline
\end{tabular}

    \caption{
    Mass regions found with all three mixture fraction models: \chieffmixture, \chieffchipmixture, and \gtwou.
    As described in the main text the transition between regions are defined as to where the mixture fraction pass above or below 10\%.
    }
    \label{tab:massregions}
\end{table}

\begin{figure}[t!]
	\centering
	\includegraphics[width=1.0\linewidth]{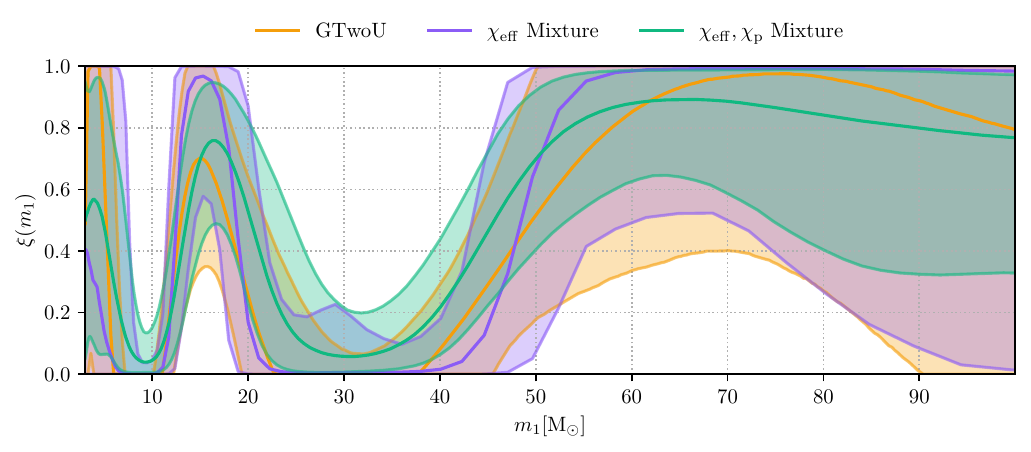}
	\caption{Mass-dependent mixture fraction $\xi(m_1)$ between the Gaussian and uniform \chieff components as a function of primary \ac{BH} mass obtained with the \chieffmixture{} (\emph{purple}), \gtwou (\emph{yellow}), and \chieffchipmixture{} (\emph{green}) models.
    The solid lines show the posterior median and the shaded band the corresponding 90\% credible interval. 
    Here $\xi$ denotes the fraction of systems in the uniform component. 
    }
	\label{fig:mass_dep_mix}
\end{figure}

The regions found by \gtwou are consistent with those from both \chieff and \chieffchipmixture; a comparison between the regions found by all three models is shown in Table~\ref{tab:massregions}.
Looking further at the resulting mixture fractions in Figure~\ref{fig:mass_dep_mix}, we see that the models all resolve similar structure as well. 
They find a sharp peak between ${\sim} 12$--$20\,\Msun$, where the uniform component dominates then returns to the Gaussian component, followed by the expected rise at ${\sim} 45 \,\Msun$ where we may expect the onset of hierarchical mergers.
While the features are similar, we do see a model-driven difference in the smoothing of the mixture fraction.
Both \chieffchipmixture and \gtwou model $\xi(m_{1})$ with a spline whereas \chieffmixture uses a Gaussian process which can be more flexible and reveal finer structure as opposed to the former.
Notably, this smoothing from the spline models does not appear to significantly alter the results.

\subsubsection{Robustness against specific events and waveform models}
\label{app:gtwou robustness}

Because of the spike-and-slab prior on the mixing fractions, we can use the \gtwou model to test whether structure beyond the Gaussian bulk is required at a given mass range.
Following Equation~(S3) in~\citet{2026arXiv260612205A}, we quantify the evidence in favor of the positive and negative uniform components in regions \textsc{B} and \textsc{D}, which overlap with these mass ranges. 
Table~\ref{tab:gtwou_bayes_factors} shows the highest log Bayes factors in favor of each uniform component within each mass region. 
For the fiducial analysis of Section~\ref{sec:correlations} (row 1), the positive uniform is strongly favored, with $\log_{10} \mathcal{B} = \GTwoUBayesFactors[Fiducial][RegionB][PositiveUniform][logTenB] \pm \GTwoUBayesFactors[Fiducial][RegionB][PositiveUniform][logTenError]$ and $\log_{10} \mathcal{B} = \GTwoUBayesFactors[Fiducial][RegionD][PositiveUniform][logTenB] \pm \GTwoUBayesFactors[Fiducial][RegionD][PositiveUniform][logTenError]$ in regions \textsc{B} and \textsc{D}, respectively.
The evidence for the negative uniform is considerably weaker, with $\log_{10} \mathcal{B} = \GTwoUBayesFactors[Fiducial][RegionB][NegativeUniform][logTenB] \pm \GTwoUBayesFactors[Fiducial][RegionB][NegativeUniform][logTenError]$ (\regB) and $\log_{10} \mathcal{B} = \GTwoUBayesFactors[Fiducial][RegionD][NegativeUniform][logTenB] \pm \GTwoUBayesFactors[Fiducial][RegionD][NegativeUniform][logTenError]$ (\regD), indicating at most mild evidence for a negative-\chieff component in \regB and weak evidence in \regD.
Compared with~\citet{2026arXiv260612205A}, we find that support for the negative component is stronger at lower masses (\regB) and weaker at higher masses (\regD).

\begin{table}
  \centering
  \caption{Maximum log Bayes factors in favor of the presence of the positive and negative uniform components within regions \textsc{B} and
  \textsc{D}. We calculate the uncertainties due to finite sampling following Appendix~B in~\citet{2026arXiv260612205A}. }
  \label{tab:gtwou_bayes_factors}
  \begin{tabular}{lcccc}
  \hline \hline
   & \multicolumn{2}{c}{\RegB} & \multicolumn{2}{c}{\RegD} \\
   Analysis & $\log_{10} \mathcal{B}_{\rm U^+}$ & $\log_{10} \mathcal{B}_{\rm U^-}$ & $\log_{10} \mathcal{B}_{\rm U^+}$ & $\log_{10} \mathcal{B}_{\rm U^-}$ \\
  \hline
  Fiducial \gtwou & $\GTwoUBayesFactors[Fiducial][RegionB][PositiveUniform][logTenB] \pm \GTwoUBayesFactors[Fiducial][RegionB][PositiveUniform][logTenError]$ & $\GTwoUBayesFactors[Fiducial][RegionB][NegativeUniform][logTenB] \pm \GTwoUBayesFactors[Fiducial][RegionB][NegativeUniform][logTenError]$ & $\GTwoUBayesFactors[Fiducial][RegionD][PositiveUniform][logTenB] \pm \GTwoUBayesFactors[Fiducial][RegionD][PositiveUniform][logTenError]$ & $\GTwoUBayesFactors[Fiducial][RegionD][NegativeUniform][logTenB] \pm \GTwoUBayesFactors[Fiducial][RegionD][NegativeUniform][logTenError]$ \\
  XPHM-SpinTaylor & $\GTwoUBayesFactors[SpinTaylor][RegionB][PositiveUniform][logTenB] \pm \GTwoUBayesFactors[SpinTaylor][RegionB][PositiveUniform][logTenError]$ & $\GTwoUBayesFactors[SpinTaylor][RegionB][NegativeUniform][logTenB] \pm \GTwoUBayesFactors[SpinTaylor][RegionB][NegativeUniform][logTenError]$ & $\GTwoUBayesFactors[SpinTaylor][RegionD][PositiveUniform][logTenB] \pm \GTwoUBayesFactors[SpinTaylor][RegionD][PositiveUniform][logTenError]$ & $\GTwoUBayesFactors[SpinTaylor][RegionD][NegativeUniform][logTenB] \pm \GTwoUBayesFactors[SpinTaylor][RegionD][NegativeUniform][logTenError]$ \\
  No GW241110 & $\GTwoUBayesFactors[NoGW241110][RegionB][PositiveUniform][logTenB] \pm \GTwoUBayesFactors[NoGW241110][RegionB][PositiveUniform][logTenError]$ & $\GTwoUBayesFactors[NoGW241110][RegionB][NegativeUniform][logTenB] \pm \GTwoUBayesFactors[NoGW241110][RegionB][NegativeUniform][logTenError]$ & $\GTwoUBayesFactors[NoGW241110][RegionD][PositiveUniform][logTenB] \pm \GTwoUBayesFactors[NoGW241110][RegionD][PositiveUniform][logTenError]$ & $\GTwoUBayesFactors[NoGW241110][RegionD][NegativeUniform][logTenB] \pm \GTwoUBayesFactors[NoGW241110][RegionD][NegativeUniform][logTenError]$ \\
  \hline
  \end{tabular}
\end{table}

We also repeat our analysis using posterior samples generated with the \textsc{IMRPhenomXPHM-SpinTaylor} waveform instead of \textsc{SEOBNRv5PHM} whenever \textsc{NRSur7dq4} samples are unavailable, following the waveform preferences of~\citet{2026arXiv260612205A} and several other \gwtcfive analyses~\citep{2026arXiv260527226T}.
We find that the maximum log Bayes factor in favor of the negative uniform in \regB decreases to $\log_{10} \mathcal{B} = \GTwoUBayesFactors[SpinTaylor][RegionB][NegativeUniform][logTenB] \pm \GTwoUBayesFactors[SpinTaylor][RegionB][NegativeUniform][logTenError]$ (row 2).
This decrease suggests that the stronger support for the negative uniform in \regB relative to~\citet{2026arXiv260612205A} partly depends on the waveform model used for the individual-event \PE samples. 

We also run the fiducial analysis without GW241110, the event most strongly associated with the negative uniform. 
The maximum log Bayes factor in \regB decreases to $\log_{10} \mathcal{B} = \GTwoUBayesFactors[NoGW241110][RegionB][NegativeUniform][logTenB] \pm \GTwoUBayesFactors[NoGW241110][RegionB][NegativeUniform][logTenError]$ (row 3).
Therefore, most of the support for a negative-\chieff component in \regB comes from a single event, as with GW191109\_010717 at $m_1 \in [47,65]\,\Msun$ in~\citet{2026arXiv260612205A}.

In \regD, the evidence for the negative uniform remains weak across all three analyses.
We therefore find no robust evidence for a negative-\chieff component beyond the Gaussian bulk, although the data do not exclude one either.
In contrast, the positive uniform remains strongly favored in both regions across all three analyses.
Future catalogs with more detections are needed to determine the degree to which anti-aligned binaries contribute to the population beyond the Gaussian bulk.

\subsection{Redshift evolution of the mass distribution with \pixelpop}
\label{app:masszslices}

\begin{figure}[t!]
	\centering
	\includegraphics[width=1.05\linewidth]{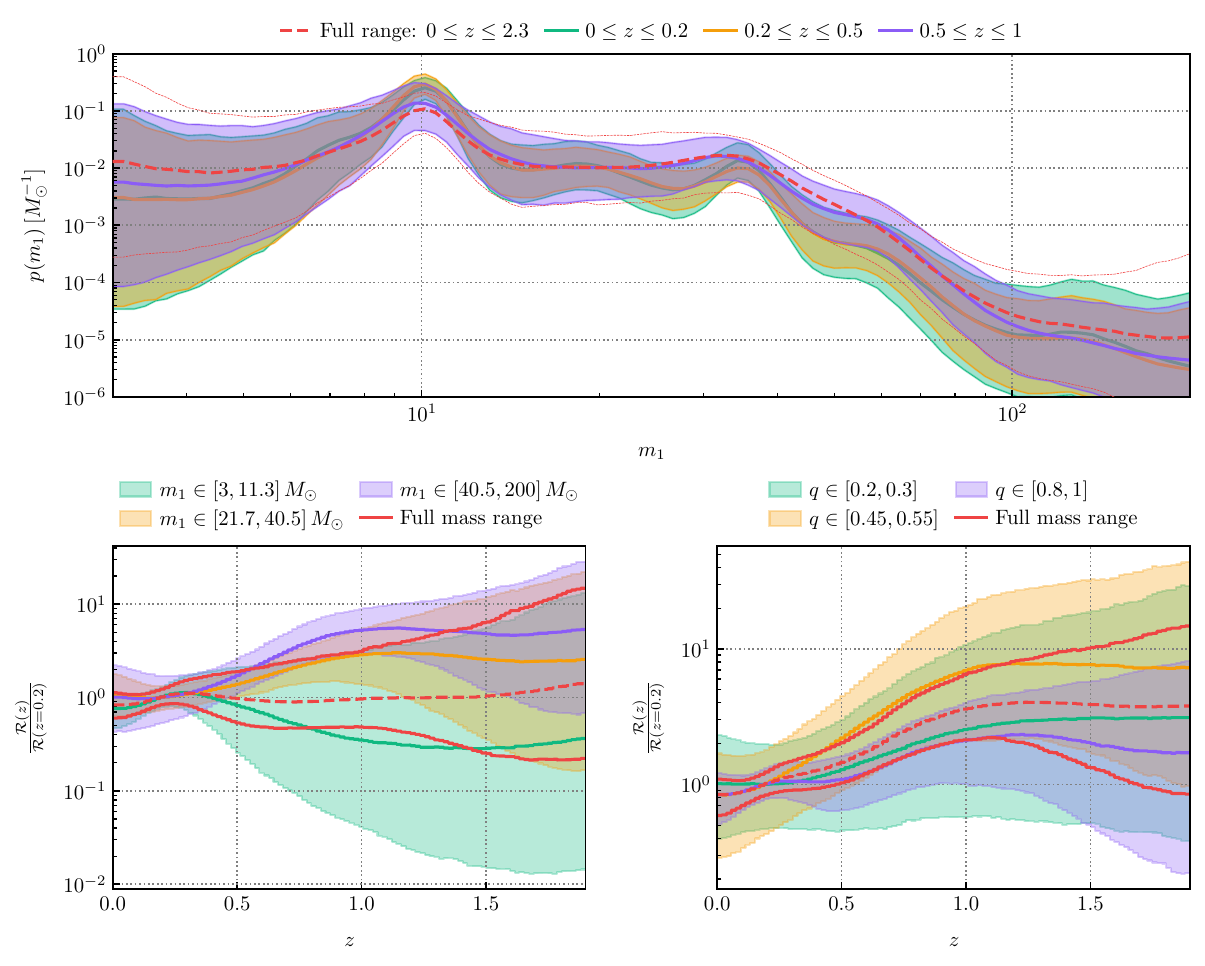}
	\caption{\emph{Top:} Primary mass distribution for different bins in redshift as inferred by \pixelpop[m_1][z]. 
    \emph{Bottom left:} Redshift distribution evaluated for different slices in primary mass, with heights adjusted so that each distribution has the same differential rate at $z=0.2$.
    \emph{Bottom right:} Same as the bottom left panel, but now evaluated for different slices in mass ratio using \pixelpop[q][z].
    }
	\label{fig:redshift evolution}
\end{figure}

Figure~\ref{fig:redshift evolution} depicts the primary mass distribution for different redshift bins, as well as the redshift distribution at different bins in primary mass and mass ratio. 
The mass distribution is consistent across different redshift bins under \pixelpop[m_1][z].
We therefore conclude that there is no statistically significant redshift evolution of the mass distribution with this model. 
Similarly, there is no statistically significant change in the redshift evolution as a function of primary mass or mass ratio.
However, more targeted, strongly-parametrized models may still be able to identify an evolving mass or mass ratio distribution, as we find with the \spinsubpop and \copcorr models (Figure~\ref{fig:qzchi}).

\section{Comparison with \gwtcfive}
\label{app:gwtc5 comparison}
Here, we present a self-consistent comparison between our \gwtcfive and \gwtcsix results for our fiducial strongly-parametrized models.
As the expanded dataset has required updates to our fiducial models, we attempt a like-for-like comparison by applying our new models, updated waveform priorities, and \FARthreshold to \gwtcfive.
We also occasionally apply the \gwtcfive models to \gwtcsix.
Differing results between the two catalogs can then be categorized by whether they were primarily sourced by additional data or model changes.
Data-driven differences are:
\begin{enumerate}
    \item a reduction in uncertainty in the distributions of $q$, $\chi_i$, $\chieff$, and $\chip$,
    \item an increased preference for an asymmetric \chieff distribution,
    \item a noticeably reduced uncertainty in the mass-dependent mixture fraction between events in a broad versus narrow \chieff distribution, which enables the clearly-defined regions described in Section~\ref{sec:mass modulations},
    \item a slightly reduced (but still statistically consistent) slope of the \ac{BBH} merger redshift evolution, and
    \item the exclusion of isotropic spin tilts, based off the spin tilt distribution alone.
\end{enumerate}
Model-driven differences include a lower \ac{BNS} rate, which drives an overall CBC rate reduction.
Differences in our inferred spin-magnitude distribution are driven both by additional data and changes in our models.
We elaborate on all of these changes below.

\subsection{\ac{CBC} mass distribution}

\begin{figure}
    \centering
    \includegraphics[width=\textwidth]{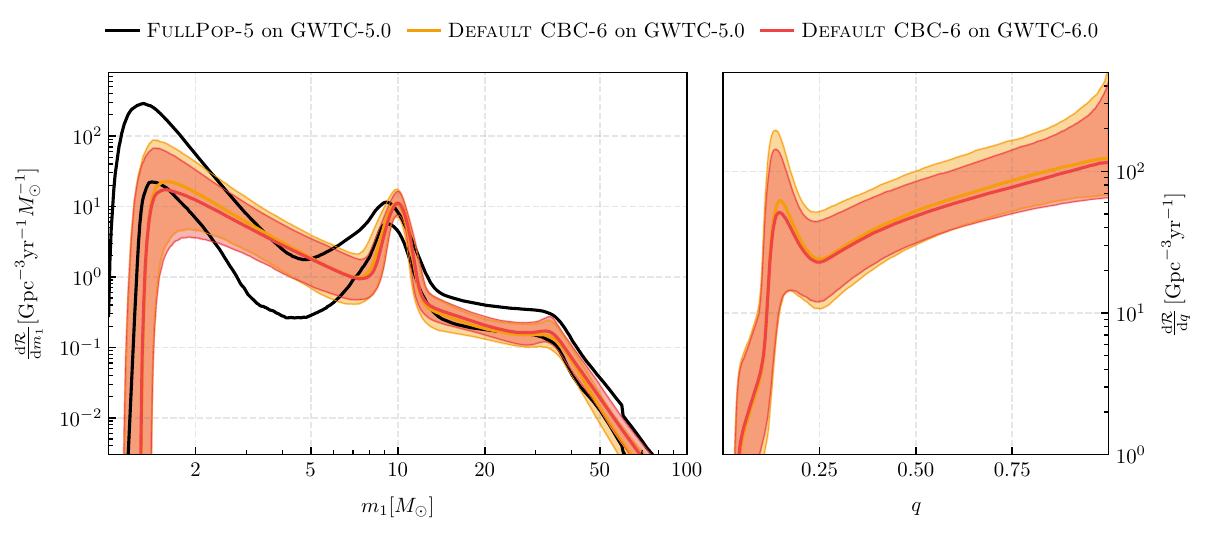}
    \caption{
        The local inferred differential merger rate as a function of primary mass (\emph{left}) and mass ratio (\emph{right}) for three analysis configurations.
        In black, we reproduce the results from~\citet{2026arXiv260527226T} (\fullpopfive),
        in red, we show the results from the main body of this work,
        and in yellow we show results obtained when using our updated \fullpop model on the \gwtcfive data.
        \fullpopfive does not explicitly model the mass ratio distribution so is excluded from the right panel.
    }
    \label{fig:gwtc5:mass}
\end{figure}

The primary disagreement between the weakly- and strongly-parametrized models in~\citet{2026arXiv260527226T} (their Figure 13) was the inferred differential merger rate below ${\sim} 14 \,\Msun$.
In Figure~\ref{fig:gwtc5:mass}, we show the inferred differential merger rate as a function of primary mass (left) and mass ratio (right) when considering the \gwtcfive and \gwtcsix data analyzed using the \fullpop and \fullpopfive models.
The inferred merger rates when using the same model show excellent agreement,
but the \fullpopfive model gives a much higher estimate of the merger rate in the \ac{BNS} region.
We therefore conclude that the discrepancies seen between \fullpopfive and \pixelpop in~\citet{2026arXiv260527226T} were driven by modeling choices rather than features in the data.
The inferred merger rate in the \ac{BNS} region when analyzing \gwtcsix with \fullpop is slightly lower than when analyzing \gwtcfive with the same model, consistent with the lack of new \ac{BNS} detections in \ac{O4c}.
Further, we find that the feature at \ThirtyFiveMsun{} is more pronounced when we reanalyze the \gwtcfive data compared with the result from~\citet{2026arXiv260527226T}, which is likely due to the updated waveform priorities reducing the Monte Carlo variance.

\subsection{\ac{BH} spin distribution}

\begin{figure}
    \centering
    \includegraphics[width=\textwidth]{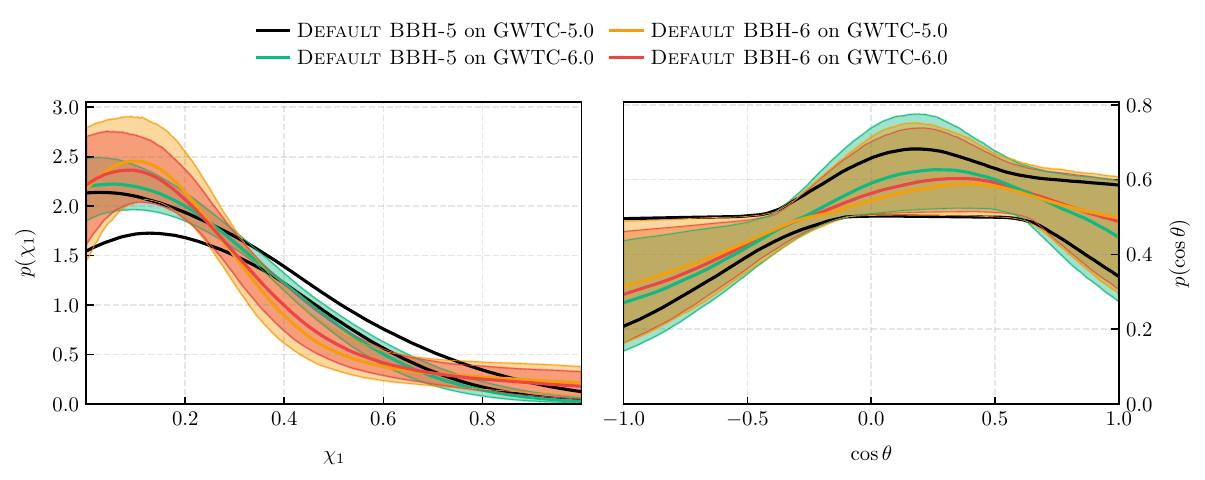}
    \includegraphics[width=\textwidth]{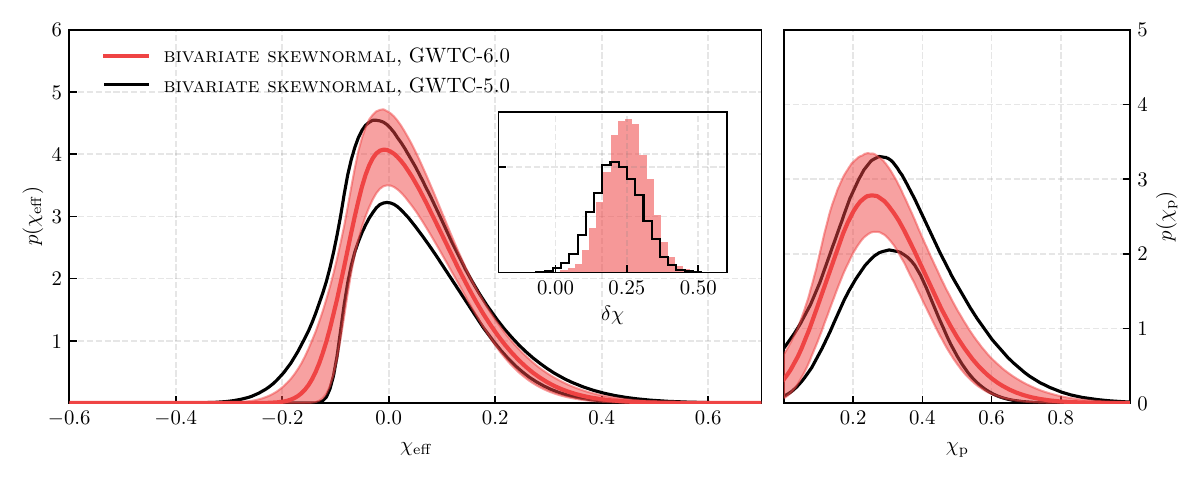}
    \caption{
        The inferred spin distribution using a range of models and both the \gwtcfive and \gwtcsix datasets.
        In the top and bottom panels we show results obtained when modelling the individual component spins and effective spins respectively.
        We use the \defbbhfive and \defbbh models to analyze both the \gwtcfive and \gwtcsix data. The inset in the bottom panel shows that the asymmetry about zero, $\delta \chi = p(\chi_{\rm eff} > 0) - p(\chi_{\rm eff} < 0)$. Our \gwtcsix analysis also finds this to be positive, consistent with \gwtcfive, indicating a preference for aligned binaries}
    \label{fig:gwtc5:spin}
\end{figure}

In Figure~\ref{fig:gwtc5:spin}, we show the inferred spin distribution using a range of models and both the \gwtcfive and \gwtcsix datasets for both the component spin and effective spin parametrizations.
For the spin magnitude distributions (top left panel), the main differences are once again driven by our change of model.
The addition of the second component in the spin magnitude allows the low-spin component to be more narrow while maintaining some support for $\chi_{1} \gtrsim 0.5$ (left panel), as was also found with the B-spline model in \gwtcfour~\citep{2026ApJ..1005L..51A}.
We note that the \defbbh model shows less difference between the two datasets than the \defbbhfive, indicating that the updated model is a more robust estimate.
In the top right panel, we can see the increased significance of the rejection of perfectly isotropic spin tilt distributions.
This change is likely data- rather than model-driven, as \defbbhfive and \defbbh employ the same spin tilt model, and the \defbbh model returns a distribution consistent with isotropy when applied to \gwtcfive.

For the effective spins, we consider the \bivskewnorm model for \gwtcfive (black) and \gwtcsix (red).
The inset shows the difference in the posterior probability for $\chieff>0$ and $\chieff<0$, a measure of the distribution's asymmetry.
The inferred distributions are consistent with each other, with slightly narrower uncertainty and a stronger preference for small \chip with \gwtcsix.

\subsection{\ac{BBH} redshift distribution}

\begin{figure}
    \centering
    \includegraphics[width=0.7\textwidth]{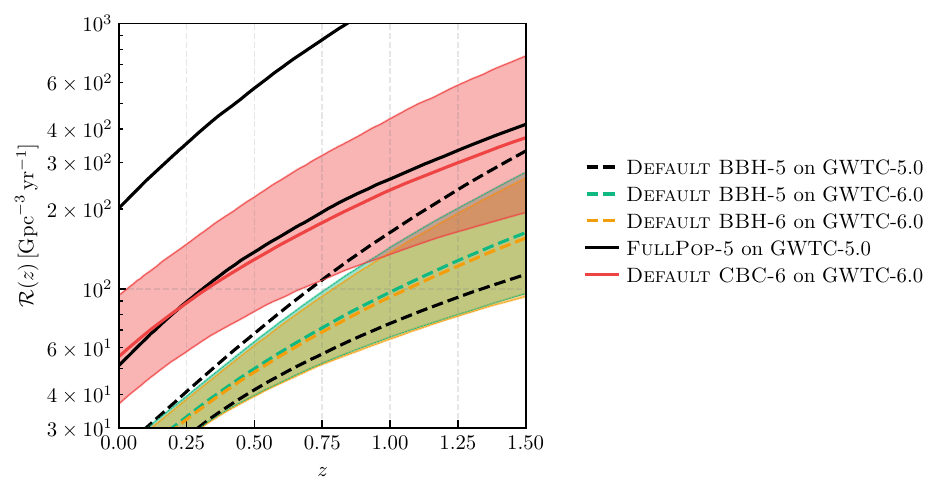}
    \caption{
        The inferred merger rate density for five analysis configurations.
        In black, we show results from using models from~\citet{2026arXiv260527226T} for \ac{BBH} only (\emph{dashed}) and all \ac{CBC} (\emph{solid}),
        in red, we show the results from analyzing the full \gwtcsix \ac{CBC} population using \fullpop,
        and in yellow and green, we show result obtained using the \ac{BBH} models from this work and~\citet{2026arXiv260527226T} on the \gwtcsix data.
    }
    \label{fig:gwtc5:redshift}
\end{figure}

In Figure~\ref{fig:gwtc5:redshift}, we show the inferred merger rate density for \acp{BBH} and all \acp{CBC} under several models.
The merger rate evolution for \acp{BBH} in \gwtcsix is consistent with (but slightly less steep than) \gwtcfive for both models considered ($\kappa = \CIPlusMinus{\KappaGWTCFive[o4c]}$ vs. $\CIPlusMinus{\KappaGWTCFive[o4con4b]}$).
The corresponding reduction in measurement uncertainty is close to the expected $\sqrt{N}$ scaling from the number of events ($\sqrt{236 / 297} \approx 0.89$): the standard deviation of $\ln {\cal R}$ at $z=0.2$ reduces by a factor of $\RateUncertainties[BBHz02][o4c_on_o4b_alt]$ with the inclusion of new data.
For all \acp{CBC}, the difference in the inferred rate between \fullpopfive and \fullpop is driven by the larger estimate of the \ac{BNS} rate with the former (Figure~\ref{fig:gwtc5:mass}).

\subsection{BBH Correlations}

\begin{figure}
    \centering
    \includegraphics[width=\textwidth]{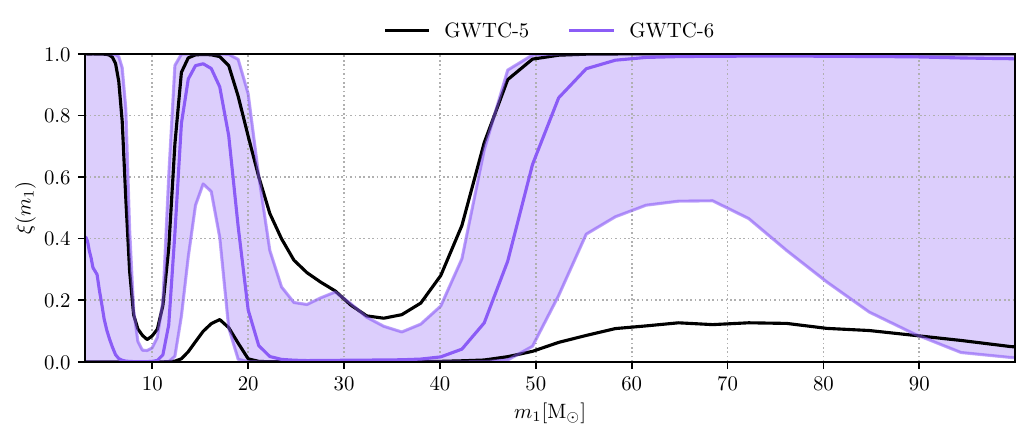}
    \caption{
        The inferred mass-dependent mixture fraction $\xi(m_1)$ between the Gaussian and uniform \chieff components as a function of primary \ac{BH} mass obtained when analyzing \gwtcfive (black) and \gwtcsix (purple).
    }
    \label{fig:gwtc5:massspin}
\end{figure}

We show the results from the \chieffmixture model on both the \gwtcfive and \gwtcsix datasets in Figure~\ref{fig:gwtc5:massspin}.
This model probes correlations between \chieff and $m_1$ through the mixing fraction $\xi$ (Appendix~\ref{app:chieffchipmixture}).
\gwtcsix allows us to place significantly more stringent lower bounds on $\xi$ in \regB and \regD identified in Section~\ref{sec:correlations} than were possible with \gwtcfive.

\begin{figure}
    \centering
    \includegraphics[width=\textwidth]{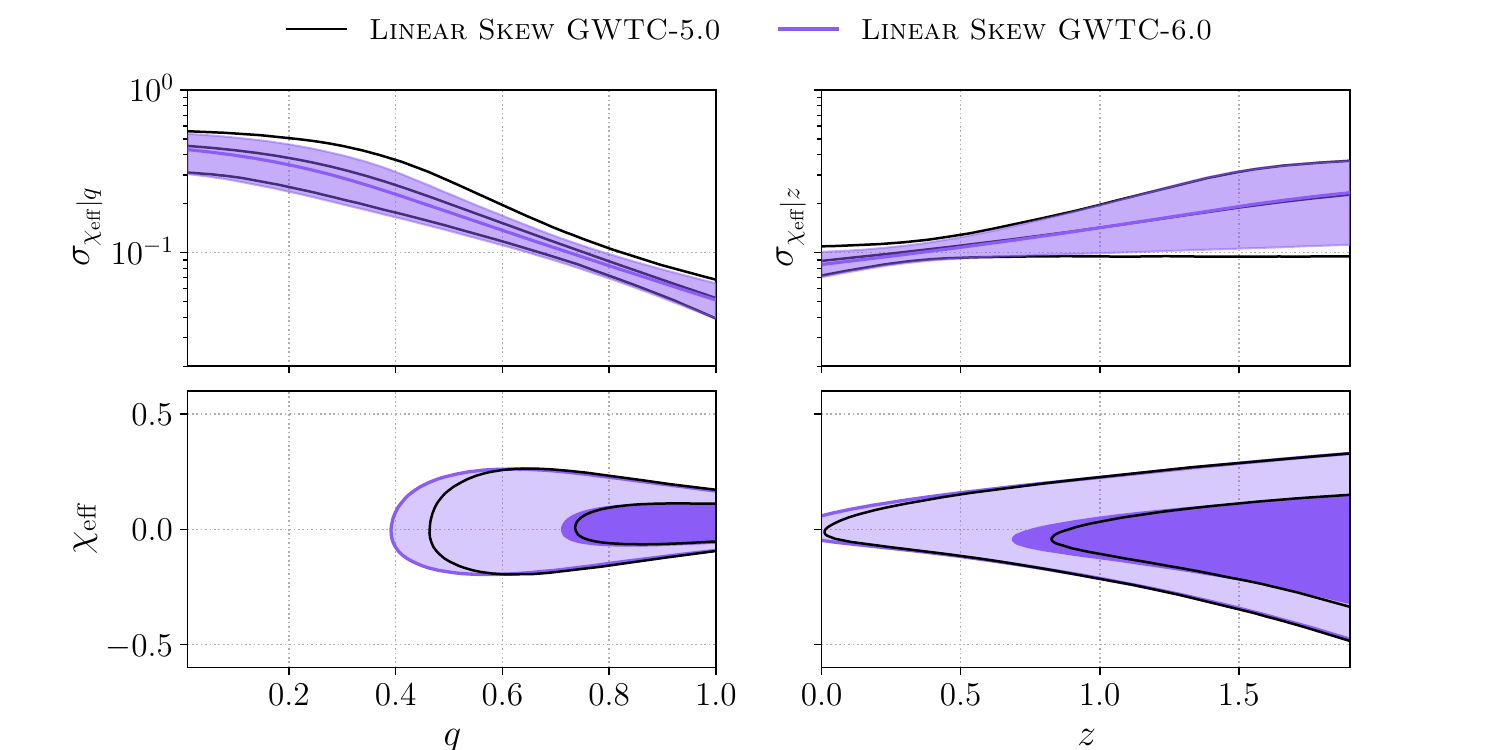}
    \caption{
        \emph{Left:} Correlations between the \chieff and $q$ distributions when analyzing \gwtcfive (\emph{black unfilled}) and \gwtcsix (\emph{purple filled}) with the \linskew model.
        \emph{Right:} Same as left panel but with the \chieff and $z$ distributions.
        For both correlations, our \gwtcsix results are consistent with those found in \gwtcfive, but with decreased statistical uncertainty.
        Notably, the standard deviation of the \chieff distribution is now inconsistent with no $z$ evolution at the $95\%$ level under \linskew.
    }
    \label{fig:gwtc5:chieffqz}
\end{figure}

Figure~\ref{fig:gwtc5:chieffqz} shows the increase in precision of our measurement of the \chieff--$q$ and \chieff--$z$ correlations since \gwtcfive by comparing the results of the \linskew model on both datasets.
Our results are consistent under the two datasets.
We now rule out a lack of redshift evolution of the \chieff distribution's standard deviation at the $95\%$ level with the \linskew model, but we refer readers to Section~\ref{sec:chieff correlations} for a discussion on this result's model dependence.

\bibliographystyle{aasjournal}
\bibliography{source/references,source/non_ads_references,gwtc-common-files/references/bibliography.bib,gwtc-common-files/references/compendia.bib}

\end{document}